\pdfoutput=1
\documentclass[
    aps,
    prx,
    letterpaper,
    nobalancelastpage,
    twocolumn,
    superscriptaddress,
    nofootinbib,
    longbibliography
]{revtex4-2}
\usepackage[normalem]{ulem}
\usepackage{graphicx}
\usepackage{amsmath}
\usepackage{amssymb}
\usepackage{braket}
\usepackage[english]{babel}
\usepackage{color}
\usepackage{tcolorbox}
\usepackage[version=4]{mhchem}
\usepackage[hidelinks]{hyperref}
\usepackage{dsfont}
\usepackage{multirow}
\usepackage{booktabs}
\usepackage{array}
\usepackage{subfigure}
\usepackage{subcaption}

\usepackage{soul}

\usepackage{bm}
\newcommand{\UIUC}{
    Department of Physics,
    The University of Illinois at Urbana-Champaign,
    Urbana, IL 61801, USA
}
\newcommand{\UC}{
    Department of Physics and James Franck Institute,
    University of Chicago,
    Chicago, IL 60637, USA
}
\newcommand{\PME}{
    Pritzker School of Molecular Engineering,
    University of Chicago, 
    Chicago, IL 60637, USA
}
\newcommand{\ANL}{
    Physics Division, 
    Argonne National Laboratory, 
    Lemont, IL 60439, USA
}

\begin{document}

\title{An atomic quantum processing architecture with streamed ancilla arrays}
\author{Xiye Hu}\thanks{These authors contributed equally to this work.}
\affiliation{\UIUC}
\author{Lintao Li}\thanks{These authors contributed equally to this work.}
\affiliation{\UIUC}
\author{Zhubing Jia}\thanks{These authors contributed equally to this work.}
\affiliation{\UIUC}
\author{Jacob Zheng}
\affiliation{\UC}
\author{Xin Wang}
\affiliation{\UC}
\author{Tian Xue}
\affiliation{\UC}
\author{Aakash}
\affiliation{\UIUC}
\author{Narisak Hiri-O-Tuppa}
\affiliation{\UC}
\affiliation{\UIUC}
\author{Yuhao Dong}
\affiliation{\UC}
\affiliation{\UIUC}
\author{Jacob P. Covey}\email{jcovey@uchicago.edu}
\affiliation{\PME}
\affiliation{\UC}
\affiliation{\UIUC}
\affiliation{\ANL}

\begin{abstract}
A distinct feature of neutral atom arrays is the decoupling of the motion of the atoms from the quantum operations that utilize their internal states. Combined with the highly parallelizable nature of such operations for transversal quantum logic, this decoupling enables architectures in which the atoms are moving during operations. We propose and demonstrate the key features of a `streaming' architecture in which ancilla qubits move past stationary data qubits at constant velocity. With atoms moving at 0.55 m/s, we demonstrate Doppler-enabled local control, two-qubit gates with fidelity of $\gtrsim97$\%, the creation of four-atom GHZ states, and two methods for qubit measurement in the streaming architecture. One such method involves the measurement of atoms moving at 0.55 m/s in which the fluorescence stays at a fixed position on the camera via a scanning galvo mirror in the imaging system. Our work sets the stage for streamlined operations in large-scale atomic quantum processors that may reduce complexity and increase the clock rate.
\end{abstract}
\maketitle

\section{Introduction}
Transportable arrays of neutral atoms have become a leading platform for quantum computing~\cite{Bluvstein2023,Bluvstein2025,Radnaev2024,Reichardt2024,Zhang2025}, metrology~\cite{Madjarov2019,Norcia2019,Finkelstein2024,Cao2024}, and networking~\cite{Covey2023,LiThompson2024,Hartung2024,Li2025}. Coherent transport of atomic qubits enables the ability to partition disparate operations -- such as entangling operations, memory storage, communication, and mid-circuit measurements -- into distinct zones~\cite{Beugnon2007,Dordevic2021,Bluvstein2022,Bluvstein2023,Bluvstein2025}. Crucially, it also enables any-to-any qubit connectivity~\cite{Bluvstein2022,Bluvstein2023,Radnaev2024,Reichardt2024,Zhang2025} and highly parallelizable transversal two-qubit gates at the logical level~\cite{Bluvstein2023,Bluvstein2025,Radnaev2024,Reichardt2024,Zhang2025}. However, this remarkable flexibility and programmability come at a cost in speed and complexity: First, atomic transport is relatively slow due to the inertia of the atoms and the finite depths of the tweezer traps. Indeed, while one- and two-qubit gates require only a few hundred nanoseconds~\cite{Graham2022,Ma2023,Evered2023,Lis2023,Finkelstein2024}, the atomic transport between disparate zones typically requires several hundred microseconds~\cite{Bluvstein2022,Bluvstein2023}. Second, repeated transport of data qubits between multiple regions introduces heating and decoherence, places stringent requirements on optical modulators, and often requires handing atoms back and forth between several different tweezer arrays which adds complexity.

\begin{figure}[t!]
    \centering
    \includegraphics{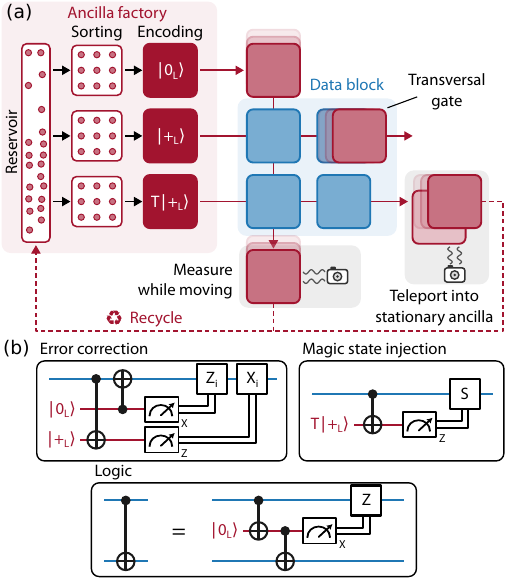}
    \caption{\textbf{A computing architecture with streamed ancillas}. (a) Ancilla logical qubits (red squares) are prepared from a reservoir region (left) and ``streamed" through a register of data logical qubits (blue squares) with constant velocity. Ancilla logical qubits can be measured while moving or via teleportation into a stationary ancilla. (b) Transversal CNOT gates are performed between data and ancilla logical qubits for logical operations, error correction, and magic state injection.
        \label{Figure1}
    }
\end{figure}

We propose an alternative architecture that leverages the power of transportable arrays but mitigates the challenges and latency associated with transporting data qubits. This architecture is based on ``streamed" ancilla arrays in which the ancilla registers are moving at constant velocity with respect to stationary data registers. This vision is shown in Fig.~\ref{Figure1}. The ancilla registers are shown in red while the data registers are shown in blue. The square boxes represent logical qubits composed of a grid of physical qubits (atoms). The ancilla logical qubits will serve three purposes: 1) they will be used to mediate entangling gates between two data logical qubits~\cite{Dudinets2026}, 2) they will be used to perform Steane quantum error correction (QEC)~\cite{Steane1997,Postler2024} of the data logical qubits, and 3) they will be used to inject `magic' states into the data qubits~\cite{Bluvstein2025}. The circuit gadgets at the bottom of Fig.~\ref{Figure1} show specific implementations of these operations, all based on transversal CNOT gates between data and ancilla qubits and mid-circuit measurement of the ancillas. Each operation results in a measurement of the ancilla qubit, which can be performed either while the ancilla qubit is moving or by mapping its quantum information into a stationary ancilla. The ancilla atoms can then be recycled by bringing them back to the reservoir region.

\begin{figure}[t!]
    \centering
    \includegraphics{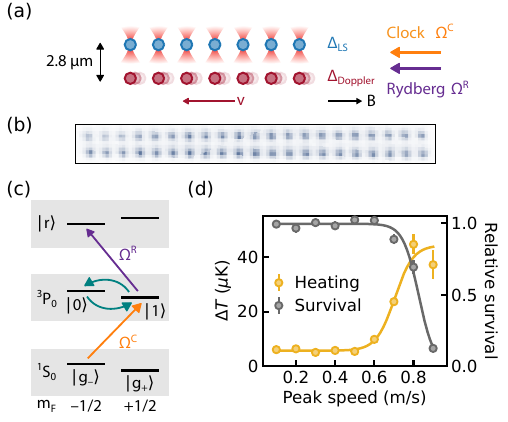}
    \caption{
        \textbf{Overview of the experimental system.} (a) Two one-dimensional arrays spaced by $\approx2.8$ $\mu$m are illuminated with clock and Rydberg beams along the arrays. The magnetic field (B) points along the arrays, opposite to the beams. The dynamic array (red) can move during operations, which shifts its transitions by $\Delta_\text{Doppler}$. The Rydberg transition of the static array (blue) can be shifted by $\Delta_\text{LS}$ with the tweezer light. The Doppler shift is larger than the Rabi frequency for the clock transition ($\Omega^\text{C}$) and smaller for the Rydberg transition ($\Omega^\text{R}$). (b) A fluorescence image of our two arrays with high-survival readout on the $^1S_0\leftrightarrow^3P_1$ green transition. (c) The relevant level structure, showing the clock transition between the ground state and the $|1\rangle$ qubit state of the metastable nuclear spin, the stimulated Raman transition between the $|0\rangle$ and $|1\rangle$ nuclear spin qubit states, and the transition to the $6sns$ ($L=0$), $F=1/2$, $m_F=-1/2$ Rydberg state. (d) Axial heating and relative survival of the moving atoms as a function of the peak speed. The heating is the temperature increase with respect to atoms that are not moved. The survival is relative to the imaging survival of atoms that are not moved. The lines are guides to the eye.
        \label{Figure2}
    }
\end{figure}

Here, we demonstrate the core concepts of this architecture. We use two independently controlled and closely spaced one-dimensional arrays of ytterbium-171 atoms (see Fig.~\ref{Figure2}). We demonstrate `drive-by' Rydberg gates between atom pairs with relative velocity of 0.55 m/s. Although very low-velocity drive-by gates have recently been demonstrated~\cite{Lib2026}, our ability to perform high-speed drive-by Rydberg gates in a Doppler-sensitive setting is enabled by the use of the differential light shift from the tweezer traps on the stationary array. Additionally, we use the relative Doppler shift between the dynamic ancilla atoms and the stationary data atoms to enable transitions on the optical clock transition for only the ancilla atoms despite a global clock beam~\cite{Lib2026}. We use this control to 1) selectively perform single-qubit rotations on the metastable nuclear spin qubit despite a global Raman beam, and 2) selectively perform shelving operations, which enable mid-circuit measurement. We employ drive-by gates and Doppler-enabled operations to create Bell and GHZ states between up to four stationary data qubits via an ancilla moving past at 0.55 m/s. Additionally, we demonstrate the ability to perform measurements while moving at 0.55 m/s by maintaining the atomic fluorescence at a fixed position on the camera using a scanning mirror in the Fourier plane of the imaging system. Finally, as an outlook and further motivation, we present methods for logical encoding and error correction in the streaming architecture. Our work sets the stage for streamlined operations in large-scale atomic quantum processors that may reduce complexity and increase the clock rate.

\section{Overview of the experimental system}
Building on our past work~\cite{Huie2023,Li2025}, we employ arrays of ytterbium-171 atoms in optical tweezers with a wavelength of $\approx759$ nm (see Appendix~\ref{App:control}). We encode qubits in the $^3P_0$ metastable nuclear spin, operating at a magnetic field of 120 G, and we perform $\hat{\sigma}_x$ rotations with a single-beam monochromatic Raman pulse at a `magic' polarization, for which the differential light shift of the qubit states cancels their Zeeman splitting~\cite{Chen2022,Li2025}. Using a clock beam aligned along the arrays [see Fig.~\ref{Figure2}(a)], we perform high-fidelity optical clock pulses with a Rabi frequency of $\Omega^\text{C}/2\pi\approx150$ kHz, corresponding to a $\pi$-pulse time of $\tau_\pi^\text{C}\approx3.3$ $\mu$s~\cite{Li2025}. We also drive the transition to a $6sns$ ($L=0$) Rydberg state with an effective principal quantum number of $\nu\approx50.3$, using the $F=1/2$, $m_F=-1/2$ level~\cite{Peper2024}. Our magnetic field is aligned to the axis of the arrays [see Fig.~\ref{Figure2}(a)], and we use circular polarization for both the clock and Rydberg beams. We obtain a Rydberg Rabi frequency of $\Omega^\text{R}/2\pi\approx4.2$ MHz. Unless noted otherwise, we use spin-resolved detection (see Appendix~\ref{App:readout}). The first image detects only atoms in the ground state, onto which we map $|1\rangle$ to read out the qubit. A final image then detects all atoms that remain, and we keep only the repetitions in which every atom is present in it, such that an atom that is dark in the first image and present in the final image is identified as $|0\rangle$.

\begin{figure*}[t!]
    \centering
    \includegraphics{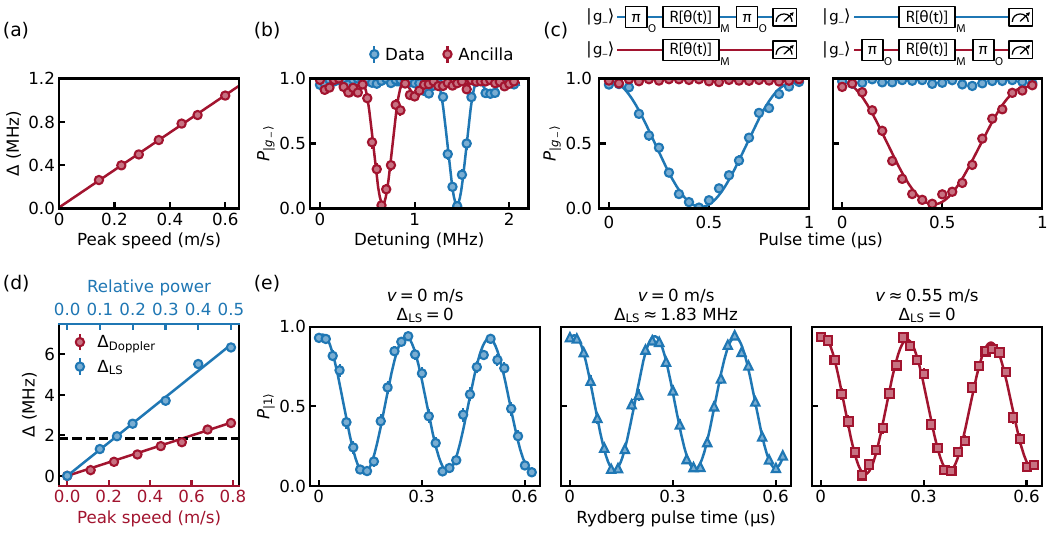}
    \caption{
    \textbf{Doppler-selective clock operations and Rydberg excitation of the moving array.} (a) We measure the Doppler shift on the clock transition $\Delta^\text{C}_\text{Doppler}$ for the moving array as a function of the peak speed $v$, at which the clock pulse is applied. (b) We show the clock spectra of the static (data) and dynamic (ancilla) arrays for a pulse whose time corresponds to a resonant $\pi$-pulse, at the $n=3$ condition. (c) We demonstrate Doppler-selective programmability of metastable qubit rotations by sandwiching a global Raman rotation $R[\theta(t)]$ between two Doppler-selective clock $\pi$-pulses, with all atoms starting in $|g_-\rangle$. When the clock pulses address the static array (left), the static atoms undergo metastable qubit rotations while the dynamic atoms remain in $|g_-\rangle$; when they address the dynamic array (right), the roles are exchanged. Note that these rotations are performed while the dynamic atoms are moving. (d) The Doppler shift of the Rydberg transition for the dynamic array, $\Delta_\text{Doppler}$, as a function of the peak speed (red, bottom axis), and the tweezer light shift $\Delta_\text{LS}$ as a function of the relative tweezer power (blue, top axis). The dashed line marks the shift of $\approx1.83$ MHz at $v\approx0.55$ m/s. (e) Rydberg Rabi oscillations of static atoms without light shift (left), static atoms with $\Delta_\text{LS}\approx1.83$ MHz (middle), and atoms moving at $v\approx0.55$ m/s without light shift (right). The data in (d) and (e) are taken without spin-resolved detection, since the Rydberg state is detected by atom loss.
    \label{Figure3}
    }
\end{figure*}

The two arrays are spaced by $\approx2.8$ $\mu$m. They are independently generated with a one-dimensional acousto-optic deflector (AOD), independently intensity-controlled with an acousto-optic modulator (AOM), and are combined in an image plane with a D-shaped pick-off mirror. We use this approach instead of, e.g., dichroic or polarization combination so that the wavelength and polarization of both arrays can be the same. The length of our workspace in each array is $\approx150$ $\mu$m, limited by the size of the D-mirror, and could be increased with a larger mirror. We move the dynamic array with the motion profile described in Appendix~\ref{App:control}. Throughout this work, $v$ denotes the peak speed of the motion profile. The speed is held constant while the drive-by gates are performed. Figure~\ref{Figure2}(d) shows the heating and survival of the moving atoms as a function of $v$. The heating is the increase in axial temperature relative to atoms that are not moved, which we measure by ramping down the trap depth~\cite{Tuchendler2008}. We find that the maximum speed during our motion profile that we can reach while maintaining high survival and minimal heating is $\approx0.6$ m/s, which is limited by the cylindrical lensing effect of our AOD. Several techniques have been developed to mitigate this effect~\cite{Manetsch2024,Zhang2025,Lu2025,Picard2025,Guo2025}.

\section{Doppler-enabled operations via the clock transition}
In our architecture, the qubits are encoded in the metastable nuclear spin and mid-circuit measurements will be performed through ``unshelving" that maps one of the qubit states at a time to the ground state for fluorescence detection~\cite{Lis2023,Ma2023,Shaw2025}, for instance via a $\pi$-pulse on the clock transition~\cite{Lis2023,Shaw2025}. Full programmability for single-qubit gates and unshelving can be realized with local Raman or clock pulses, respectively, at the level of each logical qubit. Ultimately, even Rydberg pulses at the logical qubit level could be used for full programmability, and we thus envision that all three beam sources could be sent through the microscope objective axis. This approach has the added advantage that they are all Doppler-free with respect to arbitrary motion on a two-dimensional plane. 

However, in the near term, it is appealing to use global pulses for which the Doppler shift offers new opportunities for local control. Motion-induced phase or frequency shifts are widely used in neutral atom and trapped ion systems for this purpose~\cite{Chiaverini2004,Schaetz2004,Chen2022,Shaw2024,Lib2026}. In our moving array architecture, the relative Doppler shift on the optical clock transition $\Delta^\text{C}_\text{Doppler}$ increases linearly with the speed [Fig.~\ref{Figure3}(a)] and can be made several times larger than the Rabi frequency of the clock drive $\Omega^\text{C}$. Therefore, we can target scenarios in which the dynamic array performs a resonant $\pi$-pulse while the static array performs a $2n\pi$-pulse for integer $n$ and returns to its initial state. The condition for such a pulse is that the detuning due to the relative Doppler shift equals $\Delta^\text{C}_\text{Doppler}=\sqrt{4n^2-1}\,\Omega^\text{C}$. We work at the $n=3$ condition, for which the Doppler shift is $\approx5.9$ times the Rabi frequency. A larger $n$ would improve the separation further, but requires a smaller $\Omega^\text{C}$ or a higher speed, which is limited by the heating shown in Fig.~\ref{Figure2}(d). Figure~\ref{Figure3}(b) shows the spectra of both arrays for a pulse whose time corresponds to a resonant $\pi$-pulse at this condition: each array is transferred on its own resonance while the other remains in the ground state.  

This Doppler-enabled clock pulse is also useful to obtain programmability of local single-qubit gates despite global Raman beams. To this end, we initialize both the static and dynamic arrays in the $m_F=-1/2$ ground state $|g_-\rangle$ [see Fig.~\ref{Figure2}(c)], we perform a Doppler-selective $\pi$-pulse on only one of the arrays, we globally rotate the metastable nuclear spin qubit by an angle $\theta(t)$ in time $t$, and we perform another Doppler-selective $\pi$-pulse on the same array. The circuits and results are shown in Fig.~\ref{Figure3}(c). When the clock pulses address the dynamic array, we see that the static array remains in $|g_-\rangle$ while the dynamic array undergoes oscillations between $|1\rangle$ and $|0\rangle$. Note that these rotations are performed while the dynamic array is moving. When the clock pulses address the static array, the roles are exchanged. As discussed in Appendix~\ref{App:sqbm}, we perform randomized benchmarking of metastable nuclear spin qubit rotations with $\pi/2$ pulses on stationary atoms and find a contrast decay of 0.106(8)\% per gate.

\section{Drive-by CZ gates and circuit primitives}
Rydberg-mediated controlled-Z (CZ) gates are routinely performed in $\approx200-300$ ns with typical separation of $\approx3$ $\mu$m between the two atoms~\cite{Levine2019,Graham2019,Ma2023,Evered2023}. With a relative velocity of 1 m/s between the two atoms that is perpendicular to the axis of their separation, the change of position along the axis of motion is $\approx200-300$ nm during the gate. However, this displacement adds in quadrature with the perpendicular 3-$\mu$m separation between the atoms, resulting in a total separation change of only 15 nm which is negligible with typical interaction energies. Even a relative velocity of 5 m/s results in only a $\approx10$\% separation change during the gate. An analysis of the infidelity as a function of the atom speed with the Rydberg beam perpendicular to the motion can be found in Appendix~\ref{App:czdopplerfree}. Briefly, neglecting the thermal motion of the atoms, the calculated infidelity reaches the 0.1\% level at $\approx9$ m/s for the parameters of this work, and at 20 m/s for a nominal separation of 2 $\mu$m and an interaction strength of 300 MHz.

\begin{figure*}[t!]
    \centering
    \includegraphics{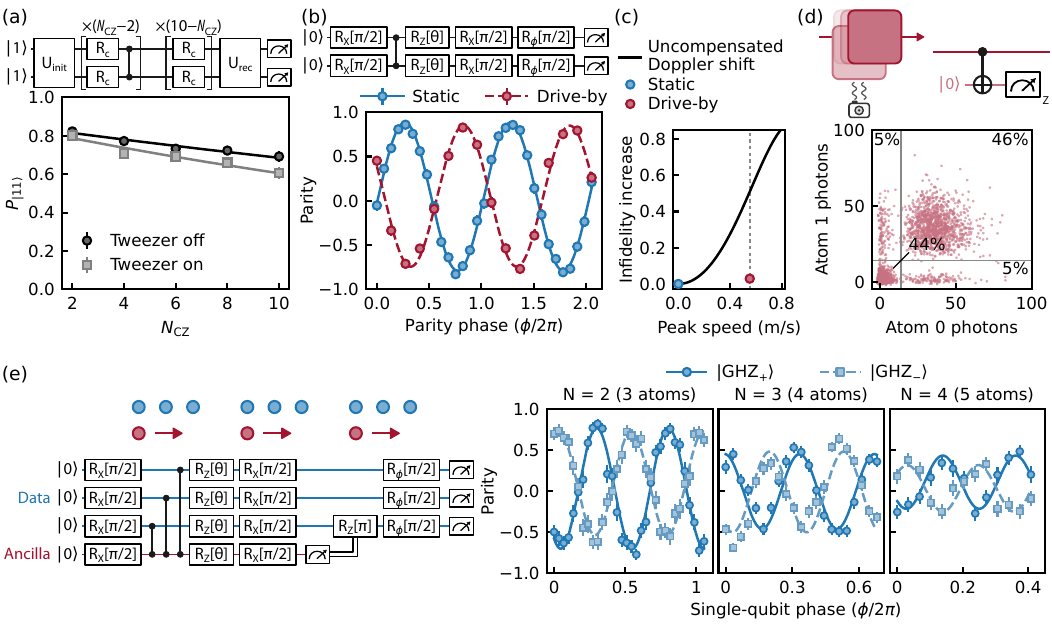}
    \caption{
    \textbf{CZ gate benchmarking and drive-by entanglement.} (a) Benchmarking of the CZ gate on stationary atoms with symmetric stabilizer benchmarking (SSB) sequences~\cite{Tsai2025}, with the tweezers switched off (black circles) or left on (grey squares) during the Rydberg pulses. The lines are fits to $A(1-\epsilon)^{N_\text{CZ}}$, where $\epsilon$ is the error per CZ gate. (b) Parity oscillations of Bell pairs prepared with a CZ gate between two stationary atoms (blue, solid) and with a drive-by CZ gate between a stationary and a moving atom (red, dashed). (c) Calculated increase of the Bell state infidelity over its value at rest as a function of the peak speed, for an uncompensated Doppler shift (see Appendix~\ref{App:czdoppler}), starting from the error per CZ gate measured in (a) with the tweezers off (black line). The circles are the measured infidelities of the stationary (blue) and the drive-by (red) Bell pairs of (b), relative to the stationary pair, which is therefore at zero. For the drive-by pair, the Doppler shift is compensated by the light shift. The dashed vertical line marks the speed of the drive-by gates. (d) Readout of a moving ancilla (red) through a stationary ancilla (light red): a CNOT gate maps the moving ancilla onto a stationary ancilla prepared in $|0\rangle$, which is then measured in the $Z$ basis. The scatter plot shows the photon counts of the two atoms of a Bell pair prepared with a drive-by CZ gate, with the expected correlation: the two atoms are predominantly either both bright or both dark. There are 2714 pairs, and the lines at 14 photons mark the detection threshold. The numbers give the share of the pairs in each quadrant. (e) Ancilla-mediated creation of GHZ states of $N$ stationary data atoms. A moving ancilla atom performs a drive-by CZ gate with each data atom in turn and is then measured. The sketch and the circuit show the case $N=3$, where three copies are prepared in parallel, each with its own ancilla. We show the parity oscillations of the data atoms for $N=2$, $3$ and $4$, conditioned on the ancilla outcome 0 ($|\text{GHZ}_+\rangle$, circles) and 1 ($|\text{GHZ}_-\rangle$, squares). The number of atoms given in parentheses includes the ancilla. The horizontal axis is the phase that a single qubit accumulates during the wait time before the analysis pulse, calculated from the measured Larmor period. The conditional $R_Z[\pi]$ gate is applied via post-processing by sorting the data by ancilla outcome.
        \label{Figure4}
    }
\end{figure*}

We envision the use of Rydberg pulses that are perpendicular to the direction of motion. As noted above, local Rydberg pulses at the level of individual pairs of logical qubits sent through the microscope objective would enable any motion on the two-dimensional plane. 
However, driving our target Rydberg state requires circularly polarized light, so our Rydberg beam is sent along the magnetic field, which is also the axis of the arrays. For a Rydberg excitation laser frequency of $f_0^\text{R}\approx1000$ THz and the peak speed of $v\approx0.55$ m/s used here, the Doppler shift is $\Delta^\text{R}_\text{Doppler}=$ $(v/c)f_0^\text{R}$ $\approx1.83$ MHz [Fig.~\ref{Figure3}(d)]. This is modest but not negligible compared to the Rydberg Rabi frequency of $\Omega^\text{R}/2\pi\approx4.2$ MHz. As discussed in Appendix~\ref{App:czdoppler}, the calculated fidelity of a CZ gate with this Doppler shift left uncompensated is $\approx50$\%. One option to address this issue is via advanced CZ gate pulse designs~\cite{Jia2026,Bataille2026}.
Here, we instead use independent control of the tweezer depths during the gate to add a clock-Rydberg differential light shift to the static array that matches the Doppler shift of the dynamic array [Fig.~\ref{Figure3}(d)]. High-fidelity Rydberg-mediated entanglement has been demonstrated in-trap with strontium atom arrays~\cite{Madjarov2020}.
In principle, the light shift could be added to either array by choosing the sign of the Doppler shift, but we choose to light-shift the static array since the dynamic atoms may be hotter than the static atoms and to avoid additional changes of the dynamic array's tweezer power during its motion. Figure~\ref{Figure3}(e) shows Rydberg Rabi oscillations of the static atoms with this light shift and Rabi oscillations of the moving atoms, compared with static atoms without light shift. The oscillations are similar in the three cases, with a contrast limited by our detection of the Rydberg state, which relies on the loss of the anti-trapped Rydberg atoms from the tweezers. Since this loss is the signal, we do not use spin-resolved detection for these measurements: we do not require the atoms to be present in the final image. Detection by auto-ionization of the Rydberg atoms~\cite{Madjarov2020,Burgers2021} would improve the contrast greatly. 

We first characterize the CZ gate on stationary atoms with symmetric stabilizer benchmarking (SSB) sequences~\cite{Tsai2025} containing a varying number of CZ gates $N_\text{CZ}$ [Fig.~\ref{Figure4}(a)]. This benchmarking is performed between two atoms of the same array, spaced by $\approx2.8$ $\mu$m, whereas the drive-by gates act between atoms of the two arrays. The interaction energy is slightly different in the two cases, because it depends on the angle $\theta$ between the interatomic axis and the magnetic field, which is oriented along the arrays: $\theta=0^\circ$ for two atoms of the same array and $\theta=90^\circ$ for atoms of the two arrays (see Appendix~\ref{App:rydberg}). With the tweezers switched off during the Rydberg pulses, we find an error of 2.1(5)\% per CZ gate. An analysis of the error budget can be found in Appendix~\ref{App:czbudget}; briefly, the error is dominated by the interplay of the finite blockade energy at $\nu\approx50.3$ with the thermal spreading of the atoms in the tweezers. We chose this relatively low Rydberg state to mitigate sensitivity to external electric fields caused by humidity instability in our lab. Leaving the tweezers on for both atoms at the depth required to match the Doppler shift [see Fig.~\ref{Figure3}(d)] increases the error to 3.2(5)\% per CZ gate [Fig.~\ref{Figure4}(a)]. Whenever a drive-by gate is used, the tweezers of the static array are on during the Rydberg pulses, as required for the light shift. We infer that leaving on only the tweezer of the static atom adds half of this difference, $\approx0.5$\%, to the error per CZ gate. 

\begin{figure}[t!]
    \centering
    \includegraphics{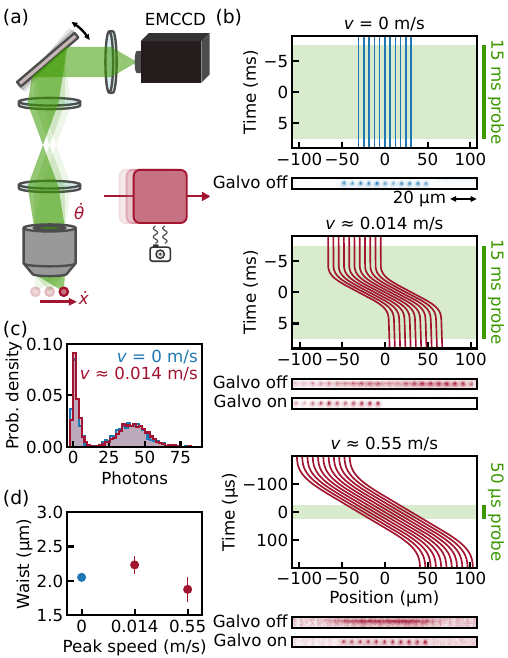}
    \caption{
        \textbf{Drive-by measurement.} (a) Readout of a moving ancilla. A displacement in the atom plane corresponds to a tilt of the beam leaving the objective, such that an atom moving at speed $\dot{x}$ tilts the beam at an angular speed $\dot{\theta}$. Two lenses image the back focal plane of the objective onto a galvo mirror, which rotates during the exposure such that the image of the moving atom stays at a fixed position on the camera. (b) Atom positions during imaging for stationary atoms ($v=0$ m/s) and for atoms moving on drive-by trajectories with peak speeds of $v\approx0.014$ m/s and $v\approx0.55$ m/s. The lines show the positions of the 11 atoms of the array calculated from the programmed waveforms, relative to the middle of the move. The green shading marks the probe pulse, and the bars give its duration. Below each plot, we show averaged camera images of the array, with the galvo mirror at rest (off) or following the atoms (on). Each image has its own color scale. (c) Histograms of the detected photons for the stationary atoms (blue) and for the atoms moving at $v\approx0.014$ m/s (red), both with a 15 ms probe pulse. (d) Fitted $1/e^2$ waist of the atom images for the three cases in (b), with the galvo mirror on for the moving atoms. The error bars are the standard deviation over the 11 sites.
        \label{Figure5}
    }
\end{figure}

We then prepare Bell pairs with a CZ gate between two stationary atoms of the same array ($\theta=0^\circ$) and with a drive-by CZ gate between a stationary atom and an atom of the other array moving at 0.55 m/s ($\theta=90^\circ$), and observe parity oscillations in both cases [Fig.~\ref{Figure4}(b)], with Bell state fidelities of 87.7(6)\% for the stationary pair and 84.8(9)\% for the drive-by pair. The fidelities are obtained as $F=(P_{00}+P_{11}+C)/2$ \cite{Sackett2000,Levine2019}, where $C$ is the contrast of the parity oscillations and $P_{00}+P_{11}$ is the population in $|00\rangle$ and $|11\rangle$, measured separately [shown for the drive-by pair in Fig.~\ref{Figure4}(d)]. The infidelity of the drive-by pair is higher than that of the stationary pair by 2.9(1.0)\%, whereas an uncompensated Doppler shift at this speed would increase it by $\approx50$\% in our calculation [Fig.~\ref{Figure4}(c) and Appendix~\ref{App:czdoppler}].

Our Bell pair fidelities are lower than the expectation based on the one- and two-qubit gates that the circuit gadget requires. The discrepancy is likely dominated by state preparation and measurement (SPAM) errors. To remove the effect of SPAM errors associated with the clock pulse that initializes the $|1\rangle$ state, we blast the ground state with a strong 399-nm pulse of duration 50 $\mu$s after the clock pulse to remove any atoms left in the ground state. In the CZ benchmarking and the Bell pair circuits, we apply the same pulse again before the readout to remove atoms that have left the metastable qubit for the ground state during the circuit, for instance through Rydberg decay. As noted above, we keep only the repetitions in which every atom is present in the final image, thereby converting these errors to erasures.

To estimate the remaining SPAM error, we extrapolate the fit of the CZ benchmarking [Fig.~\ref{Figure4}(a), tweezers off] to zero gates, which gives $P_{|11\rangle}=85(3)$\%, corresponding to an error of 7.8(1.4)\% per atom. This value contains the SPAM errors and the other errors of the sequence. Since lost atoms and atoms in the ground state are removed as described above, it is likely dominated by flips of the nuclear spin, for example from errors of the single-qubit rotations and from the scattering of tweezer light by the metastable atoms~\cite{Li2025,Lis2023}. The Bell pair circuits and the GHZ circuits below contain fewer operations. The discrimination of bright and dark atoms contributes $\lesssim1$\%.

Next, we demonstrate one of the key primitives of our streamed architecture. Specifically, we demonstrate the gate teleportation protocol [see Figs.~\ref{Figure1} and~\ref{Figure4}(e)] that uses an ancilla qubit to mediate logic between two data qubits while streaming. At the logical level, all three primitives shown in Fig.~\ref{Figure1} utilize transversal CZ (or CNOT) gates, and therefore the demonstration of this gadget at the physical level is a compelling step towards our architecture. As shown in Fig.~\ref{Figure4}(e), a moving ancilla performs a drive-by CZ gate with each of $N$ stationary data atoms in turn and is then measured, which leaves the data atoms in a GHZ state whose sign depends on the ancilla outcome. We observe parity oscillations of the data atoms for $N=2$, $3$ and $4$, with opposite sign for the two ancilla outcomes.

The fidelities of the GHZ states, obtained in the same way from the parity contrast and the populations of $|0\dots0\rangle$ and $|1\dots1\rangle$ (not shown)~\cite{Sackett2000,Graham2022,Cao2024}, are 74(2)\%, 56(2)\% and 41(3)\%. The fidelities for $N=2$ and $3$ exceed the bound of 50\% for genuine $N$-partite entanglement~\cite{Sackett2000,Guhne2009}. For $N=4$, the raw fidelity is below this bound. We expect SPAM errors to contribute significantly to this, since they affect all $N+1$ atoms, including the ancilla, whose outcome determines the sign of the GHZ state. In addition, we do not apply the blast pulse before the readout in the GHZ circuits. The Doppler-selective clock pulses that map the ancilla and the data atoms separately to the ground state have to be applied while the ancilla moves at constant velocity, which does not leave enough time for the blast pulse. Atoms that decay to the ground state are therefore not removed (see Appendix~\ref{App:readout}). Nevertheless, the contrast of the parity oscillation is 30(3)\%. This exceeds the maximum of $2\times(1/2)^4=12.5$\% for fully separable states, which shows that the state is entangled. A SPAM-corrected fidelity for $N=4$, which we do not evaluate here, could exceed the 50\% bound.

An analysis of the error budget can be found in Appendix~\ref{App:ghzbudget}. The budget is again dominated by thermal spread, but significant contributions come also from cross-talk between the data atoms whose separation is marginal, phase errors on non-gate atoms since the pulse is global, and the compounded effect of the tweezer light shift. SPAM errors other than the misidentification of bright and dark atoms are not included in this budget.

\section{Measurement in the streaming architecture}

Crucial to our architecture is the ability to perform readout on the ancilla qubits while ``streaming". In our architecture, this could occur either while passing through the grid of data logical qubits or in designated readout zones at the ends of the data grid (see Fig.~\ref{Figure1}). We consider two methods. In the first, the moving ancilla is not imaged itself: a drive-by CNOT gate maps it onto a stationary ancilla prepared in $|0\rangle$, which is then measured in the $Z$ basis [Fig.~\ref{Figure4}(d)]. This requires only the drive-by gate and the readout of stationary atoms. Figure~\ref{Figure4}(d) shows the correlation that this method relies on: for a Bell pair prepared with a drive-by CZ gate, the photon counts of the two atoms are predominantly either both above or both below the detection threshold. The results are consistent with our raw drive-by Bell pair fidelity.

In the second method, the ancilla is imaged while it moves, which we refer to as `drive-by measurement'. During the exposure, the image of a moving atom streaks across the camera. We compensate this with a galvo mirror in the imaging path [Fig.~\ref{Figure5}(a)]: a displacement of the atom corresponds to a tilt of the beam leaving the objective, which is compensated by a mirror in the back Fourier plane that rotates during the exposure such that the image stays at a fixed position on the camera. We first test this with a 15 ms probe pulse, which is our usual imaging duration. During this pulse we move the array by 72 $\mu$m, with a peak speed of 0.014 m/s [Fig.~\ref{Figure5}(b)]. With the mirror at rest, the image of the array is smeared along the motion; with the mirror following the atoms, the sites are resolved as for stationary atoms. We find no degradation of histogram quality between the moving and the stationary case [Fig.~\ref{Figure5}(c)], and the fitted waist of the atom images is 2.23(13) $\mu$m, compared with 2.05(6) $\mu$m for stationary atoms [Fig.~\ref{Figure5}(d)].

From a practical view in a streamed architecture, ancilla atoms should move as fast as possible and be imaged on a time scale comparable to that of the operation for which they are used. Imaging of ytterbium atoms within a few to tens of microseconds has been shown on the blue $^1S_0\leftrightarrow^1P_1$ transition~\cite{Ma2023,Senoo2025,MuziFalconi2025}. We cannot image on this transition due to the low transmission of the 399 nm light through the coating of our objective (which was instead designed for 1389-nm light~\cite{Li2025}). We can nevertheless show that the galvo mirror controls the image of fast atoms. We image atoms on a drive-by trajectory with a peak speed of 0.55 m/s, where they travel $\approx27$ $\mu$m during a 50 $\mu$s probe pulse. The detuning of the probe is adjusted for the Doppler shift of the moving atoms. The number of photons scattered during the pulse is limited by the scattering rate of the $^3P_1$ state, and we thus average the images over 10,000 repetitions. With the mirror following, all 11 sites of the array are resolved [Fig.~\ref{Figure5}(b)], and the averaged atom images have a waist of 1.88(19) $\mu$m [Fig.~\ref{Figure5}(d)], which is consistent with the stationary case. 

\section{streamlined logical state factory}

\begin{figure}[t!]
    \centering
    \includegraphics[width=\columnwidth]{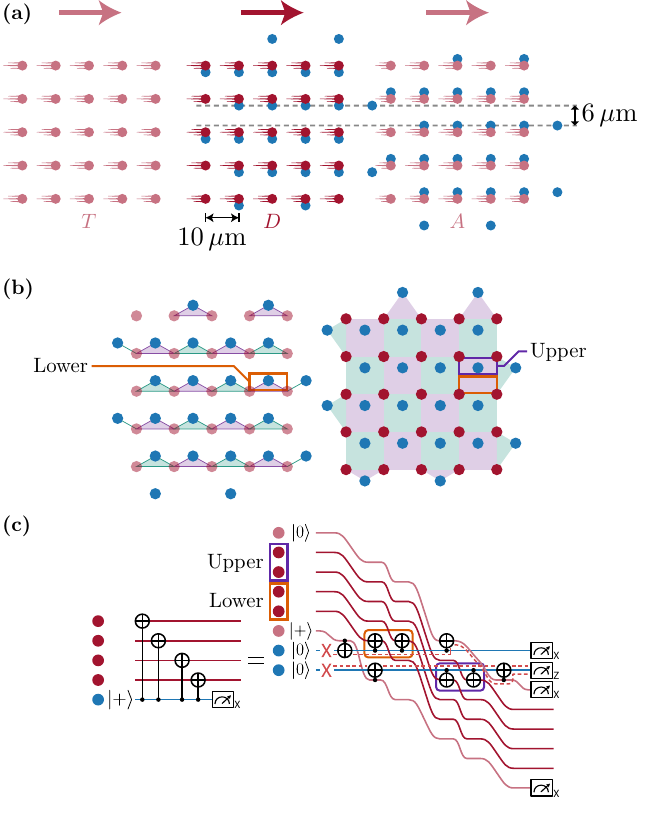}
    \caption{
        \textbf{Streamed surface-code QEC factory.}
        (a) Atom layout for two stationary ancilla patches (blue) and three moving patches at distance $d=5$: the right light red ancilla patch $A$, the middle red data patch $D$, and the left light red tail patch $T$. The right stationary patch is offset downward by $6\,\mu\mathrm{m}$ relative to the left one.
        (b) Split surface code stabilizer check. The offset blue patches check complementary halves of each stabilizer: the left patch checks the lower half (orange box) and the right patch the upper half (purple box). For $X$ checks, this split suppresses $X$-type hook errors.
        (c) Circuit diagram of the split $X$-stabilizer check in the streamline QEC factory. For each stabilizer, the first stationary ancilla (left patch in (b)) checks the lower half, while the second stationary ancilla (right patch in (b)) checks the upper half. The second stationary ancilla serves as a flag qubit to detect hook errors after interacting with the tail patch $T$. Dashed red lines trace the propagation of $X$ errors on either stationary ancilla to this flag readout.
        \label{fig:surface-code-qec-factory}
    }
\end{figure}

As an outlook, we present a method to encode logical states while moving. As illustrated in Fig.~\ref{Figure1}, the streaming architecture replaces syndrome extraction circuits (SECs) based on local atom movement with Steane error correction via streamed logical ancillas prepared in $\ket{0}_L$ and $\ket{+}_L$~\cite{Steane1997,Postler2024}. These ancillas interact transversally with the data and are subsequently measured to extract the error syndrome. Local stabilizer extraction is therefore performed in a separate logical state streamline that supplies encoded ancillas to the data register. Figure~\ref{fig:surface-code-qec-factory} shows a surface-code implementation of this factory, which prepares a logical ancilla for Steane error correction by moving a $\ket{0}^{\otimes d^2}$ physical patch through the logical state streamline.

The factory consists of two stationary ancilla patches, shown in blue, and a moving sequence of three patches labeled as $A$ (ancilla, light red), $D$ (data, red), and $T$ (tail, light red), as shown in Fig.~\ref{fig:surface-code-qec-factory}(a). At the start of the $A$--$D$--$T$ sequence, the stationary qubits are initialized in $\ket{0}$, and the qubits in $A$ are initialized in $\ket{+}$. The qubits in $T$ start in $\ket{0}$ for the illustrated $X$ check and in $\ket{+}$ for the $Z$ check. The data patch $D$ starts in $\ket{0/+}^{\otimes d^2}$ to prepare the corresponding logical state $\ket{0/+}_L$. First, the leading patch $A$ entangles its qubits with both stationary arrays to create Bell pairs between the two stationary patches. The Bell pair shared by the two stationary ancillas splits each weight-four surface-code stabilizer check into two weight-two checks, as shown in Fig.~\ref{fig:surface-code-qec-factory}(b,c). The two stationary patches are vertically offset so that the left stationary ancilla couples to the lower half of each stabilizer (orange box) and the right stationary ancilla to the upper half (purple box) [Fig.~\ref{fig:surface-code-qec-factory}(b)]. Next, the data patch $D$ passes through the two stations and interacts with the entangled ancillas. Finally, the tail patch $T$ disentangles the two stationary ancillas. The $\ket{+}_L$ preparation follows by exchanging the two bases.

\looseness=-1 The circuit of the streamline factory can also suppress hook errors~\cite{Fowler2012}, as shown in Fig.~\ref{fig:surface-code-qec-factory}(c). For the illustrated $X$ check, splitting the weight-four support between upper and lower data pairs gives the zig-zag order in Fig.~\ref{fig:surface-code-qec-factory}(c), with two-qubit $X$ hooks oriented perpendicular to logical $X$ strings~\cite{Tomita2014,Litinski2018}. The tail patch $T$ also enables flag detection~\cite{Chao2018,Chamberland2018}. The two illustrated $X$ faults on the ancillas propagate along the dashed red paths in Fig.~\ref{fig:surface-code-qec-factory}(c). After the interaction with $T$, either fault flips the $Z$ measurement outcome of the right stationary ancilla, flagging a possible hook error. This proposed logical state streamline factory can therefore prepare the required $\ket{0}_L$ or $\ket{+}_L$ ancilla qubits for the Steane error correction in place as the atoms move toward the data zone. Atom transport can therefore hide the latency of logical state preparation and potentially shorten the syndrome extraction cycle.

\section{Concluding discussion}
We believe that this architecture is timely and increasingly compelling in the face of recent advances in the technology for generating and manipulating large tweezer arrays. First, galvo mirrors are showing promise for fast and long-distance full-block movements~\cite{Norcia2024,LiThompson2025}. Second, techniques have been devised to obviate the cylindrical lensing effects in AODs when the frequencies are changed quickly~\cite{Lu2025,Picard2025,Guo2025}, enabling higher transport velocities. We estimate that speeds as high as 20 m/s are realistic for Rydberg gates in a Doppler-free setting (see Appendix~\ref{App:czdopplerfree}). Third, fast spatial light modulators (SLMs) based on electro-optic modulators and virtually imaged phased arrays~\cite{Wei2026,Bytyqi2026} may open the door to fast, scalable, and fully programmable tweezer transport. Fourth, microscope objectives with fields of view exceeding 1.5 mm~\cite{Manetsch2024,Chiu2025} offer scalability to arrays of tens of thousands of atoms while also offering new opportunities for spatial layout.

Additionally, we anticipate that the data register could be trapped in an optical lattice rather than optical tweezers. Since the data register is static and ideally quite large, an optical lattice could offer substantial improvements in simplicity and robustness as well as optical power efficiency. The lattice spacing could be engineered such that the dynamic ancilla qubits travel along nodes, thereby obviating the associated intensity fluctuations while they move. Hybrid tweezer-lattice systems are being explored for large-scale quantum computing~\cite{Norcia2024,Gyger2024}, and our streamed architecture offers a clear delineation of requirements to optimally leverage the relative strengths of both tweezers and lattices.

Replacement of lost atoms is a crucial component in any viable architecture for quantum computing with neutral atoms. In our streaming architecture, we anticipate that some physical qubits could be grouped with each ancilla logical qubit and used to replace lost atoms in the data logical qubits. These qubits could be byproducts of failed attempts to prepare the $\ket{0}_L$ logical states. However, given the high speeds and fast clock rate of the streamed architecture, it would appear to be problematic to use the \textit{dynamic} arrays to replenish atoms that are \textit{static}. To avoid slowing down the stream, we envision the use of exceptionally large deceleration. Since the atoms for replenishing do not carry quantum information, the only concern is keeping them cold. Their low temperature during this process could be ensured by using a deeper and/or closer-detuned tweezer. When re-initializing in the metastable clock state, thermal error detection protocols~\cite{Scholl2023b} could ensure that the new atom is sufficiently cold.

Finally, we also present the layout for fault-tolerant quantum computing in the streaming architecture with Steane QEC in Appendix~\ref{app:streaming-qec}. The ancilla patches can also extract syndrome parities from multiple logical data patches along their moving trajectories without additional atom transport. This makes the streaming architecture particularly well suited to batched QEC~\cite{Xu2025Batched}, which can reduce the space-time overhead of syndrome extraction for quantum low density parity check (qLDPC) codes.

\begin{acknowledgments}
We thank Liang Jiang, Jong Yeon Lee, and the Covey Lab for stimulating discussions. We acknowledge funding from the DOE Early Career Award from the Office of Nuclear Physics Quantum Horizons Program (award number DESC0025655), the NSF PHY Division (award number 2339487), the Army Research Office (award number W911NF-25-1-0214), and the DOE Q-NEXT National Quantum Information Science Research Center.\\

\end{acknowledgments}

\textit{AI usage disclosure.} We used AI tools from Anthropic and OpenAI to assist with data organization and analysis, GRAPE optimization, and the simulation of gate errors, and to improve the language and readability of the manuscript. We reviewed and edited the output after using the AI tools, and we take full responsibility for the content of the publication.\\

\textit{Competing interests.} J.P.C. is a shareholder of Oratomic, Inc. Z.J. is currently employed by CavilinQ, Inc.

\appendix

\section{Methods}

\subsection{Tweezer control and motion}
\label{App:control}

We prepare two independent tweezer paths that each have their own AOM for intensity control and their own one-dimensional AOD: one for the static (data) array and one for the dynamic (ancilla) array. The two rows of tweezers are combined on a D-shaped mirror in an image plane of a relay before the microscope objective. In the atom plane, the two arrays are separated by $\approx2.8$ $\mu$m, and adjacent sites within each array are spaced by $\approx6.15$ $\mu$m.

Each tweezer has a power of $\approx17$ mW and a depth of $\approx300$ $\mu$K. The trap frequencies are $\approx30$ kHz (radial) and $\approx3$ kHz (axial), which we measure by parametric heating through trap modulation. This leads to a calculated waist of $\approx1.3$ $\mu$m.

While the dynamic array is moving, its AOD acts as a cylindrical lens whose power is proportional to the speed of the array~\cite{Manetsch2024,Zhang2025}. At speed $v$, this shifts the focus of the dynamic tweezers along their propagation direction by $\Delta z\approx fv/v_s$, where $f$ is the effective focal length of the objective and $v_s$ is the acoustic velocity in the AOD (nominally $f\approx4$ mm and $v_s\approx650$ m/s). The same ratio sets the conversion from AOD drive frequency to position, $f\lambda/v_s$, which we calibrate to $\approx5.13$ $\mu$m/MHz using the Doppler shift of the Rydberg transition. This gives $\Delta z\approx3.7$ $\mu$m at $v\approx0.55$ m/s. To compensate for this shift during the drive-by operations, we offset the foci of the two arrays with respect to each other.

\begin{figure}[t]
    \centering
    \includegraphics{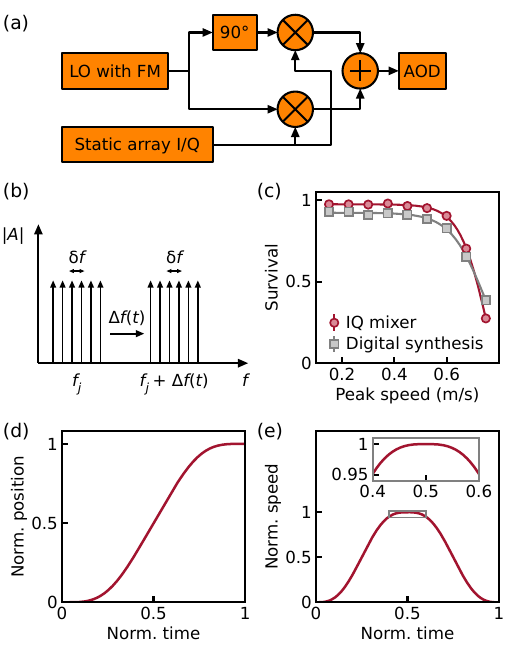}
    \caption{
        \textbf{Tweezer array transport via IQ modulation.}
        (a) Schematic of the IQ mixer circuit. The in-phase (I) and quadrature (Q) components of the static multitone waveform are mixed with a frequency-modulated local oscillator (LO) to generate the RF signal driving the AOD.
        (b) Illustration of the collective frequency shift $\Delta f(t)$ applied to the multitone RF signal, preserving the frequency spacing $\delta f$ and the optimized relative phase configuration of the individual tones.
        (c) Survival probability of the moving array as a function of the peak speed, for frequency ramps generated by digital synthesis on the AWG (grey squares) and with the IQ mixer (red circles). The lines are guides to the eye. (d) Position and (e) speed of the array as a function of time, calculated from the programmed motion profile without a constant-velocity segment. The time is normalized to the duration of the move, the position to the total distance and the speed to the peak speed. The inset shows the range around the peak speed that is marked by the grey box.
    }
    \label{TweezerModulation}
\end{figure}

The motion of the dynamic array consists of an acceleration from rest to the peak speed $v$ in a time $T_a$ and a mirrored deceleration back to rest [Fig.~\ref{TweezerModulation}(d,e)]. For the drive-by gates, we add a segment at constant velocity between the two, during which the gates are performed. During the acceleration ($0\leq t\leq T_a$), the position of the array follows
\begin{equation}
x(t)=vT_a\left[\frac{1}{2}\left(\frac{t}{T_a}\right)^2-\frac{1}{4\pi^2}\left(1-\cos\frac{2\pi t}{T_a}\right)\right],
\end{equation}
which corresponds to an acceleration $\ddot{x}(t)=(v/T_a)\left[1-\cos(2\pi t/T_a)\right]$. The acceleration and its derivative vanish at both ends, such that the velocity joins the constant-velocity segment smoothly. Even without a constant-velocity segment, the speed stays within 1\% of $v$ over $\approx23$\% of the total distance, independent of $v$. At $v\approx0.55$ m/s and a total travel of $\approx144$ $\mu$m, this corresponds to $\approx33$ $\mu$m and $\approx60$ $\mu$s. For example, at $v\approx0.55$ m/s with $T_a=215$ $\mu$s, the acceleration distance is $vT_a/2\approx60$ $\mu$m and the peak acceleration is $2v/T_a\approx5\times10^3$ m/s$^2$. The duration of the constant-velocity segment is varied between experiments to accommodate the number of Rydberg pulses that are applied at the peak speed, for instance for GHZ states of different size.

In a harmonic approximation, moving a trap with acceleration $a(t)$ excites $\Delta N=m|\tilde{a}(\omega_r)|^2/(2\hbar\omega_r)$ motional quanta~\cite{Bluvstein2022}, where $m$ is the atomic mass and $\tilde{a}(\omega_r)$ is the Fourier transform of $a(t)$ at the radial trap frequency $\omega_r$. For our trajectory, this gives $\Delta N<0.1$ at $v\approx0.55$ m/s and $\Delta N\lesssim2$ up to 0.9 m/s, which is negligible compared to the axial heating observed in Fig.~\ref{Figure2}(d). We instead attribute the heating and loss above $\approx0.6$ m/s to the lensing effect described above, which displaces the traps along the axial direction.

To generate the tweezer array, we optimize the relative phases of the RF tones driving the AOD to minimize intermodulation products arising from nonlinearities in the high-power RF amplification chain and the piezoelectric transducer of the AOD~\cite{Endres2016}. Maintaining this optimized phase configuration during transport is essential for suppressing unwanted fluctuations in the trap intensities.

Ideally, the collective translation of the tweezer array is achieved by applying an identical frequency ramp $\Delta f(t)$ to all RF tones, as illustrated in Fig.~\ref{TweezerModulation}(b), yielding
\begin{equation}
    V(t)=\sum_{j=1}^{N} A_{j}
    \cos\left[2\pi\int_0^t
    \left(f_{j}+\Delta f(\tau)\right)d\tau+\phi_{j}\right].
    \label{eq:ideal_ramp}
\end{equation}
Since the frequency shift is identical for all tones, the optimized relative phase configuration is preserved throughout the transport.

In our digital synthesis with an arbitrary waveform generator (AWG), frequency ramps are generated by concatenating multiple periodic waveform segments. The finite frequency resolution of the AWG and the periodic boundary conditions of individual segments can introduce small phase errors that perturb the optimized phase configuration. Although finite frequency resolution is also inherent to direct digital synthesis (DDS), synchronized multichannel DDS systems can potentially circumvent this issue by applying identical frequency tuning word increments to all channels, making the associated frequency quantization errors common-mode.

To overcome this limitation, we use an IQ mixer to decouple the generation of the static multitone waveform from the frequency ramp, as shown in Fig.~\ref{TweezerModulation}(a). Equation~\eqref{eq:ideal_ramp} can be rewritten as
\begin{equation}
    V(t)=\mathrm{Re}\left[
    e^{i2\pi\int_0^t\Delta f(\tau)\,d\tau}
    \sum_{j=1}^{N} A_j e^{i(2\pi f_j t+\phi_j)}
    \right].
\end{equation}
The static multitone waveform is supplied to the I and Q inputs of the mixer, while the frequency ramp is applied to the local oscillator (LO). This configuration requires only a single frequency ramp, independent of the number of tweezers in the array.

We compare the survival of the moving array for digital AWG synthesis and for the IQ mixer (Analog Devices LTC5598) in Fig.~\ref{TweezerModulation}(c). With digital synthesis, some sites of the moving array have a much lower survival than the others, even at low speed. We speculate that these outlier losses are caused by intermodulation of the RF tones. With the IQ mixer, the survival is similar for all sites, which improves the baseline of the average survival. The survival shown includes the loss during imaging.

\subsection{Rydberg laser system and pulse control}
\label{App:rydberg}
The Rydberg excitation light at $\approx302$ nm is generated by a frequency-quadrupled diode laser system (Toptica TA-FHG Pro). To prolong the lifetime of the laser system, we added an RF switch to control the EOM drive in the FHG cavity locking system, such that the cavity is locked only during a time window around the Rydberg excitation pulses, with a duty cycle of approximately $40\%$.

\begin{figure}[t!]
    \centering
    \includegraphics{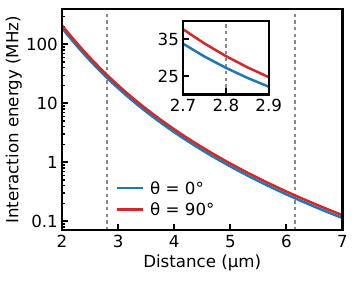}
    \caption{
        \textbf{Rydberg pair interaction.} Calculated interaction energy of two Rydberg atoms as a function of interatomic spacing, for the pair axis along ($\theta=0^\circ$, blue) and perpendicular to ($\theta=90^\circ$, red) the magnetic field. The vertical dashed lines mark the distance of 2.8 $\mu$m at which the gates are performed and the distance of 6.15 $\mu$m between neighboring atoms within each array. The inset shows the region around the gate distance on a linear scale.
        \label{FigureInteraction}
    }
\end{figure}

We excite the atoms to the $F=1/2$, $m_F=-1/2$ state of the $6sns$ ($L=0$) Rydberg series with an effective principal quantum number of $\nu\approx50.3$. Figure~\ref{FigureInteraction} shows the calculated interaction energy of two atoms in this state at our magnetic field of 120 G~\cite{Peper2024}. The interaction depends weakly on the angle $\theta$ between the interatomic axis and the magnetic field, which is oriented along the arrays. The interaction is $\approx12\%$ larger at $\theta=90^\circ$ than at $\theta=0^\circ$.

\begin{figure*}[t]
    \centering
    \includegraphics{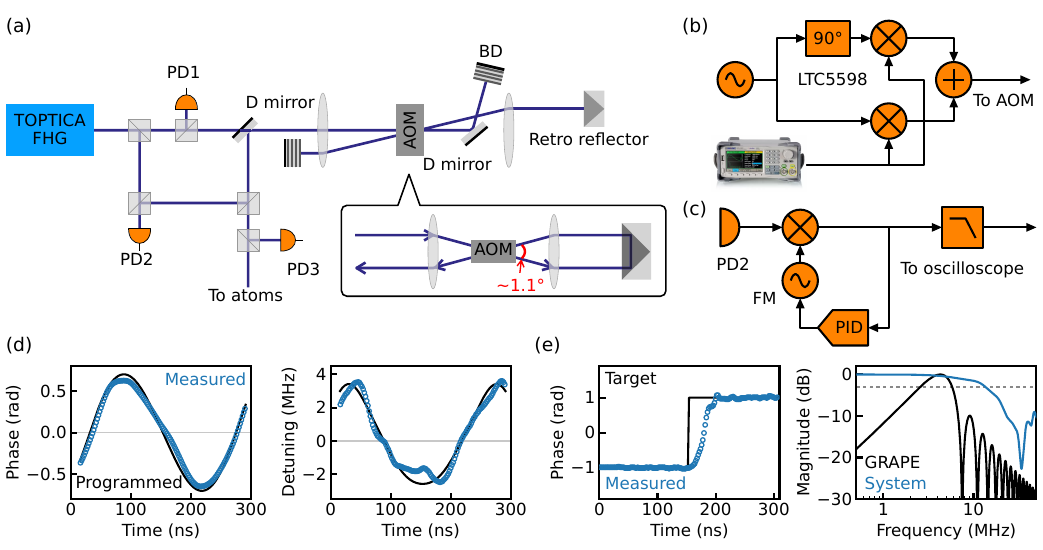}
    \caption{\textbf{Rydberg laser system.}
    (a) Optical layout of the 302 nm laser system. The output of the TOPTICA TA-FHG laser is frequency shifted by an AOM in a vertical bow-tie-like double-pass configuration, as illustrated in the inset. PD1 and PD3 monitor the continuous-wave (CW) and pulsed optical powers, respectively, while PD2 detects the optical beat note between the phase modulated and unmodulated beams. (b) RF modulation of the AOM using an IQ modulator (LTC5598), enabling programmable amplitude, phase, and frequency control of the Rydberg excitation pulses. (c) Optical phase detection circuit. The beat-note signal is mixed with an RF reference, with a sub-kHz bandwidth PID feedback loop acting on the reference frequency to maintain phase quadrature. The demodulated phase of the Rydberg pulse is low-pass filtered to remove the RF components and recorded by an oscilloscope. (d) Programmed (black lines) and measured (blue open circles) optical phase (left) and instantaneous detuning (right) of a GRAPE-optimized Rydberg pulse. The instantaneous detuning is extracted from the time derivative of the optical phase using local polynomial fits. (e) Phase modulation step response (left), with the target (black line) and the measured phase (blue open circles), and corresponding frequency response (right). The frequency response (blue) is obtained by Fourier transforming the time derivative of the measured step response and is compared with the normalized Fourier spectrum of the GRAPE phase waveform (black). The dashed horizontal line indicates the $-$3 dB level, corresponding to an effective phase modulation bandwidth of approximately 14 MHz.}
    \label{fig:RydbergLaserSystem}
\end{figure*}

To realize the CZ pulse, which we optimize with gradient ascent pulse engineering (GRAPE), the laser phase and intensity need to be well-controlled within the short pulse duration, which requires fast frequency and amplitude modulation using an AOM (BRIMROSE CQF-150-100-399). However, due to the momentum of the RF photons, the AOM introduces a frequency-dependent shift to the k-vector of the beam, causing beam pointing changes during the frequency modulation of the pulse. 
Previous experiments have used either a cascaded AOM system~\cite{Madjarov2020} or additional fiber coupling through a short UV-compatible optical fiber~\cite{Ma2023}, which has a limited lifetime and introduces additional phase and polarization drifts.

Our system uses a double-pass AOM configuration to resolve the beam alignment issue. As shown in Fig.~\ref{fig:RydbergLaserSystem}(a), the beam passes through the AOM twice in opposite directions, such that the two momentum kicks cancel each other. However, the UV AOM only works with vertical polarization, and we are not aware of commercially available Faraday rotators at 302 nm. The bow-tie-like configuration allows us to double-pass the AOM without manipulating the beam polarization. We achieve an overall efficiency of approximately $50\%$, including losses from the aluminum D-shaped mirrors and the retro-reflector.

The CW output power of the FHG laser is monitored by PD1 and actively stabilized by modulating the current of the tapered amplifier inside the TOPTICA TA-FHG laser. The laser pulse intensity is monitored in real time on an oscilloscope using a homemade wideband photodetector incorporating a Thorlabs FDS015 photodiode, with a detection bandwidth of 200 MHz.

To achieve a sufficiently high modulation bandwidth, the beam is focused to a waist of approximately 55 $\mu$m inside the AOM in the bow-tie-like configuration. The input and retro-reflected beams are carefully aligned to overlap at the same position within the crystal to avoid phase modulation errors caused by the finite propagation speed of the acoustic wave in the crystal. For the modulation electronics, an IQ mixer (LTC5598) with a modulation bandwidth of more than 400 MHz is used to modulate the RF tone that drives the AOM, using an externally triggered arbitrary waveform generator (SIGLENT SDG1062X). To monitor the phase modulation, a phase-locked loop (PLL) with a sub-kHz bandwidth is used to track the beat note between the AOM output and the unshifted laser output. The 300 MHz beat note is detected by a homemade photodetector with a bandwidth of 1 GHz, incorporating a decapped Thorlabs FDS015 photodiode.

We calibrate the phase monitoring circuit using a phase-shift-keyed (PSK) RF signal and observe good agreement between the programmed and measured phase modulation waveforms, as shown in Fig.~\ref{fig:RydbergLaserSystem}(d). The GRAPE-optimized phase waveform shown here is identical to that used for the CZ gate in this work. The instantaneous detuning ranges from $-2.5$ to $3.6$~MHz, well within the $\pm40$~MHz tuning range of the double-pass AOM configuration.

To characterize the phase modulation bandwidth, we programmed the AWG driving the IQ modulator to generate a phase step from $-1$ to $+1$~rad. The target and measured phase waveforms are shown in the left panel of Fig.~\ref{fig:RydbergLaserSystem}(e). By Fourier transforming the first time derivative of the measured step response, we obtain the transfer function of the phase modulation system, which incorporates the frequency responses of the AWG, the IQ modulator, and the AOM, as well as the effect of the finite acoustic transit time across the optical beam. The resulting $-3$~dB modulation bandwidth is approximately 14~MHz. As shown in the right panel of Fig.~\ref{fig:RydbergLaserSystem}(e), a comparison with the Fourier spectrum of the GRAPE-optimized phase waveform reveals that most of its spectral weight lies within the measured modulation bandwidth.

\subsection{Single-qubit gate benchmarking}
\label{App:sqbm}
Single-qubit rotations of the metastable nuclear spin qubit are driven with a single monochromatic beam at 1389 nm, detuned from the $^3D_1$ state, at a ``magic'' condition where the differential light shift of the qubit states cancels their Zeeman splitting during the pulse~\cite{Li2025}. At our magnetic field of 120 G, the qubit states are split by $\approx137$ kHz, corresponding to a Larmor period of $\approx7.3$ $\mu$s. Z-rotations hence are applied virtually by waiting for a fraction of the Larmor period between Raman pulses.

\begin{figure}[t!]
    \centering
    \includegraphics{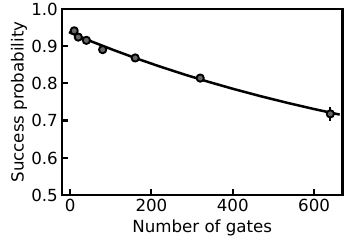}
    \caption{
        \textbf{Single-qubit gate benchmarking.} Probability of measuring the expected final state after random sequences of $N$ Raman $\pi/2$ rotations. Points are the mean over ten random sequences at each length; error bars give the standard error over those sequences. The line is a fit to $Ae^{-N/\tau}+1/2$.
        \label{FigureSQBM}
    }
\end{figure}

We benchmark these rotations on stationary atoms with random sequences of $\pi/2$ rotations about the $x$ and $y$ axes, each ending with a recovery gate that returns the qubit to a basis state. We use ten random sequences for each total number of gates $N$. Figure~\ref{FigureSQBM} shows the probability of measuring the expected final state. A fit to $Ae^{-N/\tau}+1/2$ gives $\tau=943(69)$ gates, corresponding to a contrast decay of $1-e^{-1/\tau}=0.106(8)$\% per gate.

\subsection{Spin-resolved readout}
\label{App:readout}
To read out the qubit while ensuring robustness against errors of the clock $\pi$-pulse, for example due to a higher temperature of the atoms, we use two rounds of clock pulses. We first map $|1\rangle$ to $|g_-\rangle$ with a clock $\pi$-pulse, while $|0\rangle$ remains in $^3P_0$. A global $\pi$-pulse on the ground-state nuclear spin then transfers $|g_-\rangle$ to the $m_F=+1/2$ state $|g_+\rangle$, and a second clock $\pi$-pulse maps the atoms that the first one left in $|1\rangle$~\cite{Li2025}. We image the ground-state atoms, depump the metastable atoms to the ground state and take the final image. Atoms that are already in the ground state before the mapping would be assigned to $|0\rangle$ or $|1\rangle$ depending on their nuclear spin. In the CZ benchmarking and the Bell pair circuits, we therefore remove them with a 50-$\mu$s blast pulse before the first clock pulse.

In the circuits for the parity oscillations of the GHZ states, the ancilla and the data atoms are read out separately while the ancilla moves at $\approx0.55$ m/s. After the last CZ gate and a global $\pi/2$ pulse, we map the ancilla with clock pulses that are resonant only with the moving atoms. A second global $\pi/2$ pulse, which serves as the analysis pulse for the parity measurement, then rotates the data qubits, but does not act on the ancilla population in the ground state. Finally, we map the data atoms with clock pulses that are resonant only with the stationary atoms. The blast pulse would have to be applied before the ancilla is mapped, and the ancilla would travel $\approx27$ $\mu$m during this pulse. We therefore apply the blast pulse only after the initial clock pulse in the GHZ circuits.

\subsection{Error budgets}
\subsubsection{CZ gate}
\label{App:czbudget}
We simulate the SSB sequences used for Fig.~\ref{Figure4}(a) with one error source at a time and all other operations ideal, and fit the simulated $P_{|11\rangle}$ in the same way as the data to obtain the error per CZ gate from each source (Table~\ref{TableS1}). For the Rydberg dephasing entry, we assume a quasi-static detuning (shot-to-shot) on each atom, set by the measured Rydberg coherence time $T_2^*$. The simulation uses the experimental parameters, and assumes an ideal time-optimal pulse with square amplitude and perfectly implemented phase modulation. The temperature ranges are estimates that allow for site-to-site variation. They are based on various temperature measurements throughout the course of this work, under slightly varying experimental conditions. All entries are calculated with spin-resolved detection, as defined in the main text.
\begin{table}[t!]
    \caption{
        \textbf{Error budget for the CZ gate.} Contributions to the error per CZ gate read by the SSB sequences. The thermal entries are for temperatures of 3--8 $\mu$K (radial) and 3--10 $\mu$K (axial). These correspond to rms displacements of each atom of 0.06--0.11 $\mu$m (radial) and 0.64--1.2 $\mu$m (axial). The axial displacements increase the spacing of the pair from 2.8 $\mu$m by 0.14--0.41 $\mu$m on average. The total is $1-\prod_i(1-\epsilon_i)$ over the main entries $\epsilon_i$. Entries without a value (--) are not estimated by the calculation.
        \label{TableS1}
    }
    \begin{ruledtabular}
    \begin{tabular}{lc}
        Error source & Error (\%) \\
        \hline
        Finite blockade (27 MHz) & 1.1--3.4 \\
        \quad Atoms at fixed positions & 0.25 \\
        \quad Thermal spread (radial) & 0.09--0.28 \\
        \quad Thermal spread (axial) & 0.72--2.9 \\
        Rydberg dephasing ($T_2^*{=}2.7(3)$ $\mu$s) & 0.17(4) \\
        \quad Doppler shifts & 0.04--0.10 \\
        \quad Laser phase noise & -- \\
        \quad Electric-field noise & -- \\
        \quad Rydberg decay & 0.03 \\
        Intensity noise & -- \\
        \hline
        Total & 1.2--3.5 \\
        Measured & 2.1(5) \\
    \end{tabular}
    \end{ruledtabular}
\end{table}

\subsubsection{GHZ states}
\label{App:ghzbudget}

For the ancilla-mediated creation of GHZ states, the $Z$-basis histogram gives the populations $P_{0}=\rho_{0\cdots0,0\cdots0}$ and $P_{1}=\rho_{1\cdots1,1\cdots1}$, and a global $\pi/2$ analysis pulse of phase $\theta$ applied before the parity measurement $\Pi=Z^{\otimes N}$ gives the fringe $P(\theta)=\sum_{k}e^{-i(N-2k)\theta}S_{k}$, with $S_{k}=\sum_{|\vec{y}|=k}\rho_{\vec{y},\bar{\vec{y}}}$ summed over computational states of Hamming weight $k$ and $\bar{\vec{y}}$ the bitwise complement of $\vec{y}$. Only the highest harmonic carries the $N$-body coherence, $S_{0}=\rho_{0\cdots0,1\cdots1}$, and the fidelity with respect to the phase-matched GHZ state is
\begin{equation}
  \mathcal{F}=\tfrac{1}{2}\left(P_{0}+P_{1}\right)+\left|S_{0}\right| .
\end{equation}
For $N\geq 3$ the residual harmonics $N-2k$ with $k\geq 1$ oscillate rather than contributing a constant offset, so the raw fringe contrast is \emph{not} equal to $2|S_{0}|$ and may exceed or fall short of it depending on the relative phases of the $S_{k}$. Positivity of $\rho$ bounds the discrepancy by the leakage population, $\big|C-2|S_{0}|\big|\le 1-P_{0}-P_{1}$. $S_{0}$ can be extracted by projection onto the top harmonic, $S_{0}=M^{-1}\sum_{j}P(\theta_{j})e^{iN\theta_{j}}$, sampling $\theta_{j}=\pi j/M$ with $M\geq N+1$. The parity contrasts in the main text are the amplitudes of this highest harmonic, obtained from fits to the oscillations in Fig.~\ref{Figure4}(e). For $N=4$, the contrast of 30(3)\% exceeds the maximum of $2\times(1/2)^4=12.5$\% for fully separable states.

We evaluate the contributions of the error sources in the same way, by simulating the full sequence of $N$ drive-by CZ gates (Table~\ref{TableS2}). Compared to the CZ benchmarking on stationary atoms, we increase the upper bound of the temperature range to account for heating from the drive-by trajectory. For the Rydberg dephasing entry, the detuning is drawn anew at every Rydberg pulse. The cross-talk entry represents the effect of the residual interaction between neighboring data atoms, which are excited together by the global Rydberg pulse. The tweezers of the data atoms remain on during the Rydberg pulses; we estimate the resulting detuning noise from the difference between the two CZ benchmarking results in Fig.~\ref{Figure4}(a) and apply it as a random detuning on each data atom at each pulse. The global Rydberg pulse also acts on the data atoms that do not take part in the gate; we estimate this effect by adding a random phase on each of these atoms at each pulse, with a size estimated from the CZ benchmarking data. The readout error is the effect of misidentifying bright and dark atoms in the image of the data atoms and the ancilla, with rates obtained from the photon-count histograms; other state preparation and measurement (SPAM) errors are not included. The Rydberg decay entry does not include decay to the ground state. All entries are calculated with spin-resolved detection, as defined in the main text. At the upper end of the temperature ranges, the total is already close to the measured infidelity without these SPAM errors. The large SPAM errors described in the main text therefore likely bound the axial temperature to be lower than the upper limit of 15 $\mu$K.
\begin{table}[t!]
    \caption{
        \textbf{Error budget for the GHZ states.} Infidelity of the GHZ state from each error source for $N$ data atoms. The thermal entries are for temperatures of 3--10 $\mu$K (radial) and 3--15 $\mu$K (axial). These correspond to rms displacements of each atom of 0.06--0.12 $\mu$m (radial) and 0.64--1.4 $\mu$m (axial). The axial displacements increase the spacing of each gate pair from 2.8 $\mu$m by 0.14--0.58 $\mu$m on average. The total is $1-\prod_i(1-\epsilon_i)$ over the main entries $\epsilon_i$. Entries without a value (--) are not estimated by the calculation.
        \label{TableS2}
    }
    \begin{ruledtabular}
    \begin{tabular}{lccc}
        & \multicolumn{3}{c}{Infidelity (\%)} \\
        Error source & $N=2$ & $N=3$ & $N=4$ \\
        \hline
        Finite blockade (30 MHz) & 3.9--20 & 5.7--28 & 7.4--36 \\
        \quad Atoms at fixed positions & 1.0 & 1.5 & 2.0 \\
        \quad Thermal spread (radial) & 0.2--0.8 & 0.3--1.3 & 0.5--1.9 \\
        \quad Thermal spread (axial) & 2.7--19 & 3.9--26 & 5.0--33 \\
        Rydberg dephasing ($T_2^*{=}2.7(3)$ $\mu$s) & 0.7(2) & 1.4(3) & 2.5(6) \\
        \quad Doppler shifts & 0.2--0.5 & 0.3--1.1 & 0.6--2.0 \\
        \quad Laser phase noise & -- & -- & -- \\
        \quad Electric-field noise & -- & -- & -- \\
        \quad Rydberg decay & 0.10 & 0.22 & 0.38 \\
        Intensity noise & -- & -- & -- \\
        Cross-talk among data atoms & 0.03 & 2.6 & 7.6 \\
        Tweezer light shift\footnote{Estimated from the difference between the two CZ benchmarking results in Fig.~\ref{Figure4}(a); the super- and subscripts reflect the uncertainty of this difference.} & $3.5^{+2.2}_{-2.3}$ & $8.0^{+4.8}_{-5.2}$ & $14^{+8}_{-9}$ \\
        Phase error on non-gate atoms & 2.4 & 6.9 & 12 \\
        Readout error & 0.9 & 1.4 & 2.7 \\
        \hline
        Total & 11--26 & 24--41 & 39--57 \\
        Measured & 26(2) & 44(2) & 59(3) \\
    \end{tabular}
    \end{ruledtabular}
\end{table}

\subsection{CZ infidelity at different speeds}
\subsubsection{Uncompensated Doppler shift}
\label{App:czdoppler}

\begin{figure}[t!]
    \centering
    \includegraphics{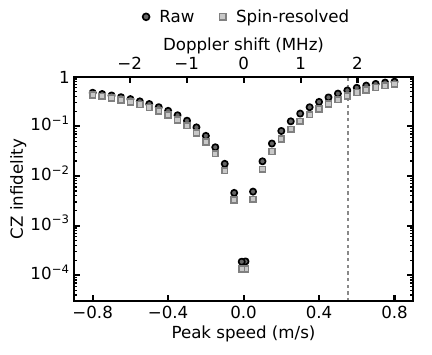}
    \caption{
        \textbf{Calculated CZ infidelity at different speeds.} Infidelity of the CZ gate as a function of the peak speed of the moving atom (bottom axis) and of the corresponding Doppler shift (top axis), with the Doppler shift as the only imperfection. We show the raw infidelity (black circles) and the infidelity with spin-resolved detection, as defined in the main text (grey squares). The vertical dashed line marks the peak speed used for the drive-by gates in this work; positive speeds correspond to motion along the propagation direction of the Rydberg beam, as in this work.
        \label{FigureCZSpeed}
    }
\end{figure}

We calculate the effect of the Doppler shift on an uncompensated CZ gate as a function of the speed of the moving atom (Fig.~\ref{FigureCZSpeed}). The calculation uses the experimental values of the Rabi frequency (4.2 MHz) and of the Doppler shift of the moving atom (3.3 MHz per m/s), and assumes an ideal time-optimal gate~\cite{Evered2023,Ma2023} with the pulse detuning set to the stationary atom. The single-qubit phases are kept at the values calibrated for stationary atoms, the blockade is assumed to be infinite, and no other error source is considered. At the peak speed of 0.55 m/s used for the drive-by gates in this work, the infidelity is 53\% when the atom moves along the propagation direction of the Rydberg beam, as in this work, and 32\% for the opposite direction (41\% and 28\% with spin-resolved detection).

\subsubsection{Doppler-free beam}
\label{App:czdopplerfree}

\begin{figure*}[t!]
    \centering
    \includegraphics{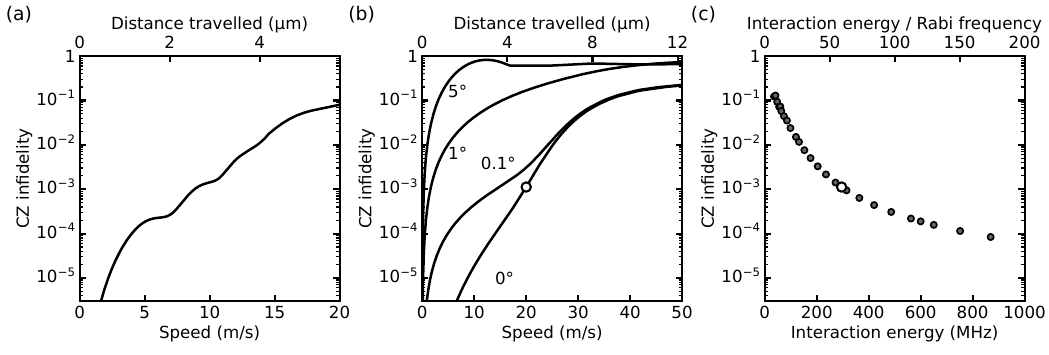}
    \caption{
        \textbf{Calculated CZ infidelity with the Rydberg beam perpendicular to the motion.} (a) Infidelity of the CZ gate as a function of the speed of the moving atom (bottom axis) and of the distance travelled during the pulse (top axis), for the parameters of this work and a beam exactly perpendicular to the motion. (b) Same as (a), for a closest approach of 2.0 $\mu$m, an interaction of 296 MHz and a Rabi frequency of 5 MHz, and for a beam tilted from the perpendicular by the angle written on each line. The lines are averaged over an oscillation with speed (see text) above 10.7 m/s in (a) and above 3 m/s in (b). (c) Infidelity at 20 m/s with the beam perpendicular to the motion, as a function of the interaction energy of the two atoms at the closest approach (bottom axis) and of its ratio to the Rabi frequency (top axis). The interaction energy is varied by multiplying the one used in (b) by a constant factor at every distance. For each value, the pulse is re-tuned for stationary atoms at a fixed duration. The open circles in (b) and (c) mark the same case.
        \label{FigureCZDopplerFree}
    }
\end{figure*}

With the Rydberg beam perpendicular to the motion, the gate is free of the Doppler shift, and its speed is limited by the change of the interaction as the moving atom passes the stationary atom. We calculate the CZ infidelity in this geometry as a function of the speed, neglecting the thermal motion of the atoms. The moving atom passes the stationary atom on a straight line at constant speed, with the closest approach at the middle of the pulse. For the parameters of this work, a closest approach of 2.8 $\mu$m with an interaction of 30.4 MHz and a Rabi frequency of 4.2 MHz, the motion alone adds a calculated infidelity of $4\times10^{-6}$\% at 0.55 m/s, and 0.1\% at $\approx9$ m/s [Fig.~\ref{FigureCZDopplerFree}(a)]. At 0.55 m/s, the atom moves by only $\pm80$ nm about the closest approach during the pulse, which changes the spacing of the pair by at most $\approx1$ nm. This is much smaller than the change caused by the axial thermal spread (Table~\ref{TableS1}). We then consider a stronger interaction, with a closest approach of 2.0 $\mu$m and a Rydberg state with $\nu\approx52.3$, as used for recent high-fidelity CZ gates with $^{171}$Yb atoms~\cite{Liu2026} [Fig.~\ref{FigureCZDopplerFree}(b)]. The interaction is calculated~\cite{Peper2024} for two $^{171}$Yb atoms in the $F=1/2$, $m_F=-1/2$ state of the $L=0$ Rydberg series, at a magnetic field of 120 G perpendicular to the interatomic axis, and is 296 MHz at the closest approach. As above, we assume an ideal time-optimal gate, here at a Rabi frequency of 5 MHz, with the single-qubit phases kept at the values calibrated for stationary atoms and no other error source. At high speeds we average over an oscillation of the infidelity with speed, which is an artifact of the idealized calculation with a square pulse and atoms at fixed positions. We also consider a beam tilted from the perpendicular by an angle $\alpha$, which leaves an uncompensated Doppler shift of 3.3 MHz per m/s $\times\sin\alpha$ on the moving atom. With the beam perpendicular to the motion, the infidelity reaches 0.1\% at 20 m/s, where the atom travels 4.9 $\mu$m during the pulse. At this speed, the infidelity decreases with increasing interaction, from 0.11\% at 296 MHz to 0.019\% at 600 MHz [Fig.~\ref{FigureCZDopplerFree}(c)].

\begin{figure}[t!]
    \centering
    \includegraphics[width=\columnwidth]{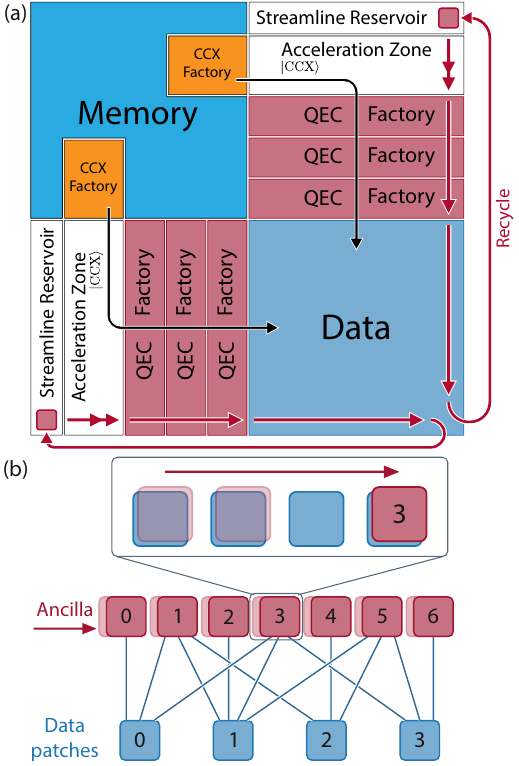}
    \caption{\textbf{QPU layout in the streaming architecture and batched Steane QEC.}
        (a) The $4\,\mathrm{mm}^2$ atom array with $10\,\mu\mathrm{m}$ atom spacing comprises the data zone (light blue), the streaming QEC zone (red and white), the CCX factories (orange), and the memory (cyan). The data zone contains $11\times 11$ surface-code patches of distance $d=9$.
        Atoms from the streamline reservoir (red arrows) undergo high acceleration (double arrowhead) before entering the QEC factories. The factories prepare $\ket{0}_L$ or $\ket{+}_L$ ancillas for Steane error correction in the data zone. After readout, the atoms return to the reservoir. The magic states are prepared in the CCX factory and pushed into the acceleration zone after cultivation and distillation. The magic states (black arrows) undergo lower acceleration to preserve the logical information.
        (b) Batched Steane QEC with a $[7,4,3]$ Hamming code. Seven ancilla patches (red) stream past four data patches (blue) from left to right. Each blue line represents a transversal CNOT gate. The zoom-in plot at ancilla~3 shows the ancilla at data patch~3 after interacting with patches~0 and~1 (shaded positions). Its measurement gives the bitwise parity of the syndromes of these three data patches.}
    \label{fig:streaming-qpu}
\end{figure}

\subsection{QPU layout in the streaming architecture}\label{app:streaming-qec}

In Fig.~\ref{fig:streaming-qpu}(a), we show the layout of a quantum processing unit (QPU) in a $4\,\mathrm{mm}^2$ atom array with $10\,\mu\mathrm{m}$ atom spacing as assumed in Fig.~\ref{fig:surface-code-qec-factory}(a). To run a fault-tolerant algorithm, we assume that each logical qubit is encoded in a surface code of distance $d=9$. We divide the QPU into four zones, (1) the data zone (light blue), (2) the streaming QEC zone (red and white), (3) the non-Clifford gate factories (orange), and (4) the memory (cyan).

As suggested in Fig.~\ref{Figure1}(a), all syndrome extraction circuits (SECs) in the data zone are replaced by Steane error correction. We load fresh atoms and return recycled atoms after readout into the streamline reservoir. Since the atoms do not need to preserve any quantum information or entanglement before entering the QEC factory, they can undergo high acceleration in deep tweezers in the acceleration zone regardless of the heating, as long as they remain trapped and can be recooled before reaching the factory. The atoms then stream through the QEC factory, which prepares logical ancillas in $\ket{0}_L$ or $\ket{+}_L$, and enter the data zone for the Steane error correction. The magic states for all non-Clifford gates are prepared through cultivation and distillation in the CCX factory, which has 12 logical qubits and can distill at least one $\ket{\mathrm{CCX}}$ state from the cultivated $\ket{T}$ states. After cultivation and distillation, the magic state is pushed into the acceleration zone (with lower acceleration to preserve the logical information) and sent to the data block.

Since the moving $\ket{0}_L$ or $\ket{+}_L$ patches pass through all the logical qubits in a column or row, they can interact with multiple data patches without additional transport. Therefore, standard Steane error correction can be replaced by batched Steane error correction~\cite{Xu2025Batched}, as shown in Fig.~\ref{fig:streaming-qpu}(b). In this example, we batch the syndrome extraction of four data patches using a $[7,4,3]$ Hamming code. Seven ancilla patches pass through the four data patches with different connectivity. For example, ancilla~3 connects to data patches~0, 1, and~3. As it passes each of these patches, we apply a transversal CNOT gate. After ancilla~3 passes all four data patches, its measurement gives the bitwise parity of the syndromes of data patches~0, 1, and~3 for use in the batched syndrome extraction.

\section{Supplementary Information}

\subsection{Electric field control}
\begin{figure}[t!]
    \centering
    \includegraphics{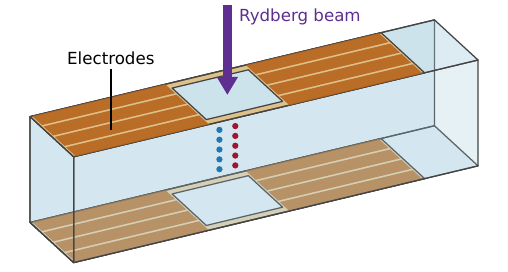}
    \caption{
        \textbf{Glass cell and electrodes.} The Rydberg beam (purple) enters through the top face of the glass cell and propagates along the static (blue) and dynamic (red) arrays. Eight electrodes on the top face and eight on the bottom face control the electric field. Their board also wraps around the sides, with openings for the objectives (not shown). Atom number, atom size and beam width are illustrative.
        \label{GlassCell}
    }
\end{figure}

Our science chamber is made of uncoated fused silica. Unlike rubidium, which can form a conductive adsorbate layer on glass surfaces and thereby screen static electric fields, ytterbium has a much lower vapor pressure at room temperature. Combined with the use of a separate 2D MOT chamber, this makes substantial ytterbium deposition on the inner surfaces of the science chamber unlikely. Consequently, we expect limited electrostatic screening from adsorbed ytterbium. Furthermore, the 302~nm light used for single-photon Rydberg excitation may induce surface charging through photoelectric processes. We note that our Rydberg beam enters through the top face of the cell, which is much closer to the atoms than the end face (see Fig.~\ref{GlassCell}). Additional stray electric fields may arise from a nonuniform distribution of adsorbate-induced dipoles on nearby surfaces.

In our initial experiments, we observed spectrally featureless loss of metastable $^{171}$Yb atoms upon illumination with the 302~nm laser near Rydberg transitions with an effective principal quantum number of $\nu\approx55$. After ruling out issues with the laser and magnetic field, we gradually decreased the laser frequency and identified a broad Rydberg loss feature spanning several hundred megahertz near $\nu\approx26.2$.

These observations suggest the presence of a substantial stray electric field inside the science chamber. However, attempts to detect this field around the chamber using a homemade field mill were unsuccessful, presumably due to the limited electric flux through the sensor. To further characterize the stray electric field, we installed a pair of external electrodes consisting of two rectangular loops of 10~AWG wire placed above and below the science chamber. By monitoring a Rydberg transition near $\nu\approx30$ while scanning the applied electrode voltage, we observed a local minimum in the transition frequency at approximately 300~V, suggesting a stray electric field component along the electrode axis on the order of 40~V/cm at the position of the atoms. Several weeks after this measurement, the field had drifted upward to approximately 100~V/cm, which we attribute to a change in the humidity in our lab.

We subsequently designed a set of PCB-based external electrodes with 16 independently addressable nodes, enabling control of the electric field along all three spatial axes as well as the electric field gradient along the vertical axis. However, compensating for the large stray electric field required electrode voltages of several hundred volts, resulting in significant dielectric absorption and subsequent temporal drift of the electric field. Operation at such high voltages also made the electric field highly sensitive to changes in ambient humidity.

To neutralize the accumulated charges on the inner surfaces of the chamber, we backfilled the vacuum system with high-purity nitrogen gas to atmospheric pressure and irradiated the gas with X-rays. The X-rays ionize the nitrogen gas inside the chamber, generating free electrons and positive ions. These charge carriers are attracted to oppositely charged regions on the inner surfaces of the chamber, thereby neutralizing the accumulated surface charges. We irradiated the chamber for approximately 100~s using a dental X-ray source (RAY IMAGING RV-210RH) with a tube voltage of 60~kV and a tube current of 2.5~mA. The tube voltage was chosen to ensure sufficient X-ray transmission through the 4-mm-thick fused silica walls. The chamber was subsequently pumped back down to ultrahigh vacuum (UHV) without requiring an additional bakeout. Using Rydberg transitions near $\nu\approx55$, we determined the electrode voltages required to compensate for the residual stray electric field. Based on the simulated electrode sensitivities, we extracted residual electric field components of 0.88, 0.20, and 0.59~V/cm along the vertical and two horizontal axes, respectively. This procedure reduced the stray electric field by nearly two orders of magnitude.

In addition to the charges accumulated on the inner surfaces of the chamber, we also observe charge buildup on the outer surfaces, which we attribute to the photoelectric effect induced by the Rydberg and 399 nm MOT laser beams. Continuous operation of the experiment over several hours can lead to sufficient charge accumulation to shift the Rydberg transition frequency by approximately 2~MHz at $\nu\approx54$. To limit the polarization of the glass, we apply the compensation voltages only around the Rydberg pulses. They are switched on 30 ms before the first pulse, with a duty cycle of $\approx2$\%. We therefore do not believe that the drift is caused by dipolar relaxation in the glass. To mitigate the drift, we installed four soft X-ray sources (SUNJE SXN-10T) near the science chamber. The X-ray sources are switched on during MOT loading and turned off before fluorescence imaging to avoid additional background counts.

Despite the substantial reduction in the stray electric field, compensating for the residual field still requires subvolt potentials on the external electrodes, leaving the gate fidelity sensitive to fluctuations in ambient humidity. Moreover, the humidifier of our lab's air handler did not work during this project, so the humidity could only be lowered. At high ambient humidity, the HVAC system holds the setpoint to within $\approx2$\% RH. At low ambient humidity, the lab follows the outside conditions, which drift by tens of \% RH over a day. We therefore took all Rydberg data presented here at high ambient humidity, when the outside weather was warm or rainy. To improve the long-term stability of the experiment, we ultimately switched from $\nu\approx54$ to $\nu\approx50$, which offers lower sensitivity to electric fields at the expense of reduced Rydberg blockade strength.

\subsection{Pulse synchronization}

The drive-by Rydberg pulse needs to be synchronized to the tweezer movement, which is controlled by the AWG waveform rather than the main experiment sequencer. Furthermore, the control of the clock laser pulses, the tweezer power and the Raman pulses is also tightly coupled to the drive-by sequences. This requires more digital control channels than the AWG's three available auxiliary outputs.

To address this issue, we developed a custom I/O expansion module to generate additional synchronized control signals from the AWG event triggers. A high-speed microcontroller (Teensy 4.1) is preprogrammed with a list of output pulses corresponding to the desired experimental sequence. Each trigger from an auxiliary output channel of the AWG prompts the microcontroller to toggle the designated output according to the preprogrammed sequence. Each output is combined with the corresponding signal from the main experimental sequencer using a logical OR gate, allowing both systems to independently control the same device.

To scan the Raman phase, we use the internal timer of the microcontroller to introduce a programmable delay of specific events relative to the AWG trigger pulse. The phase scan range and resolution are preprogrammed, and the current phase setting is monitored in real time via the serial interface.

\bibliography{library}

\begin{thebibliography}{62}%
\makeatletter
\providecommand \@ifxundefined [1]{%
 \@ifx{#1\undefined}
}%
\providecommand \@ifnum [1]{%
 \ifnum #1\expandafter \@firstoftwo
 \else \expandafter \@secondoftwo
 \fi
}%
\providecommand \@ifx [1]{%
 \ifx #1\expandafter \@firstoftwo
 \else \expandafter \@secondoftwo
 \fi
}%
\providecommand \natexlab [1]{#1}%
\providecommand \enquote  [1]{``#1''}%
\providecommand \bibnamefont  [1]{#1}%
\providecommand \bibfnamefont [1]{#1}%
\providecommand \citenamefont [1]{#1}%
\providecommand \href@noop [0]{\@secondoftwo}%
\providecommand \href [0]{\begingroup \@sanitize@url \@href}%
\providecommand \@href[1]{\@@startlink{#1}\@@href}%
\providecommand \@@href[1]{\endgroup#1\@@endlink}%
\providecommand \@sanitize@url [0]{\catcode `\\12\catcode `\$12\catcode
  `\&12\catcode `\#12\catcode `\^12\catcode `\_12\catcode `\%12\relax}%
\providecommand \@@startlink[1]{}%
\providecommand \@@endlink[0]{}%
\providecommand \url  [0]{\begingroup\@sanitize@url \@url }%
\providecommand \@url [1]{\endgroup\@href {#1}{\urlprefix }}%
\providecommand \urlprefix  [0]{URL }%
\providecommand \Eprint [0]{\href }%
\providecommand \doibase [0]{https://doi.org/}%
\providecommand \selectlanguage [0]{\@gobble}%
\providecommand \bibinfo  [0]{\@secondoftwo}%
\providecommand \bibfield  [0]{\@secondoftwo}%
\providecommand \translation [1]{[#1]}%
\providecommand \BibitemOpen [0]{}%
\providecommand \bibitemStop [0]{}%
\providecommand \bibitemNoStop [0]{.\EOS\space}%
\providecommand \EOS [0]{\spacefactor3000\relax}%
\providecommand \BibitemShut  [1]{\csname bibitem#1\endcsname}%
\let\auto@bib@innerbib\@empty
\bibitem [{\citenamefont {Bluvstein}\ \emph {et~al.}(2024)\citenamefont
  {Bluvstein}, \citenamefont {Evered}, \citenamefont {Geim}, \citenamefont
  {Li}, \citenamefont {Zhou}, \citenamefont {Manovitz}, \citenamefont {Ebadi},
  \citenamefont {Cain}, \citenamefont {Kalinowski}, \citenamefont {Hangleiter},
  \citenamefont {{Bonilla Ataides}}, \citenamefont {Maskara}, \citenamefont
  {Cong}, \citenamefont {Gao}, \citenamefont {{Sales Rodriguez}}, \citenamefont
  {Karolyshyn}, \citenamefont {Semeghini}, \citenamefont {Gullans},
  \citenamefont {Greiner}, \citenamefont {Vuleti{\'{c}}},\ and\ \citenamefont
  {Lukin}}]{Bluvstein2023}%
  \BibitemOpen
  \bibfield  {author} {\bibinfo {author} {\bibfnamefont {D.}~\bibnamefont
  {Bluvstein}}, \bibinfo {author} {\bibfnamefont {S.~J.}\ \bibnamefont
  {Evered}}, \bibinfo {author} {\bibfnamefont {A.~A.}\ \bibnamefont {Geim}},
  \bibinfo {author} {\bibfnamefont {S.~H.}\ \bibnamefont {Li}}, \bibinfo
  {author} {\bibfnamefont {H.}~\bibnamefont {Zhou}}, \bibinfo {author}
  {\bibfnamefont {T.}~\bibnamefont {Manovitz}}, \bibinfo {author}
  {\bibfnamefont {S.}~\bibnamefont {Ebadi}}, \bibinfo {author} {\bibfnamefont
  {M.}~\bibnamefont {Cain}}, \bibinfo {author} {\bibfnamefont {M.}~\bibnamefont
  {Kalinowski}}, \bibinfo {author} {\bibfnamefont {D.}~\bibnamefont
  {Hangleiter}}, \bibinfo {author} {\bibfnamefont {J.~P.}\ \bibnamefont
  {{Bonilla Ataides}}}, \bibinfo {author} {\bibfnamefont {N.}~\bibnamefont
  {Maskara}}, \bibinfo {author} {\bibfnamefont {I.}~\bibnamefont {Cong}},
  \bibinfo {author} {\bibfnamefont {X.}~\bibnamefont {Gao}}, \bibinfo {author}
  {\bibfnamefont {P.}~\bibnamefont {{Sales Rodriguez}}}, \bibinfo {author}
  {\bibfnamefont {T.}~\bibnamefont {Karolyshyn}}, \bibinfo {author}
  {\bibfnamefont {G.}~\bibnamefont {Semeghini}}, \bibinfo {author}
  {\bibfnamefont {M.~J.}\ \bibnamefont {Gullans}}, \bibinfo {author}
  {\bibfnamefont {M.}~\bibnamefont {Greiner}}, \bibinfo {author} {\bibfnamefont
  {V.}~\bibnamefont {Vuleti{\'{c}}}},\ and\ \bibinfo {author} {\bibfnamefont
  {M.~D.}\ \bibnamefont {Lukin}},\ }\bibfield  {title} {\bibinfo {title}
  {{Logical quantum processor based on reconfigurable atom arrays}},\ }\href
  {https://doi.org/10.1038/s41586-023-06927-3} {\bibfield  {journal} {\bibinfo
  {journal} {Nature}\ }\textbf {\bibinfo {volume} {626}},\ \bibinfo {pages}
  {58} (\bibinfo {year} {2024})}\BibitemShut {NoStop}%
\bibitem [{\citenamefont {Bluvstein}\ \emph {et~al.}(2026)\citenamefont
  {Bluvstein}, \citenamefont {Geim}, \citenamefont {Li}, \citenamefont
  {Evered}, \citenamefont {{Bonilla Ataides}}, \citenamefont {Baranes},
  \citenamefont {Gu}, \citenamefont {Manovitz}, \citenamefont {Xu},
  \citenamefont {Kalinowski}, \citenamefont {Majidy}, \citenamefont {Kokail},
  \citenamefont {Maskara}, \citenamefont {Trapp}, \citenamefont {Stewart},
  \citenamefont {Hollerith}, \citenamefont {Zhou}, \citenamefont {Gullans},
  \citenamefont {Yelin}, \citenamefont {Greiner}, \citenamefont
  {Vuleti{\'{c}}}, \citenamefont {Cain},\ and\ \citenamefont
  {Lukin}}]{Bluvstein2025}%
  \BibitemOpen
  \bibfield  {author} {\bibinfo {author} {\bibfnamefont {D.}~\bibnamefont
  {Bluvstein}}, \bibinfo {author} {\bibfnamefont {A.~A.}\ \bibnamefont {Geim}},
  \bibinfo {author} {\bibfnamefont {S.~H.}\ \bibnamefont {Li}}, \bibinfo
  {author} {\bibfnamefont {S.~J.}\ \bibnamefont {Evered}}, \bibinfo {author}
  {\bibfnamefont {J.~P.}\ \bibnamefont {{Bonilla Ataides}}}, \bibinfo {author}
  {\bibfnamefont {G.}~\bibnamefont {Baranes}}, \bibinfo {author} {\bibfnamefont
  {A.}~\bibnamefont {Gu}}, \bibinfo {author} {\bibfnamefont {T.}~\bibnamefont
  {Manovitz}}, \bibinfo {author} {\bibfnamefont {M.}~\bibnamefont {Xu}},
  \bibinfo {author} {\bibfnamefont {M.}~\bibnamefont {Kalinowski}}, \bibinfo
  {author} {\bibfnamefont {S.}~\bibnamefont {Majidy}}, \bibinfo {author}
  {\bibfnamefont {C.}~\bibnamefont {Kokail}}, \bibinfo {author} {\bibfnamefont
  {N.}~\bibnamefont {Maskara}}, \bibinfo {author} {\bibfnamefont {E.~C.}\
  \bibnamefont {Trapp}}, \bibinfo {author} {\bibfnamefont {L.~M.}\ \bibnamefont
  {Stewart}}, \bibinfo {author} {\bibfnamefont {S.}~\bibnamefont {Hollerith}},
  \bibinfo {author} {\bibfnamefont {H.}~\bibnamefont {Zhou}}, \bibinfo {author}
  {\bibfnamefont {M.~J.}\ \bibnamefont {Gullans}}, \bibinfo {author}
  {\bibfnamefont {S.~F.}\ \bibnamefont {Yelin}}, \bibinfo {author}
  {\bibfnamefont {M.}~\bibnamefont {Greiner}}, \bibinfo {author} {\bibfnamefont
  {V.}~\bibnamefont {Vuleti{\'{c}}}}, \bibinfo {author} {\bibfnamefont
  {M.}~\bibnamefont {Cain}},\ and\ \bibinfo {author} {\bibfnamefont {M.~D.}\
  \bibnamefont {Lukin}},\ }\bibfield  {title} {\bibinfo {title} {{A
  fault-tolerant neutral-atom architecture for universal quantum
  computation}},\ }\href {https://doi.org/10.1038/s41586-025-09848-5}
  {\bibfield  {journal} {\bibinfo  {journal} {Nature}\ }\textbf {\bibinfo
  {volume} {649}},\ \bibinfo {pages} {39} (\bibinfo {year} {2026})}\BibitemShut
  {NoStop}%
\bibitem [{\citenamefont {Radnaev}\ \emph {et~al.}(2025)\citenamefont
  {Radnaev}, \citenamefont {Chung}, \citenamefont {Cole}, \citenamefont
  {Mason}, \citenamefont {Ballance}, \citenamefont {Bedalov}, \citenamefont
  {Belknap}, \citenamefont {Berman}, \citenamefont {Blakely}, \citenamefont
  {Bloomfield}, \citenamefont {Buttler}, \citenamefont {Campbell},
  \citenamefont {Chopinaud}, \citenamefont {Copenhaver}, \citenamefont {Dawes},
  \citenamefont {Eubanks}, \citenamefont {Friss}, \citenamefont {Garcia},
  \citenamefont {Gilbert}, \citenamefont {Gillette}, \citenamefont {Goiporia},
  \citenamefont {Gokhale}, \citenamefont {Goldwin}, \citenamefont {Goodwin},
  \citenamefont {Graham}, \citenamefont {Guttormsson}, \citenamefont {Hickman},
  \citenamefont {Hurtley}, \citenamefont {Iliev}, \citenamefont {Jones},
  \citenamefont {Jones}, \citenamefont {Kuper}, \citenamefont {Lewis},
  \citenamefont {Lichtman}, \citenamefont {Majdeteimouri}, \citenamefont
  {Mason}, \citenamefont {McMaster}, \citenamefont {Miles}, \citenamefont
  {Mitchell}, \citenamefont {Murphree}, \citenamefont {Neff-Mallon},
  \citenamefont {Oh}, \citenamefont {Omole}, \citenamefont {Simon},
  \citenamefont {Pederson}, \citenamefont {Perlin}, \citenamefont {Reiter},
  \citenamefont {Rines}, \citenamefont {Romlow}, \citenamefont {Scott},
  \citenamefont {Stiefvater}, \citenamefont {Tanner}, \citenamefont {Tucker},
  \citenamefont {Vinogradov}, \citenamefont {Warter}, \citenamefont {Yeo},
  \citenamefont {Saffman},\ and\ \citenamefont {Noel}}]{Radnaev2024}%
  \BibitemOpen
  \bibfield  {author} {\bibinfo {author} {\bibfnamefont {A.~G.}\ \bibnamefont
  {Radnaev}}, \bibinfo {author} {\bibfnamefont {W.~C.}\ \bibnamefont {Chung}},
  \bibinfo {author} {\bibfnamefont {D.~C.}\ \bibnamefont {Cole}}, \bibinfo
  {author} {\bibfnamefont {D.}~\bibnamefont {Mason}}, \bibinfo {author}
  {\bibfnamefont {T.~G.}\ \bibnamefont {Ballance}}, \bibinfo {author}
  {\bibfnamefont {M.~J.}\ \bibnamefont {Bedalov}}, \bibinfo {author}
  {\bibfnamefont {D.~A.}\ \bibnamefont {Belknap}}, \bibinfo {author}
  {\bibfnamefont {M.~R.}\ \bibnamefont {Berman}}, \bibinfo {author}
  {\bibfnamefont {M.}~\bibnamefont {Blakely}}, \bibinfo {author} {\bibfnamefont
  {I.~L.}\ \bibnamefont {Bloomfield}}, \bibinfo {author} {\bibfnamefont
  {P.~D.}\ \bibnamefont {Buttler}}, \bibinfo {author} {\bibfnamefont
  {C.}~\bibnamefont {Campbell}}, \bibinfo {author} {\bibfnamefont
  {A.}~\bibnamefont {Chopinaud}}, \bibinfo {author} {\bibfnamefont
  {E.}~\bibnamefont {Copenhaver}}, \bibinfo {author} {\bibfnamefont {M.~K.}\
  \bibnamefont {Dawes}}, \bibinfo {author} {\bibfnamefont {S.~Y.}\ \bibnamefont
  {Eubanks}}, \bibinfo {author} {\bibfnamefont {A.~J.}\ \bibnamefont {Friss}},
  \bibinfo {author} {\bibfnamefont {D.~M.}\ \bibnamefont {Garcia}}, \bibinfo
  {author} {\bibfnamefont {J.}~\bibnamefont {Gilbert}}, \bibinfo {author}
  {\bibfnamefont {M.}~\bibnamefont {Gillette}}, \bibinfo {author}
  {\bibfnamefont {P.}~\bibnamefont {Goiporia}}, \bibinfo {author}
  {\bibfnamefont {P.}~\bibnamefont {Gokhale}}, \bibinfo {author} {\bibfnamefont
  {J.}~\bibnamefont {Goldwin}}, \bibinfo {author} {\bibfnamefont
  {D.}~\bibnamefont {Goodwin}}, \bibinfo {author} {\bibfnamefont {T.~M.}\
  \bibnamefont {Graham}}, \bibinfo {author} {\bibfnamefont {C.}~\bibnamefont
  {Guttormsson}}, \bibinfo {author} {\bibfnamefont {G.~T.}\ \bibnamefont
  {Hickman}}, \bibinfo {author} {\bibfnamefont {L.}~\bibnamefont {Hurtley}},
  \bibinfo {author} {\bibfnamefont {M.}~\bibnamefont {Iliev}}, \bibinfo
  {author} {\bibfnamefont {E.~B.}\ \bibnamefont {Jones}}, \bibinfo {author}
  {\bibfnamefont {R.~A.}\ \bibnamefont {Jones}}, \bibinfo {author}
  {\bibfnamefont {K.~W.}\ \bibnamefont {Kuper}}, \bibinfo {author}
  {\bibfnamefont {T.~B.}\ \bibnamefont {Lewis}}, \bibinfo {author}
  {\bibfnamefont {M.~T.}\ \bibnamefont {Lichtman}}, \bibinfo {author}
  {\bibfnamefont {F.}~\bibnamefont {Majdeteimouri}}, \bibinfo {author}
  {\bibfnamefont {J.~J.}\ \bibnamefont {Mason}}, \bibinfo {author}
  {\bibfnamefont {J.~K.}\ \bibnamefont {McMaster}}, \bibinfo {author}
  {\bibfnamefont {J.~A.}\ \bibnamefont {Miles}}, \bibinfo {author}
  {\bibfnamefont {P.~T.}\ \bibnamefont {Mitchell}}, \bibinfo {author}
  {\bibfnamefont {J.~D.}\ \bibnamefont {Murphree}}, \bibinfo {author}
  {\bibfnamefont {N.~A.}\ \bibnamefont {Neff-Mallon}}, \bibinfo {author}
  {\bibfnamefont {T.}~\bibnamefont {Oh}}, \bibinfo {author} {\bibfnamefont
  {V.}~\bibnamefont {Omole}}, \bibinfo {author} {\bibfnamefont {C.~P.}\
  \bibnamefont {Simon}}, \bibinfo {author} {\bibfnamefont {N.}~\bibnamefont
  {Pederson}}, \bibinfo {author} {\bibfnamefont {M.~A.}\ \bibnamefont
  {Perlin}}, \bibinfo {author} {\bibfnamefont {A.}~\bibnamefont {Reiter}},
  \bibinfo {author} {\bibfnamefont {R.}~\bibnamefont {Rines}}, \bibinfo
  {author} {\bibfnamefont {P.}~\bibnamefont {Romlow}}, \bibinfo {author}
  {\bibfnamefont {A.~M.}\ \bibnamefont {Scott}}, \bibinfo {author}
  {\bibfnamefont {D.}~\bibnamefont {Stiefvater}}, \bibinfo {author}
  {\bibfnamefont {J.~R.}\ \bibnamefont {Tanner}}, \bibinfo {author}
  {\bibfnamefont {A.~K.}\ \bibnamefont {Tucker}}, \bibinfo {author}
  {\bibfnamefont {I.~V.}\ \bibnamefont {Vinogradov}}, \bibinfo {author}
  {\bibfnamefont {M.~L.}\ \bibnamefont {Warter}}, \bibinfo {author}
  {\bibfnamefont {M.}~\bibnamefont {Yeo}}, \bibinfo {author} {\bibfnamefont
  {M.}~\bibnamefont {Saffman}},\ and\ \bibinfo {author} {\bibfnamefont {T.~W.}\
  \bibnamefont {Noel}},\ }\bibfield  {title} {\bibinfo {title} {{Universal
  Neutral-Atom Quantum Computer with Individual Optical Addressing and
  Nondestructive Readout}},\ }\href {https://doi.org/10.1103/66s8-jj18}
  {\bibfield  {journal} {\bibinfo  {journal} {PRX Quantum}\ }\textbf {\bibinfo
  {volume} {6}},\ \bibinfo {pages} {030334} (\bibinfo {year}
  {2025})}\BibitemShut {NoStop}%
\bibitem [{\citenamefont {Reichardt}\ \emph {et~al.}(2024)\citenamefont
  {Reichardt}, \citenamefont {Paetznick}, \citenamefont {Aasen}, \citenamefont
  {Basov}, \citenamefont {Bello-Rivas}, \citenamefont {Bonderson},
  \citenamefont {Chao}, \citenamefont {van Dam}, \citenamefont {Hastings},
  \citenamefont {Paz}, \citenamefont {da~Silva}, \citenamefont {Sundaram},
  \citenamefont {Svore}, \citenamefont {Vaschillo}, \citenamefont {Wang},
  \citenamefont {Zanner}, \citenamefont {Cairncross}, \citenamefont {Chen},
  \citenamefont {Crow}, \citenamefont {Kim}, \citenamefont {Kindem},
  \citenamefont {King}, \citenamefont {McDonald}, \citenamefont {Norcia},
  \citenamefont {Ryou}, \citenamefont {Stone}, \citenamefont {Wadleigh},
  \citenamefont {Barnes}, \citenamefont {Battaglino}, \citenamefont
  {Bohdanowicz}, \citenamefont {Booth}, \citenamefont {Brown}, \citenamefont
  {Brown}, \citenamefont {Cassella}, \citenamefont {Coxe}, \citenamefont
  {Epstein}, \citenamefont {Feldkamp}, \citenamefont {Griger}, \citenamefont
  {Halperin}, \citenamefont {Heinz}, \citenamefont {Hummel}, \citenamefont
  {Jaffe}, \citenamefont {Jones}, \citenamefont {Kapit}, \citenamefont {Kotru},
  \citenamefont {Lauigan}, \citenamefont {Li}, \citenamefont {Marjanovic},
  \citenamefont {Megidish}, \citenamefont {Meredith}, \citenamefont {Morshead},
  \citenamefont {Muniz}, \citenamefont {Narayanaswami}, \citenamefont
  {Nishiguchi}, \citenamefont {Paule}, \citenamefont {Pawlak}, \citenamefont
  {Pudenz}, \citenamefont {P{\'{e}}rez}, \citenamefont {Simon}, \citenamefont
  {Smull}, \citenamefont {Stack}, \citenamefont {Urbanek}, \citenamefont
  {van~de Veerdonk}, \citenamefont {Vendeiro}, \citenamefont {Weverka},
  \citenamefont {Wilkason}, \citenamefont {Wu}, \citenamefont {Xie},
  \citenamefont {Zalys-Geller}, \citenamefont {Zhang},\ and\ \citenamefont
  {Bloom}}]{Reichardt2024}%
  \BibitemOpen
  \bibfield  {author} {\bibinfo {author} {\bibfnamefont {B.~W.}\ \bibnamefont
  {Reichardt}}, \bibinfo {author} {\bibfnamefont {A.}~\bibnamefont
  {Paetznick}}, \bibinfo {author} {\bibfnamefont {D.}~\bibnamefont {Aasen}},
  \bibinfo {author} {\bibfnamefont {I.}~\bibnamefont {Basov}}, \bibinfo
  {author} {\bibfnamefont {J.~M.}\ \bibnamefont {Bello-Rivas}}, \bibinfo
  {author} {\bibfnamefont {P.}~\bibnamefont {Bonderson}}, \bibinfo {author}
  {\bibfnamefont {R.}~\bibnamefont {Chao}}, \bibinfo {author} {\bibfnamefont
  {W.}~\bibnamefont {van Dam}}, \bibinfo {author} {\bibfnamefont {M.~B.}\
  \bibnamefont {Hastings}}, \bibinfo {author} {\bibfnamefont {A.}~\bibnamefont
  {Paz}}, \bibinfo {author} {\bibfnamefont {M.~P.}\ \bibnamefont {da~Silva}},
  \bibinfo {author} {\bibfnamefont {A.}~\bibnamefont {Sundaram}}, \bibinfo
  {author} {\bibfnamefont {K.~M.}\ \bibnamefont {Svore}}, \bibinfo {author}
  {\bibfnamefont {A.}~\bibnamefont {Vaschillo}}, \bibinfo {author}
  {\bibfnamefont {Z.}~\bibnamefont {Wang}}, \bibinfo {author} {\bibfnamefont
  {M.}~\bibnamefont {Zanner}}, \bibinfo {author} {\bibfnamefont {W.~B.}\
  \bibnamefont {Cairncross}}, \bibinfo {author} {\bibfnamefont {C.-A.}\
  \bibnamefont {Chen}}, \bibinfo {author} {\bibfnamefont {D.}~\bibnamefont
  {Crow}}, \bibinfo {author} {\bibfnamefont {H.}~\bibnamefont {Kim}}, \bibinfo
  {author} {\bibfnamefont {J.~M.}\ \bibnamefont {Kindem}}, \bibinfo {author}
  {\bibfnamefont {J.}~\bibnamefont {King}}, \bibinfo {author} {\bibfnamefont
  {M.}~\bibnamefont {McDonald}}, \bibinfo {author} {\bibfnamefont {M.~A.}\
  \bibnamefont {Norcia}}, \bibinfo {author} {\bibfnamefont {A.}~\bibnamefont
  {Ryou}}, \bibinfo {author} {\bibfnamefont {M.}~\bibnamefont {Stone}},
  \bibinfo {author} {\bibfnamefont {L.}~\bibnamefont {Wadleigh}}, \bibinfo
  {author} {\bibfnamefont {K.}~\bibnamefont {Barnes}}, \bibinfo {author}
  {\bibfnamefont {P.}~\bibnamefont {Battaglino}}, \bibinfo {author}
  {\bibfnamefont {T.~C.}\ \bibnamefont {Bohdanowicz}}, \bibinfo {author}
  {\bibfnamefont {G.}~\bibnamefont {Booth}}, \bibinfo {author} {\bibfnamefont
  {A.}~\bibnamefont {Brown}}, \bibinfo {author} {\bibfnamefont {M.~O.}\
  \bibnamefont {Brown}}, \bibinfo {author} {\bibfnamefont {K.}~\bibnamefont
  {Cassella}}, \bibinfo {author} {\bibfnamefont {R.}~\bibnamefont {Coxe}},
  \bibinfo {author} {\bibfnamefont {J.~M.}\ \bibnamefont {Epstein}}, \bibinfo
  {author} {\bibfnamefont {M.}~\bibnamefont {Feldkamp}}, \bibinfo {author}
  {\bibfnamefont {C.}~\bibnamefont {Griger}}, \bibinfo {author} {\bibfnamefont
  {E.}~\bibnamefont {Halperin}}, \bibinfo {author} {\bibfnamefont
  {A.}~\bibnamefont {Heinz}}, \bibinfo {author} {\bibfnamefont
  {F.}~\bibnamefont {Hummel}}, \bibinfo {author} {\bibfnamefont
  {M.}~\bibnamefont {Jaffe}}, \bibinfo {author} {\bibfnamefont {A.~M.~W.}\
  \bibnamefont {Jones}}, \bibinfo {author} {\bibfnamefont {E.}~\bibnamefont
  {Kapit}}, \bibinfo {author} {\bibfnamefont {K.}~\bibnamefont {Kotru}},
  \bibinfo {author} {\bibfnamefont {J.}~\bibnamefont {Lauigan}}, \bibinfo
  {author} {\bibfnamefont {M.}~\bibnamefont {Li}}, \bibinfo {author}
  {\bibfnamefont {J.}~\bibnamefont {Marjanovic}}, \bibinfo {author}
  {\bibfnamefont {E.}~\bibnamefont {Megidish}}, \bibinfo {author}
  {\bibfnamefont {M.}~\bibnamefont {Meredith}}, \bibinfo {author}
  {\bibfnamefont {R.}~\bibnamefont {Morshead}}, \bibinfo {author}
  {\bibfnamefont {J.~A.}\ \bibnamefont {Muniz}}, \bibinfo {author}
  {\bibfnamefont {S.}~\bibnamefont {Narayanaswami}}, \bibinfo {author}
  {\bibfnamefont {C.}~\bibnamefont {Nishiguchi}}, \bibinfo {author}
  {\bibfnamefont {T.}~\bibnamefont {Paule}}, \bibinfo {author} {\bibfnamefont
  {K.~A.}\ \bibnamefont {Pawlak}}, \bibinfo {author} {\bibfnamefont {K.~L.}\
  \bibnamefont {Pudenz}}, \bibinfo {author} {\bibfnamefont {D.~R.}\
  \bibnamefont {P{\'{e}}rez}}, \bibinfo {author} {\bibfnamefont
  {J.}~\bibnamefont {Simon}}, \bibinfo {author} {\bibfnamefont
  {A.}~\bibnamefont {Smull}}, \bibinfo {author} {\bibfnamefont
  {D.}~\bibnamefont {Stack}}, \bibinfo {author} {\bibfnamefont
  {M.}~\bibnamefont {Urbanek}}, \bibinfo {author} {\bibfnamefont {R.~J.~M.}\
  \bibnamefont {van~de Veerdonk}}, \bibinfo {author} {\bibfnamefont
  {Z.}~\bibnamefont {Vendeiro}}, \bibinfo {author} {\bibfnamefont {R.~T.}\
  \bibnamefont {Weverka}}, \bibinfo {author} {\bibfnamefont {T.}~\bibnamefont
  {Wilkason}}, \bibinfo {author} {\bibfnamefont {T.-Y.}\ \bibnamefont {Wu}},
  \bibinfo {author} {\bibfnamefont {X.}~\bibnamefont {Xie}}, \bibinfo {author}
  {\bibfnamefont {E.}~\bibnamefont {Zalys-Geller}}, \bibinfo {author}
  {\bibfnamefont {X.}~\bibnamefont {Zhang}},\ and\ \bibinfo {author}
  {\bibfnamefont {B.~J.}\ \bibnamefont {Bloom}},\ }\bibfield  {title} {\bibinfo
  {title} {{Logical computation demonstrated with a neutral atom quantum
  processor}},\ }\href {http://arxiv.org/abs/2411.11822} {\bibfield  {journal}
  {\bibinfo  {journal} {arXiv Prepr.}\ }\textbf {\bibinfo {volume}
  {2411.11822}} (\bibinfo {year} {2024})}\BibitemShut {NoStop}%
\bibitem [{\citenamefont {Zhang}\ \emph {et~al.}(2026)\citenamefont {Zhang},
  \citenamefont {Liu}, \citenamefont {Bornet}, \citenamefont {Horvath},
  \citenamefont {Peng}, \citenamefont {Ma}, \citenamefont {Huang},
  \citenamefont {Puri},\ and\ \citenamefont {Thompson}}]{Zhang2025}%
  \BibitemOpen
  \bibfield  {author} {\bibinfo {author} {\bibfnamefont {B.}~\bibnamefont
  {Zhang}}, \bibinfo {author} {\bibfnamefont {G.}~\bibnamefont {Liu}}, \bibinfo
  {author} {\bibfnamefont {G.}~\bibnamefont {Bornet}}, \bibinfo {author}
  {\bibfnamefont {S.~P.}\ \bibnamefont {Horvath}}, \bibinfo {author}
  {\bibfnamefont {P.}~\bibnamefont {Peng}}, \bibinfo {author} {\bibfnamefont
  {S.}~\bibnamefont {Ma}}, \bibinfo {author} {\bibfnamefont {S.}~\bibnamefont
  {Huang}}, \bibinfo {author} {\bibfnamefont {S.}~\bibnamefont {Puri}},\ and\
  \bibinfo {author} {\bibfnamefont {J.~D.}\ \bibnamefont {Thompson}},\
  }\bibfield  {title} {\bibinfo {title} {{Logical qubits with erasure
  conversion using metastable neutral atoms}},\ }\href
  {https://doi.org/10.1038/s41567-026-03309-0} {\bibfield  {journal} {\bibinfo
  {journal} {Nat. Phys.}\ }\textbf {\bibinfo {volume} {22}},\ \bibinfo {pages}
  {910} (\bibinfo {year} {2026})}\BibitemShut {NoStop}%
\bibitem [{\citenamefont {Madjarov}\ \emph {et~al.}(2019)\citenamefont
  {Madjarov}, \citenamefont {Cooper}, \citenamefont {Shaw}, \citenamefont
  {Covey}, \citenamefont {Schkolnik}, \citenamefont {Yoon}, \citenamefont
  {Williams},\ and\ \citenamefont {Endres}}]{Madjarov2019}%
  \BibitemOpen
  \bibfield  {author} {\bibinfo {author} {\bibfnamefont {I.~S.}\ \bibnamefont
  {Madjarov}}, \bibinfo {author} {\bibfnamefont {A.}~\bibnamefont {Cooper}},
  \bibinfo {author} {\bibfnamefont {A.~L.}\ \bibnamefont {Shaw}}, \bibinfo
  {author} {\bibfnamefont {J.~P.}\ \bibnamefont {Covey}}, \bibinfo {author}
  {\bibfnamefont {V.}~\bibnamefont {Schkolnik}}, \bibinfo {author}
  {\bibfnamefont {T.~H.}\ \bibnamefont {Yoon}}, \bibinfo {author}
  {\bibfnamefont {J.~R.}\ \bibnamefont {Williams}},\ and\ \bibinfo {author}
  {\bibfnamefont {M.}~\bibnamefont {Endres}},\ }\bibfield  {title} {\bibinfo
  {title} {{An Atomic-Array Optical Clock with Single-Atom Readout}},\ }\href
  {https://doi.org/10.1103/PhysRevX.9.041052} {\bibfield  {journal} {\bibinfo
  {journal} {Phys. Rev. X}\ }\textbf {\bibinfo {volume} {9}},\ \bibinfo {pages}
  {041052} (\bibinfo {year} {2019})}\BibitemShut {NoStop}%
\bibitem [{\citenamefont {Norcia}\ \emph {et~al.}(2019)\citenamefont {Norcia},
  \citenamefont {Young}, \citenamefont {Eckner}, \citenamefont {Oelker},
  \citenamefont {Ye},\ and\ \citenamefont {Kaufman}}]{Norcia2019}%
  \BibitemOpen
  \bibfield  {author} {\bibinfo {author} {\bibfnamefont {M.~A.}\ \bibnamefont
  {Norcia}}, \bibinfo {author} {\bibfnamefont {A.~W.}\ \bibnamefont {Young}},
  \bibinfo {author} {\bibfnamefont {W.~J.}\ \bibnamefont {Eckner}}, \bibinfo
  {author} {\bibfnamefont {E.}~\bibnamefont {Oelker}}, \bibinfo {author}
  {\bibfnamefont {J.}~\bibnamefont {Ye}},\ and\ \bibinfo {author}
  {\bibfnamefont {A.~M.}\ \bibnamefont {Kaufman}},\ }\bibfield  {title}
  {\bibinfo {title} {{Seconds-scale coherence on an optical clock transition in
  a tweezer array}},\ }\href {https://doi.org/10.1126/science.aay0644}
  {\bibfield  {journal} {\bibinfo  {journal} {Science}\ }\textbf {\bibinfo
  {volume} {366}},\ \bibinfo {pages} {93} (\bibinfo {year} {2019})}\BibitemShut
  {NoStop}%
\bibitem [{\citenamefont {Finkelstein}\ \emph {et~al.}(2024)\citenamefont
  {Finkelstein}, \citenamefont {Tsai}, \citenamefont {Sun}, \citenamefont
  {Scholl}, \citenamefont {Direkci}, \citenamefont {Gefen}, \citenamefont
  {Choi}, \citenamefont {Shaw},\ and\ \citenamefont
  {Endres}}]{Finkelstein2024}%
  \BibitemOpen
  \bibfield  {author} {\bibinfo {author} {\bibfnamefont {R.}~\bibnamefont
  {Finkelstein}}, \bibinfo {author} {\bibfnamefont {R.~B.-S.}\ \bibnamefont
  {Tsai}}, \bibinfo {author} {\bibfnamefont {X.}~\bibnamefont {Sun}}, \bibinfo
  {author} {\bibfnamefont {P.}~\bibnamefont {Scholl}}, \bibinfo {author}
  {\bibfnamefont {S.}~\bibnamefont {Direkci}}, \bibinfo {author} {\bibfnamefont
  {T.}~\bibnamefont {Gefen}}, \bibinfo {author} {\bibfnamefont
  {J.}~\bibnamefont {Choi}}, \bibinfo {author} {\bibfnamefont {A.~L.}\
  \bibnamefont {Shaw}},\ and\ \bibinfo {author} {\bibfnamefont
  {M.}~\bibnamefont {Endres}},\ }\bibfield  {title} {\bibinfo {title}
  {{Universal quantum operations and ancilla-based read-out for tweezer
  clocks}},\ }\href {https://doi.org/10.1038/s41586-024-08005-8} {\bibfield
  {journal} {\bibinfo  {journal} {Nature}\ }\textbf {\bibinfo {volume} {634}},\
  \bibinfo {pages} {321} (\bibinfo {year} {2024})}\BibitemShut {NoStop}%
\bibitem [{\citenamefont {Cao}\ \emph {et~al.}(2024)\citenamefont {Cao},
  \citenamefont {Eckner}, \citenamefont {{Lukin Yelin}}, \citenamefont {Young},
  \citenamefont {Jandura}, \citenamefont {Yan}, \citenamefont {Kim},
  \citenamefont {Pupillo}, \citenamefont {Ye}, \citenamefont {{Darkwah
  Oppong}},\ and\ \citenamefont {Kaufman}}]{Cao2024}%
  \BibitemOpen
  \bibfield  {author} {\bibinfo {author} {\bibfnamefont {A.}~\bibnamefont
  {Cao}}, \bibinfo {author} {\bibfnamefont {W.~J.}\ \bibnamefont {Eckner}},
  \bibinfo {author} {\bibfnamefont {T.}~\bibnamefont {{Lukin Yelin}}}, \bibinfo
  {author} {\bibfnamefont {A.~W.}\ \bibnamefont {Young}}, \bibinfo {author}
  {\bibfnamefont {S.}~\bibnamefont {Jandura}}, \bibinfo {author} {\bibfnamefont
  {L.}~\bibnamefont {Yan}}, \bibinfo {author} {\bibfnamefont {K.}~\bibnamefont
  {Kim}}, \bibinfo {author} {\bibfnamefont {G.}~\bibnamefont {Pupillo}},
  \bibinfo {author} {\bibfnamefont {J.}~\bibnamefont {Ye}}, \bibinfo {author}
  {\bibfnamefont {N.}~\bibnamefont {{Darkwah Oppong}}},\ and\ \bibinfo {author}
  {\bibfnamefont {A.~M.}\ \bibnamefont {Kaufman}},\ }\bibfield  {title}
  {\bibinfo {title} {{Multi-qubit gates and Schr{\"{o}}dinger cat states in an
  optical clock}},\ }\href {https://doi.org/10.1038/s41586-024-07913-z}
  {\bibfield  {journal} {\bibinfo  {journal} {Nature}\ }\textbf {\bibinfo
  {volume} {634}},\ \bibinfo {pages} {315} (\bibinfo {year}
  {2024})}\BibitemShut {NoStop}%
\bibitem [{\citenamefont {Covey}\ \emph {et~al.}(2023)\citenamefont {Covey},
  \citenamefont {Weinfurter},\ and\ \citenamefont {Bernien}}]{Covey2023}%
  \BibitemOpen
  \bibfield  {author} {\bibinfo {author} {\bibfnamefont {J.~P.}\ \bibnamefont
  {Covey}}, \bibinfo {author} {\bibfnamefont {H.}~\bibnamefont {Weinfurter}},\
  and\ \bibinfo {author} {\bibfnamefont {H.}~\bibnamefont {Bernien}},\
  }\bibfield  {title} {\bibinfo {title} {{Quantum networks with neutral atom
  processing nodes}},\ }\href {https://doi.org/10.1038/s41534-023-00759-9}
  {\bibfield  {journal} {\bibinfo  {journal} {npj Quantum Inf.}\ }\textbf
  {\bibinfo {volume} {9}},\ \bibinfo {pages} {90} (\bibinfo {year}
  {2023})}\BibitemShut {NoStop}%
\bibitem [{\citenamefont {Li}\ and\ \citenamefont
  {Thompson}(2024)}]{LiThompson2024}%
  \BibitemOpen
  \bibfield  {author} {\bibinfo {author} {\bibfnamefont {Y.}~\bibnamefont
  {Li}}\ and\ \bibinfo {author} {\bibfnamefont {J.~D.}\ \bibnamefont
  {Thompson}},\ }\bibfield  {title} {\bibinfo {title} {{High-Rate and
  High-Fidelity Modular Interconnects between Neutral Atom Quantum
  Processors}},\ }\href {https://doi.org/10.1103/PRXQuantum.5.020363}
  {\bibfield  {journal} {\bibinfo  {journal} {PRX Quantum}\ }\textbf {\bibinfo
  {volume} {5}},\ \bibinfo {pages} {020363} (\bibinfo {year}
  {2024})}\BibitemShut {NoStop}%
\bibitem [{\citenamefont {Hartung}\ \emph {et~al.}(2024)\citenamefont
  {Hartung}, \citenamefont {Seubert}, \citenamefont {Welte}, \citenamefont
  {Distante},\ and\ \citenamefont {Rempe}}]{Hartung2024}%
  \BibitemOpen
  \bibfield  {author} {\bibinfo {author} {\bibfnamefont {L.}~\bibnamefont
  {Hartung}}, \bibinfo {author} {\bibfnamefont {M.}~\bibnamefont {Seubert}},
  \bibinfo {author} {\bibfnamefont {S.}~\bibnamefont {Welte}}, \bibinfo
  {author} {\bibfnamefont {E.}~\bibnamefont {Distante}},\ and\ \bibinfo
  {author} {\bibfnamefont {G.}~\bibnamefont {Rempe}},\ }\bibfield  {title}
  {\bibinfo {title} {{A quantum-network register assembled with optical
  tweezers in an optical cavity}},\ }\href
  {https://doi.org/10.1126/science.ado6471} {\bibfield  {journal} {\bibinfo
  {journal} {Science}\ }\textbf {\bibinfo {volume} {385}},\ \bibinfo {pages}
  {179} (\bibinfo {year} {2024})}\BibitemShut {NoStop}%
\bibitem [{\citenamefont {Li}\ \emph {et~al.}(2025{\natexlab{a}})\citenamefont
  {Li}, \citenamefont {Hu}, \citenamefont {Jia}, \citenamefont {Huie},
  \citenamefont {Sun}, \citenamefont {Aakash}, \citenamefont {Dong},
  \citenamefont {Hiri-O-Tuppa},\ and\ \citenamefont {Covey}}]{Li2025}%
  \BibitemOpen
  \bibfield  {author} {\bibinfo {author} {\bibfnamefont {L.}~\bibnamefont
  {Li}}, \bibinfo {author} {\bibfnamefont {X.}~\bibnamefont {Hu}}, \bibinfo
  {author} {\bibfnamefont {Z.}~\bibnamefont {Jia}}, \bibinfo {author}
  {\bibfnamefont {W.}~\bibnamefont {Huie}}, \bibinfo {author} {\bibfnamefont
  {W.~K.~C.}\ \bibnamefont {Sun}}, \bibinfo {author} {\bibnamefont {Aakash}},
  \bibinfo {author} {\bibfnamefont {Y.}~\bibnamefont {Dong}}, \bibinfo {author}
  {\bibfnamefont {N.}~\bibnamefont {Hiri-O-Tuppa}},\ and\ \bibinfo {author}
  {\bibfnamefont {J.~P.}\ \bibnamefont {Covey}},\ }\bibfield  {title} {\bibinfo
  {title} {{Parallelized telecom quantum networking with an ytterbium-171 atom
  array}},\ }\href {https://doi.org/10.1038/s41567-025-03022-4} {\bibfield
  {journal} {\bibinfo  {journal} {Nat. Phys.}\ }\textbf {\bibinfo {volume}
  {21}},\ \bibinfo {pages} {1826} (\bibinfo {year}
  {2025}{\natexlab{a}})}\BibitemShut {NoStop}%
\bibitem [{\citenamefont {Beugnon}\ \emph {et~al.}(2007)\citenamefont
  {Beugnon}, \citenamefont {Tuchendler}, \citenamefont {Marion}, \citenamefont
  {Ga{\"{e}}tan}, \citenamefont {Miroshnychenko}, \citenamefont {Sortais},
  \citenamefont {Lance}, \citenamefont {Jones}, \citenamefont {Messin},
  \citenamefont {Browaeys},\ and\ \citenamefont {Grangier}}]{Beugnon2007}%
  \BibitemOpen
  \bibfield  {author} {\bibinfo {author} {\bibfnamefont {J.}~\bibnamefont
  {Beugnon}}, \bibinfo {author} {\bibfnamefont {C.}~\bibnamefont {Tuchendler}},
  \bibinfo {author} {\bibfnamefont {H.}~\bibnamefont {Marion}}, \bibinfo
  {author} {\bibfnamefont {A.}~\bibnamefont {Ga{\"{e}}tan}}, \bibinfo {author}
  {\bibfnamefont {Y.}~\bibnamefont {Miroshnychenko}}, \bibinfo {author}
  {\bibfnamefont {Y.~R.~P.}\ \bibnamefont {Sortais}}, \bibinfo {author}
  {\bibfnamefont {A.~M.}\ \bibnamefont {Lance}}, \bibinfo {author}
  {\bibfnamefont {M.~P.~A.}\ \bibnamefont {Jones}}, \bibinfo {author}
  {\bibfnamefont {G.}~\bibnamefont {Messin}}, \bibinfo {author} {\bibfnamefont
  {A.}~\bibnamefont {Browaeys}},\ and\ \bibinfo {author} {\bibfnamefont
  {P.}~\bibnamefont {Grangier}},\ }\bibfield  {title} {\bibinfo {title}
  {{Two-dimensional transport and transfer of a single atomic qubit in optical
  tweezers}},\ }\href {https://doi.org/10.1038/nphys698} {\bibfield  {journal}
  {\bibinfo  {journal} {Nat. Phys.}\ }\textbf {\bibinfo {volume} {3}},\
  \bibinfo {pages} {696} (\bibinfo {year} {2007})}\BibitemShut {NoStop}%
\bibitem [{\citenamefont {Dordevi{\'{c}}}\ \emph {et~al.}(2021)\citenamefont
  {Dordevi{\'{c}}}, \citenamefont {Samutpraphoot}, \citenamefont {Ocola},
  \citenamefont {Bernien}, \citenamefont {Grinkemeyer}, \citenamefont
  {Dimitrova}, \citenamefont {Vuleti{\'{c}}},\ and\ \citenamefont
  {Lukin}}]{Dordevic2021}%
  \BibitemOpen
  \bibfield  {author} {\bibinfo {author} {\bibfnamefont {T.}~\bibnamefont
  {Dordevi{\'{c}}}}, \bibinfo {author} {\bibfnamefont {P.}~\bibnamefont
  {Samutpraphoot}}, \bibinfo {author} {\bibfnamefont {P.~L.}\ \bibnamefont
  {Ocola}}, \bibinfo {author} {\bibfnamefont {H.}~\bibnamefont {Bernien}},
  \bibinfo {author} {\bibfnamefont {B.}~\bibnamefont {Grinkemeyer}}, \bibinfo
  {author} {\bibfnamefont {I.}~\bibnamefont {Dimitrova}}, \bibinfo {author}
  {\bibfnamefont {V.}~\bibnamefont {Vuleti{\'{c}}}},\ and\ \bibinfo {author}
  {\bibfnamefont {M.~D.}\ \bibnamefont {Lukin}},\ }\bibfield  {title} {\bibinfo
  {title} {{Entanglement transport and a nanophotonic interface for atoms in
  optical tweezers}},\ }\href {https://doi.org/10.1126/science.abi9917}
  {\bibfield  {journal} {\bibinfo  {journal} {Science}\ }\textbf {\bibinfo
  {volume} {373}},\ \bibinfo {pages} {1511} (\bibinfo {year}
  {2021})}\BibitemShut {NoStop}%
\bibitem [{\citenamefont {Bluvstein}\ \emph {et~al.}(2022)\citenamefont
  {Bluvstein}, \citenamefont {Levine}, \citenamefont {Semeghini}, \citenamefont
  {Wang}, \citenamefont {Ebadi}, \citenamefont {Kalinowski}, \citenamefont
  {Keesling}, \citenamefont {Maskara}, \citenamefont {Pichler}, \citenamefont
  {Greiner}, \citenamefont {Vuleti{\'{c}}},\ and\ \citenamefont
  {Lukin}}]{Bluvstein2022}%
  \BibitemOpen
  \bibfield  {author} {\bibinfo {author} {\bibfnamefont {D.}~\bibnamefont
  {Bluvstein}}, \bibinfo {author} {\bibfnamefont {H.}~\bibnamefont {Levine}},
  \bibinfo {author} {\bibfnamefont {G.}~\bibnamefont {Semeghini}}, \bibinfo
  {author} {\bibfnamefont {T.~T.}\ \bibnamefont {Wang}}, \bibinfo {author}
  {\bibfnamefont {S.}~\bibnamefont {Ebadi}}, \bibinfo {author} {\bibfnamefont
  {M.}~\bibnamefont {Kalinowski}}, \bibinfo {author} {\bibfnamefont
  {A.}~\bibnamefont {Keesling}}, \bibinfo {author} {\bibfnamefont
  {N.}~\bibnamefont {Maskara}}, \bibinfo {author} {\bibfnamefont
  {H.}~\bibnamefont {Pichler}}, \bibinfo {author} {\bibfnamefont
  {M.}~\bibnamefont {Greiner}}, \bibinfo {author} {\bibfnamefont
  {V.}~\bibnamefont {Vuleti{\'{c}}}},\ and\ \bibinfo {author} {\bibfnamefont
  {M.~D.}\ \bibnamefont {Lukin}},\ }\bibfield  {title} {\bibinfo {title} {{A
  quantum processor based on coherent transport of entangled atom arrays}},\
  }\href {https://doi.org/10.1038/s41586-022-04592-6} {\bibfield  {journal}
  {\bibinfo  {journal} {Nature}\ }\textbf {\bibinfo {volume} {604}},\ \bibinfo
  {pages} {451} (\bibinfo {year} {2022})}\BibitemShut {NoStop}%
\bibitem [{\citenamefont {Graham}\ \emph {et~al.}(2022)\citenamefont {Graham},
  \citenamefont {Song}, \citenamefont {Scott}, \citenamefont {Poole},
  \citenamefont {Phuttitarn}, \citenamefont {Jooya}, \citenamefont {Eichler},
  \citenamefont {Jiang}, \citenamefont {Marra}, \citenamefont {Grinkemeyer},
  \citenamefont {Kwon}, \citenamefont {Ebert}, \citenamefont {Cherek},
  \citenamefont {Lichtman}, \citenamefont {Gillette}, \citenamefont {Gilbert},
  \citenamefont {Bowman}, \citenamefont {Ballance}, \citenamefont {Campbell},
  \citenamefont {Dahl}, \citenamefont {Crawford}, \citenamefont {Blunt},
  \citenamefont {Rogers}, \citenamefont {Noel},\ and\ \citenamefont
  {Saffman}}]{Graham2022}%
  \BibitemOpen
  \bibfield  {author} {\bibinfo {author} {\bibfnamefont {T.~M.}\ \bibnamefont
  {Graham}}, \bibinfo {author} {\bibfnamefont {Y.}~\bibnamefont {Song}},
  \bibinfo {author} {\bibfnamefont {J.}~\bibnamefont {Scott}}, \bibinfo
  {author} {\bibfnamefont {C.}~\bibnamefont {Poole}}, \bibinfo {author}
  {\bibfnamefont {L.}~\bibnamefont {Phuttitarn}}, \bibinfo {author}
  {\bibfnamefont {K.}~\bibnamefont {Jooya}}, \bibinfo {author} {\bibfnamefont
  {P.}~\bibnamefont {Eichler}}, \bibinfo {author} {\bibfnamefont
  {X.}~\bibnamefont {Jiang}}, \bibinfo {author} {\bibfnamefont
  {A.}~\bibnamefont {Marra}}, \bibinfo {author} {\bibfnamefont
  {B.}~\bibnamefont {Grinkemeyer}}, \bibinfo {author} {\bibfnamefont
  {M.}~\bibnamefont {Kwon}}, \bibinfo {author} {\bibfnamefont {M.}~\bibnamefont
  {Ebert}}, \bibinfo {author} {\bibfnamefont {J.}~\bibnamefont {Cherek}},
  \bibinfo {author} {\bibfnamefont {M.~T.}\ \bibnamefont {Lichtman}}, \bibinfo
  {author} {\bibfnamefont {M.}~\bibnamefont {Gillette}}, \bibinfo {author}
  {\bibfnamefont {J.}~\bibnamefont {Gilbert}}, \bibinfo {author} {\bibfnamefont
  {D.}~\bibnamefont {Bowman}}, \bibinfo {author} {\bibfnamefont
  {T.}~\bibnamefont {Ballance}}, \bibinfo {author} {\bibfnamefont
  {C.}~\bibnamefont {Campbell}}, \bibinfo {author} {\bibfnamefont {E.~D.}\
  \bibnamefont {Dahl}}, \bibinfo {author} {\bibfnamefont {O.}~\bibnamefont
  {Crawford}}, \bibinfo {author} {\bibfnamefont {N.~S.}\ \bibnamefont {Blunt}},
  \bibinfo {author} {\bibfnamefont {B.}~\bibnamefont {Rogers}}, \bibinfo
  {author} {\bibfnamefont {T.}~\bibnamefont {Noel}},\ and\ \bibinfo {author}
  {\bibfnamefont {M.}~\bibnamefont {Saffman}},\ }\bibfield  {title} {\bibinfo
  {title} {{Multi-qubit entanglement and algorithms on a neutral-atom quantum
  computer}},\ }\href {https://doi.org/10.1038/s41586-022-04603-6} {\bibfield
  {journal} {\bibinfo  {journal} {Nature}\ }\textbf {\bibinfo {volume} {604}},\
  \bibinfo {pages} {457} (\bibinfo {year} {2022})}\BibitemShut {NoStop}%
\bibitem [{\citenamefont {Ma}\ \emph {et~al.}(2023)\citenamefont {Ma},
  \citenamefont {Liu}, \citenamefont {Peng}, \citenamefont {Zhang},
  \citenamefont {Jandura}, \citenamefont {Claes}, \citenamefont {Burgers},
  \citenamefont {Pupillo}, \citenamefont {Puri},\ and\ \citenamefont
  {Thompson}}]{Ma2023}%
  \BibitemOpen
  \bibfield  {author} {\bibinfo {author} {\bibfnamefont {S.}~\bibnamefont
  {Ma}}, \bibinfo {author} {\bibfnamefont {G.}~\bibnamefont {Liu}}, \bibinfo
  {author} {\bibfnamefont {P.}~\bibnamefont {Peng}}, \bibinfo {author}
  {\bibfnamefont {B.}~\bibnamefont {Zhang}}, \bibinfo {author} {\bibfnamefont
  {S.}~\bibnamefont {Jandura}}, \bibinfo {author} {\bibfnamefont
  {J.}~\bibnamefont {Claes}}, \bibinfo {author} {\bibfnamefont {A.~P.}\
  \bibnamefont {Burgers}}, \bibinfo {author} {\bibfnamefont {G.}~\bibnamefont
  {Pupillo}}, \bibinfo {author} {\bibfnamefont {S.}~\bibnamefont {Puri}},\ and\
  \bibinfo {author} {\bibfnamefont {J.~D.}\ \bibnamefont {Thompson}},\
  }\bibfield  {title} {\bibinfo {title} {{High-fidelity gates and mid-circuit
  erasure conversion in an atomic qubit}},\ }\href
  {https://doi.org/10.1038/s41586-023-06438-1} {\bibfield  {journal} {\bibinfo
  {journal} {Nature}\ }\textbf {\bibinfo {volume} {622}},\ \bibinfo {pages}
  {279} (\bibinfo {year} {2023})}\BibitemShut {NoStop}%
\bibitem [{\citenamefont {Evered}\ \emph {et~al.}(2023)\citenamefont {Evered},
  \citenamefont {Bluvstein}, \citenamefont {Kalinowski}, \citenamefont {Ebadi},
  \citenamefont {Manovitz}, \citenamefont {Zhou}, \citenamefont {Li},
  \citenamefont {Geim}, \citenamefont {Wang}, \citenamefont {Maskara},
  \citenamefont {Levine}, \citenamefont {Semeghini}, \citenamefont {Greiner},
  \citenamefont {Vuleti{\'{c}}},\ and\ \citenamefont {Lukin}}]{Evered2023}%
  \BibitemOpen
  \bibfield  {author} {\bibinfo {author} {\bibfnamefont {S.~J.}\ \bibnamefont
  {Evered}}, \bibinfo {author} {\bibfnamefont {D.}~\bibnamefont {Bluvstein}},
  \bibinfo {author} {\bibfnamefont {M.}~\bibnamefont {Kalinowski}}, \bibinfo
  {author} {\bibfnamefont {S.}~\bibnamefont {Ebadi}}, \bibinfo {author}
  {\bibfnamefont {T.}~\bibnamefont {Manovitz}}, \bibinfo {author}
  {\bibfnamefont {H.}~\bibnamefont {Zhou}}, \bibinfo {author} {\bibfnamefont
  {S.~H.}\ \bibnamefont {Li}}, \bibinfo {author} {\bibfnamefont {A.~A.}\
  \bibnamefont {Geim}}, \bibinfo {author} {\bibfnamefont {T.~T.}\ \bibnamefont
  {Wang}}, \bibinfo {author} {\bibfnamefont {N.}~\bibnamefont {Maskara}},
  \bibinfo {author} {\bibfnamefont {H.}~\bibnamefont {Levine}}, \bibinfo
  {author} {\bibfnamefont {G.}~\bibnamefont {Semeghini}}, \bibinfo {author}
  {\bibfnamefont {M.}~\bibnamefont {Greiner}}, \bibinfo {author} {\bibfnamefont
  {V.}~\bibnamefont {Vuleti{\'{c}}}},\ and\ \bibinfo {author} {\bibfnamefont
  {M.~D.}\ \bibnamefont {Lukin}},\ }\bibfield  {title} {\bibinfo {title}
  {{High-fidelity parallel entangling gates on a neutral-atom quantum
  computer}},\ }\href {https://doi.org/10.1038/s41586-023-06481-y} {\bibfield
  {journal} {\bibinfo  {journal} {Nature}\ }\textbf {\bibinfo {volume} {622}},\
  \bibinfo {pages} {268} (\bibinfo {year} {2023})}\BibitemShut {NoStop}%
\bibitem [{\citenamefont {Lis}\ \emph {et~al.}(2023)\citenamefont {Lis},
  \citenamefont {Senoo}, \citenamefont {McGrew}, \citenamefont {R{\"{o}}nchen},
  \citenamefont {Jenkins},\ and\ \citenamefont {Kaufman}}]{Lis2023}%
  \BibitemOpen
  \bibfield  {author} {\bibinfo {author} {\bibfnamefont {J.~W.}\ \bibnamefont
  {Lis}}, \bibinfo {author} {\bibfnamefont {A.}~\bibnamefont {Senoo}}, \bibinfo
  {author} {\bibfnamefont {W.~F.}\ \bibnamefont {McGrew}}, \bibinfo {author}
  {\bibfnamefont {F.}~\bibnamefont {R{\"{o}}nchen}}, \bibinfo {author}
  {\bibfnamefont {A.}~\bibnamefont {Jenkins}},\ and\ \bibinfo {author}
  {\bibfnamefont {A.~M.}\ \bibnamefont {Kaufman}},\ }\bibfield  {title}
  {\bibinfo {title} {{Midcircuit Operations Using the omg Architecture in
  Neutral Atom Arrays}},\ }\href {https://doi.org/10.1103/PhysRevX.13.041035}
  {\bibfield  {journal} {\bibinfo  {journal} {Phys. Rev. X}\ }\textbf {\bibinfo
  {volume} {13}},\ \bibinfo {pages} {041035} (\bibinfo {year}
  {2023})}\BibitemShut {NoStop}%
\bibitem [{\citenamefont {Dudinets}\ \emph {et~al.}(2026)\citenamefont
  {Dudinets}, \citenamefont {Straupe}, \citenamefont {Fedorov},\ and\
  \citenamefont {Lychkovskiy}}]{Dudinets2026}%
  \BibitemOpen
  \bibfield  {author} {\bibinfo {author} {\bibfnamefont {I.~V.}\ \bibnamefont
  {Dudinets}}, \bibinfo {author} {\bibfnamefont {S.~S.}\ \bibnamefont
  {Straupe}}, \bibinfo {author} {\bibfnamefont {A.~K.}\ \bibnamefont
  {Fedorov}},\ and\ \bibinfo {author} {\bibfnamefont {O.~V.}\ \bibnamefont
  {Lychkovskiy}},\ }\bibfield  {title} {\bibinfo {title} {All-to-all
  connectivity of {R}ydberg-atom-based quantum processors with messenger
  qubits},\ }\href {https://doi.org/10.1103/6bsx-k4m6} {\bibfield  {journal}
  {\bibinfo  {journal} {Phys. Rev. A}\ }\textbf {\bibinfo {volume} {113}},\
  \bibinfo {pages} {062602} (\bibinfo {year} {2026})}\BibitemShut {NoStop}%
\bibitem [{\citenamefont {Steane}(1997)}]{Steane1997}%
  \BibitemOpen
  \bibfield  {author} {\bibinfo {author} {\bibfnamefont {A.~M.}\ \bibnamefont
  {Steane}},\ }\bibfield  {title} {\bibinfo {title} {{Active Stabilization,
  Quantum Computation, and Quantum State Synthesis}},\ }\href
  {https://doi.org/10.1103/PhysRevLett.78.2252} {\bibfield  {journal} {\bibinfo
   {journal} {Phys. Rev. Lett.}\ }\textbf {\bibinfo {volume} {78}},\ \bibinfo
  {pages} {2252} (\bibinfo {year} {1997})}\BibitemShut {NoStop}%
\bibitem [{\citenamefont {Postler}\ \emph {et~al.}(2024)\citenamefont
  {Postler}, \citenamefont {Butt}, \citenamefont {Pogorelov}, \citenamefont
  {Marciniak}, \citenamefont {Heu{\ss}en}, \citenamefont {Blatt}, \citenamefont
  {Schindler}, \citenamefont {Rispler}, \citenamefont {M{\"{u}}ller},\ and\
  \citenamefont {Monz}}]{Postler2024}%
  \BibitemOpen
  \bibfield  {author} {\bibinfo {author} {\bibfnamefont {L.}~\bibnamefont
  {Postler}}, \bibinfo {author} {\bibfnamefont {F.}~\bibnamefont {Butt}},
  \bibinfo {author} {\bibfnamefont {I.}~\bibnamefont {Pogorelov}}, \bibinfo
  {author} {\bibfnamefont {C.~D.}\ \bibnamefont {Marciniak}}, \bibinfo {author}
  {\bibfnamefont {S.}~\bibnamefont {Heu{\ss}en}}, \bibinfo {author}
  {\bibfnamefont {R.}~\bibnamefont {Blatt}}, \bibinfo {author} {\bibfnamefont
  {P.}~\bibnamefont {Schindler}}, \bibinfo {author} {\bibfnamefont
  {M.}~\bibnamefont {Rispler}}, \bibinfo {author} {\bibfnamefont
  {M.}~\bibnamefont {M{\"{u}}ller}},\ and\ \bibinfo {author} {\bibfnamefont
  {T.}~\bibnamefont {Monz}},\ }\bibfield  {title} {\bibinfo {title}
  {{Demonstration of Fault-Tolerant Steane Quantum Error Correction}},\ }\href
  {https://doi.org/10.1103/PRXQuantum.5.030326} {\bibfield  {journal} {\bibinfo
   {journal} {PRX Quantum}\ }\textbf {\bibinfo {volume} {5}},\ \bibinfo {pages}
  {030326} (\bibinfo {year} {2024})}\BibitemShut {NoStop}%
\bibitem [{\citenamefont {Lib}\ \emph {et~al.}(2026)\citenamefont {Lib},
  \citenamefont {Timme}, \citenamefont {Ammenwerth}, \citenamefont {Gyger},
  \citenamefont {Tao}, \citenamefont {Sun}, \citenamefont {Bloch},\ and\
  \citenamefont {Zeiher}}]{Lib2026}%
  \BibitemOpen
  \bibfield  {author} {\bibinfo {author} {\bibfnamefont {O.}~\bibnamefont
  {Lib}}, \bibinfo {author} {\bibfnamefont {H.}~\bibnamefont {Timme}}, \bibinfo
  {author} {\bibfnamefont {M.}~\bibnamefont {Ammenwerth}}, \bibinfo {author}
  {\bibfnamefont {F.}~\bibnamefont {Gyger}}, \bibinfo {author} {\bibfnamefont
  {R.}~\bibnamefont {Tao}}, \bibinfo {author} {\bibfnamefont {S.}~\bibnamefont
  {Sun}}, \bibinfo {author} {\bibfnamefont {I.}~\bibnamefont {Bloch}},\ and\
  \bibinfo {author} {\bibfnamefont {J.}~\bibnamefont {Zeiher}},\ }\bibfield
  {title} {\bibinfo {title} {{Velocity-Enabled Quantum Computing with Neutral
  Atoms}},\ }\href {http://arxiv.org/abs/2603.15561} {\bibfield  {journal}
  {\bibinfo  {journal} {arXiv Prepr.}\ }\textbf {\bibinfo {volume}
  {2603.15561}} (\bibinfo {year} {2026})}\BibitemShut {NoStop}%
\bibitem [{\citenamefont {Huie}\ \emph {et~al.}(2023)\citenamefont {Huie},
  \citenamefont {Li}, \citenamefont {Chen}, \citenamefont {Hu}, \citenamefont
  {Jia}, \citenamefont {Sun},\ and\ \citenamefont {Covey}}]{Huie2023}%
  \BibitemOpen
  \bibfield  {author} {\bibinfo {author} {\bibfnamefont {W.}~\bibnamefont
  {Huie}}, \bibinfo {author} {\bibfnamefont {L.}~\bibnamefont {Li}}, \bibinfo
  {author} {\bibfnamefont {N.}~\bibnamefont {Chen}}, \bibinfo {author}
  {\bibfnamefont {X.}~\bibnamefont {Hu}}, \bibinfo {author} {\bibfnamefont
  {Z.}~\bibnamefont {Jia}}, \bibinfo {author} {\bibfnamefont {W.~K.~C.}\
  \bibnamefont {Sun}},\ and\ \bibinfo {author} {\bibfnamefont {J.~P.}\
  \bibnamefont {Covey}},\ }\bibfield  {title} {\bibinfo {title} {{Repetitive
  Readout and Real-Time Control of Nuclear Spin Qubits in 171Yb Atoms}},\
  }\href {https://doi.org/10.1103/PRXQuantum.4.030337} {\bibfield  {journal}
  {\bibinfo  {journal} {PRX Quantum}\ }\textbf {\bibinfo {volume} {4}},\
  \bibinfo {pages} {030337} (\bibinfo {year} {2023})}\BibitemShut {NoStop}%
\bibitem [{\citenamefont {Chen}\ \emph {et~al.}(2022)\citenamefont {Chen},
  \citenamefont {Li}, \citenamefont {Huie}, \citenamefont {Zhao}, \citenamefont
  {Vetter}, \citenamefont {Greene},\ and\ \citenamefont {Covey}}]{Chen2022}%
  \BibitemOpen
  \bibfield  {author} {\bibinfo {author} {\bibfnamefont {N.}~\bibnamefont
  {Chen}}, \bibinfo {author} {\bibfnamefont {L.}~\bibnamefont {Li}}, \bibinfo
  {author} {\bibfnamefont {W.}~\bibnamefont {Huie}}, \bibinfo {author}
  {\bibfnamefont {M.}~\bibnamefont {Zhao}}, \bibinfo {author} {\bibfnamefont
  {I.}~\bibnamefont {Vetter}}, \bibinfo {author} {\bibfnamefont {C.~H.}\
  \bibnamefont {Greene}},\ and\ \bibinfo {author} {\bibfnamefont {J.~P.}\
  \bibnamefont {Covey}},\ }\bibfield  {title} {\bibinfo {title} {{Analyzing the
  Rydberg-based optical-metastable-ground architecture for $^{171}$Yb nuclear
  spins}},\ }\href {https://doi.org/10.1103/PhysRevA.105.052438} {\bibfield
  {journal} {\bibinfo  {journal} {Phys. Rev. A}\ }\textbf {\bibinfo {volume}
  {105}},\ \bibinfo {pages} {052438} (\bibinfo {year} {2022})}\BibitemShut
  {NoStop}%
\bibitem [{\citenamefont {Peper}\ \emph {et~al.}(2025)\citenamefont {Peper},
  \citenamefont {Li}, \citenamefont {Knapp}, \citenamefont {Bileska},
  \citenamefont {Ma}, \citenamefont {Liu}, \citenamefont {Peng}, \citenamefont
  {Zhang}, \citenamefont {Horvath}, \citenamefont {Burgers},\ and\
  \citenamefont {Thompson}}]{Peper2024}%
  \BibitemOpen
  \bibfield  {author} {\bibinfo {author} {\bibfnamefont {M.}~\bibnamefont
  {Peper}}, \bibinfo {author} {\bibfnamefont {Y.}~\bibnamefont {Li}}, \bibinfo
  {author} {\bibfnamefont {D.~Y.}\ \bibnamefont {Knapp}}, \bibinfo {author}
  {\bibfnamefont {M.}~\bibnamefont {Bileska}}, \bibinfo {author} {\bibfnamefont
  {S.}~\bibnamefont {Ma}}, \bibinfo {author} {\bibfnamefont {G.}~\bibnamefont
  {Liu}}, \bibinfo {author} {\bibfnamefont {P.}~\bibnamefont {Peng}}, \bibinfo
  {author} {\bibfnamefont {B.}~\bibnamefont {Zhang}}, \bibinfo {author}
  {\bibfnamefont {S.~P.}\ \bibnamefont {Horvath}}, \bibinfo {author}
  {\bibfnamefont {A.~P.}\ \bibnamefont {Burgers}},\ and\ \bibinfo {author}
  {\bibfnamefont {J.~D.}\ \bibnamefont {Thompson}},\ }\bibfield  {title}
  {\bibinfo {title} {{Spectroscopy and Modeling of $^{171}$Yb Rydberg States
  for High-Fidelity Two-Qubit Gates}},\ }\href
  {https://doi.org/10.1103/PhysRevX.15.011009} {\bibfield  {journal} {\bibinfo
  {journal} {Phys. Rev. X}\ }\textbf {\bibinfo {volume} {15}},\ \bibinfo
  {pages} {011009} (\bibinfo {year} {2025})}\BibitemShut {NoStop}%
\bibitem [{\citenamefont {Tuchendler}\ \emph {et~al.}(2008)\citenamefont
  {Tuchendler}, \citenamefont {Lance}, \citenamefont {Browaeys}, \citenamefont
  {Sortais},\ and\ \citenamefont {Grangier}}]{Tuchendler2008}%
  \BibitemOpen
  \bibfield  {author} {\bibinfo {author} {\bibfnamefont {C.}~\bibnamefont
  {Tuchendler}}, \bibinfo {author} {\bibfnamefont {A.~M.}\ \bibnamefont
  {Lance}}, \bibinfo {author} {\bibfnamefont {A.}~\bibnamefont {Browaeys}},
  \bibinfo {author} {\bibfnamefont {Y.~R.~P.}\ \bibnamefont {Sortais}},\ and\
  \bibinfo {author} {\bibfnamefont {P.}~\bibnamefont {Grangier}},\ }\bibfield
  {title} {\bibinfo {title} {{Energy distribution and cooling of a single atom
  in an optical tweezer}},\ }\href {https://doi.org/10.1103/PhysRevA.78.033425}
  {\bibfield  {journal} {\bibinfo  {journal} {Phys. Rev. A}\ }\textbf {\bibinfo
  {volume} {78}},\ \bibinfo {pages} {033425} (\bibinfo {year}
  {2008})}\BibitemShut {NoStop}%
\bibitem [{\citenamefont {Manetsch}\ \emph {et~al.}(2025)\citenamefont
  {Manetsch}, \citenamefont {Nomura}, \citenamefont {Bataille}, \citenamefont
  {Lv}, \citenamefont {Leung},\ and\ \citenamefont {Endres}}]{Manetsch2024}%
  \BibitemOpen
  \bibfield  {author} {\bibinfo {author} {\bibfnamefont {H.~J.}\ \bibnamefont
  {Manetsch}}, \bibinfo {author} {\bibfnamefont {G.}~\bibnamefont {Nomura}},
  \bibinfo {author} {\bibfnamefont {E.}~\bibnamefont {Bataille}}, \bibinfo
  {author} {\bibfnamefont {X.}~\bibnamefont {Lv}}, \bibinfo {author}
  {\bibfnamefont {K.~H.}\ \bibnamefont {Leung}},\ and\ \bibinfo {author}
  {\bibfnamefont {M.}~\bibnamefont {Endres}},\ }\bibfield  {title} {\bibinfo
  {title} {{A tweezer array with 6,100 highly coherent atomic qubits}},\ }\href
  {https://doi.org/10.1038/s41586-025-09641-4} {\bibfield  {journal} {\bibinfo
  {journal} {Nature}\ }\textbf {\bibinfo {volume} {647}},\ \bibinfo {pages}
  {60} (\bibinfo {year} {2025})}\BibitemShut {NoStop}%
\bibitem [{\citenamefont {Lu}\ \emph {et~al.}(2026)\citenamefont {Lu},
  \citenamefont {Song}, \citenamefont {Xiang}, \citenamefont {Ho},
  \citenamefont {Lee}, \citenamefont {Yan},\ and\ \citenamefont
  {Stamper-Kurn}}]{Lu2025}%
  \BibitemOpen
  \bibfield  {author} {\bibinfo {author} {\bibfnamefont {Y.-H.}\ \bibnamefont
  {Lu}}, \bibinfo {author} {\bibfnamefont {N.}~\bibnamefont {Song}}, \bibinfo
  {author} {\bibfnamefont {T.}~\bibnamefont {Xiang}}, \bibinfo {author}
  {\bibfnamefont {J.}~\bibnamefont {Ho}}, \bibinfo {author} {\bibfnamefont
  {T.-C.}\ \bibnamefont {Lee}}, \bibinfo {author} {\bibfnamefont
  {Z.}~\bibnamefont {Yan}},\ and\ \bibinfo {author} {\bibfnamefont {D.~M.}\
  \bibnamefont {Stamper-Kurn}},\ }\bibfield  {title} {\bibinfo {title}
  {{Astigmatism-free 3D optical tweezer control for rapid atom
  rearrangement}},\ }\href {https://doi.org/10.1364/OPTICAQ.583554} {\bibfield
  {journal} {\bibinfo  {journal} {Optica Quantum}\ }\textbf {\bibinfo {volume}
  {4}},\ \bibinfo {pages} {241} (\bibinfo {year} {2026})}\BibitemShut {NoStop}%
\bibitem [{\citenamefont {Picard}\ and\ \citenamefont
  {Endres}(2026)}]{Picard2025}%
  \BibitemOpen
  \bibfield  {author} {\bibinfo {author} {\bibfnamefont {L.~R.~B.}\
  \bibnamefont {Picard}}\ and\ \bibinfo {author} {\bibfnamefont
  {M.}~\bibnamefont {Endres}},\ }\bibfield  {title} {\bibinfo {title} {{A
  three-dimensional acousto-optic deflector}},\ }\href
  {https://doi.org/10.1016/j.device.2026.101178} {\bibfield  {journal}
  {\bibinfo  {journal} {Device}\ }\textbf {\bibinfo {volume} {4}},\ \bibinfo
  {pages} {101178} (\bibinfo {year} {2026})}\BibitemShut {NoStop}%
\bibitem [{\citenamefont {Guo}\ \emph {et~al.}(2025)\citenamefont {Guo},
  \citenamefont {van Herk}, \citenamefont {Vredenbregt},\ and\ \citenamefont
  {Kokkelmans}}]{Guo2025}%
  \BibitemOpen
  \bibfield  {author} {\bibinfo {author} {\bibfnamefont {Z.}~\bibnamefont
  {Guo}}, \bibinfo {author} {\bibfnamefont {R.~A.~H.}\ \bibnamefont {van
  Herk}}, \bibinfo {author} {\bibfnamefont {E.~J.~D.}\ \bibnamefont
  {Vredenbregt}},\ and\ \bibinfo {author} {\bibfnamefont {S.~J. J. M.~F.}\
  \bibnamefont {Kokkelmans}},\ }\bibfield  {title} {\bibinfo {title}
  {{Acousto-optic lens for 3D shuttling of atoms in a neutral atom quantum
  computer}},\ }\href {http://arxiv.org/abs/2510.09398} {\bibfield  {journal}
  {\bibinfo  {journal} {arXiv Prepr.}\ }\textbf {\bibinfo {volume}
  {2510.09398}} (\bibinfo {year} {2025})}\BibitemShut {NoStop}%
\bibitem [{\citenamefont {Shaw}\ \emph {et~al.}(2026)\citenamefont {Shaw},
  \citenamefont {Soper}, \citenamefont {Shadmany}, \citenamefont {Kumar},
  \citenamefont {Palm}, \citenamefont {Koh}, \citenamefont {Kaxiras},
  \citenamefont {Taneja}, \citenamefont {Jaffe}, \citenamefont {Schuster},\
  and\ \citenamefont {Simon}}]{Shaw2025}%
  \BibitemOpen
  \bibfield  {author} {\bibinfo {author} {\bibfnamefont {A.~L.}\ \bibnamefont
  {Shaw}}, \bibinfo {author} {\bibfnamefont {A.}~\bibnamefont {Soper}},
  \bibinfo {author} {\bibfnamefont {D.}~\bibnamefont {Shadmany}}, \bibinfo
  {author} {\bibfnamefont {A.}~\bibnamefont {Kumar}}, \bibinfo {author}
  {\bibfnamefont {L.}~\bibnamefont {Palm}}, \bibinfo {author} {\bibfnamefont
  {D.-Y.}\ \bibnamefont {Koh}}, \bibinfo {author} {\bibfnamefont
  {V.}~\bibnamefont {Kaxiras}}, \bibinfo {author} {\bibfnamefont
  {L.}~\bibnamefont {Taneja}}, \bibinfo {author} {\bibfnamefont
  {M.}~\bibnamefont {Jaffe}}, \bibinfo {author} {\bibfnamefont {D.~I.}\
  \bibnamefont {Schuster}},\ and\ \bibinfo {author} {\bibfnamefont
  {J.}~\bibnamefont {Simon}},\ }\bibfield  {title} {\bibinfo {title} {{A
  cavity-array microscope for parallel single-atom interfacing}},\ }\href
  {https://doi.org/10.1038/s41586-025-10035-9} {\bibfield  {journal} {\bibinfo
  {journal} {Nature}\ }\textbf {\bibinfo {volume} {650}},\ \bibinfo {pages}
  {320} (\bibinfo {year} {2026})}\BibitemShut {NoStop}%
\bibitem [{\citenamefont {Chiaverini}\ \emph {et~al.}(2004)\citenamefont
  {Chiaverini}, \citenamefont {Leibfried}, \citenamefont {Schaetz},
  \citenamefont {Barrett}, \citenamefont {Blakestad}, \citenamefont {Britton},
  \citenamefont {Itano}, \citenamefont {Jost}, \citenamefont {Knill},
  \citenamefont {Langer}, \citenamefont {Ozeri},\ and\ \citenamefont
  {Wineland}}]{Chiaverini2004}%
  \BibitemOpen
  \bibfield  {author} {\bibinfo {author} {\bibfnamefont {J.}~\bibnamefont
  {Chiaverini}}, \bibinfo {author} {\bibfnamefont {D.}~\bibnamefont
  {Leibfried}}, \bibinfo {author} {\bibfnamefont {T.}~\bibnamefont {Schaetz}},
  \bibinfo {author} {\bibfnamefont {M.~D.}\ \bibnamefont {Barrett}}, \bibinfo
  {author} {\bibfnamefont {R.~B.}\ \bibnamefont {Blakestad}}, \bibinfo {author}
  {\bibfnamefont {J.}~\bibnamefont {Britton}}, \bibinfo {author} {\bibfnamefont
  {W.~M.}\ \bibnamefont {Itano}}, \bibinfo {author} {\bibfnamefont {J.~D.}\
  \bibnamefont {Jost}}, \bibinfo {author} {\bibfnamefont {E.}~\bibnamefont
  {Knill}}, \bibinfo {author} {\bibfnamefont {C.}~\bibnamefont {Langer}},
  \bibinfo {author} {\bibfnamefont {R.}~\bibnamefont {Ozeri}},\ and\ \bibinfo
  {author} {\bibfnamefont {D.~J.}\ \bibnamefont {Wineland}},\ }\bibfield
  {title} {\bibinfo {title} {{Realization of quantum error correction}},\
  }\href {https://doi.org/10.1038/nature03074} {\bibfield  {journal} {\bibinfo
  {journal} {Nature}\ }\textbf {\bibinfo {volume} {432}},\ \bibinfo {pages}
  {602} (\bibinfo {year} {2004})}\BibitemShut {NoStop}%
\bibitem [{\citenamefont {Schaetz}\ \emph {et~al.}(2004)\citenamefont
  {Schaetz}, \citenamefont {Barrett}, \citenamefont {Leibfried}, \citenamefont
  {Chiaverini}, \citenamefont {Britton}, \citenamefont {Itano}, \citenamefont
  {Jost}, \citenamefont {Langer},\ and\ \citenamefont
  {Wineland}}]{Schaetz2004}%
  \BibitemOpen
  \bibfield  {author} {\bibinfo {author} {\bibfnamefont {T.}~\bibnamefont
  {Schaetz}}, \bibinfo {author} {\bibfnamefont {M.~D.}\ \bibnamefont
  {Barrett}}, \bibinfo {author} {\bibfnamefont {D.}~\bibnamefont {Leibfried}},
  \bibinfo {author} {\bibfnamefont {J.}~\bibnamefont {Chiaverini}}, \bibinfo
  {author} {\bibfnamefont {J.}~\bibnamefont {Britton}}, \bibinfo {author}
  {\bibfnamefont {W.~M.}\ \bibnamefont {Itano}}, \bibinfo {author}
  {\bibfnamefont {J.~D.}\ \bibnamefont {Jost}}, \bibinfo {author}
  {\bibfnamefont {C.}~\bibnamefont {Langer}},\ and\ \bibinfo {author}
  {\bibfnamefont {D.~J.}\ \bibnamefont {Wineland}},\ }\bibfield  {title}
  {\bibinfo {title} {{Quantum Dense Coding with Atomic Qubits}},\ }\href
  {https://doi.org/10.1103/PhysRevLett.93.040505} {\bibfield  {journal}
  {\bibinfo  {journal} {Phys. Rev. Lett.}\ }\textbf {\bibinfo {volume} {93}},\
  \bibinfo {pages} {040505} (\bibinfo {year} {2004})}\BibitemShut {NoStop}%
\bibitem [{\citenamefont {Shaw}\ \emph {et~al.}(2024)\citenamefont {Shaw},
  \citenamefont {Finkelstein}, \citenamefont {Tsai}, \citenamefont {Scholl},
  \citenamefont {Yoon}, \citenamefont {Choi},\ and\ \citenamefont
  {Endres}}]{Shaw2024}%
  \BibitemOpen
  \bibfield  {author} {\bibinfo {author} {\bibfnamefont {A.~L.}\ \bibnamefont
  {Shaw}}, \bibinfo {author} {\bibfnamefont {R.}~\bibnamefont {Finkelstein}},
  \bibinfo {author} {\bibfnamefont {R.~B.-S.}\ \bibnamefont {Tsai}}, \bibinfo
  {author} {\bibfnamefont {P.}~\bibnamefont {Scholl}}, \bibinfo {author}
  {\bibfnamefont {T.~H.}\ \bibnamefont {Yoon}}, \bibinfo {author}
  {\bibfnamefont {J.}~\bibnamefont {Choi}},\ and\ \bibinfo {author}
  {\bibfnamefont {M.}~\bibnamefont {Endres}},\ }\bibfield  {title} {\bibinfo
  {title} {{Multi-ensemble metrology by programming local rotations with atom
  movements}},\ }\href {https://doi.org/10.1038/s41567-023-02323-w} {\bibfield
  {journal} {\bibinfo  {journal} {Nat. Phys.}\ }\textbf {\bibinfo {volume}
  {20}},\ \bibinfo {pages} {195} (\bibinfo {year} {2024})}\BibitemShut
  {NoStop}%
\bibitem [{\citenamefont {Levine}\ \emph {et~al.}(2019)\citenamefont {Levine},
  \citenamefont {Keesling}, \citenamefont {Semeghini}, \citenamefont {Omran},
  \citenamefont {Wang}, \citenamefont {Ebadi}, \citenamefont {Bernien},
  \citenamefont {Greiner}, \citenamefont {Vuleti{\'{c}}}, \citenamefont
  {Pichler},\ and\ \citenamefont {Lukin}}]{Levine2019}%
  \BibitemOpen
  \bibfield  {author} {\bibinfo {author} {\bibfnamefont {H.}~\bibnamefont
  {Levine}}, \bibinfo {author} {\bibfnamefont {A.}~\bibnamefont {Keesling}},
  \bibinfo {author} {\bibfnamefont {G.}~\bibnamefont {Semeghini}}, \bibinfo
  {author} {\bibfnamefont {A.}~\bibnamefont {Omran}}, \bibinfo {author}
  {\bibfnamefont {T.~T.}\ \bibnamefont {Wang}}, \bibinfo {author}
  {\bibfnamefont {S.}~\bibnamefont {Ebadi}}, \bibinfo {author} {\bibfnamefont
  {H.}~\bibnamefont {Bernien}}, \bibinfo {author} {\bibfnamefont
  {M.}~\bibnamefont {Greiner}}, \bibinfo {author} {\bibfnamefont
  {V.}~\bibnamefont {Vuleti{\'{c}}}}, \bibinfo {author} {\bibfnamefont
  {H.}~\bibnamefont {Pichler}},\ and\ \bibinfo {author} {\bibfnamefont {M.~D.}\
  \bibnamefont {Lukin}},\ }\bibfield  {title} {\bibinfo {title} {{Parallel
  Implementation of High-Fidelity Multiqubit Gates with Neutral Atoms}},\
  }\href {https://doi.org/10.1103/PhysRevLett.123.170503} {\bibfield  {journal}
  {\bibinfo  {journal} {Phys. Rev. Lett.}\ }\textbf {\bibinfo {volume} {123}},\
  \bibinfo {pages} {170503} (\bibinfo {year} {2019})}\BibitemShut {NoStop}%
\bibitem [{\citenamefont {Graham}\ \emph {et~al.}(2019)\citenamefont {Graham},
  \citenamefont {Kwon}, \citenamefont {Grinkemeyer}, \citenamefont {Marra},
  \citenamefont {Jiang}, \citenamefont {Lichtman}, \citenamefont {Sun},
  \citenamefont {Ebert},\ and\ \citenamefont {Saffman}}]{Graham2019}%
  \BibitemOpen
  \bibfield  {author} {\bibinfo {author} {\bibfnamefont {T.~M.}\ \bibnamefont
  {Graham}}, \bibinfo {author} {\bibfnamefont {M.}~\bibnamefont {Kwon}},
  \bibinfo {author} {\bibfnamefont {B.}~\bibnamefont {Grinkemeyer}}, \bibinfo
  {author} {\bibfnamefont {Z.}~\bibnamefont {Marra}}, \bibinfo {author}
  {\bibfnamefont {X.}~\bibnamefont {Jiang}}, \bibinfo {author} {\bibfnamefont
  {M.~T.}\ \bibnamefont {Lichtman}}, \bibinfo {author} {\bibfnamefont
  {Y.}~\bibnamefont {Sun}}, \bibinfo {author} {\bibfnamefont {M.}~\bibnamefont
  {Ebert}},\ and\ \bibinfo {author} {\bibfnamefont {M.}~\bibnamefont
  {Saffman}},\ }\bibfield  {title} {\bibinfo {title} {{Rydberg-Mediated
  Entanglement in a Two-Dimensional Neutral Atom Qubit Array}},\ }\href
  {https://doi.org/10.1103/PhysRevLett.123.230501} {\bibfield  {journal}
  {\bibinfo  {journal} {Phys. Rev. Lett.}\ }\textbf {\bibinfo {volume} {123}},\
  \bibinfo {pages} {230501} (\bibinfo {year} {2019})}\BibitemShut {NoStop}%
\bibitem [{\citenamefont {Tsai}\ \emph {et~al.}(2025)\citenamefont {Tsai},
  \citenamefont {Sun}, \citenamefont {Shaw}, \citenamefont {Finkelstein},\ and\
  \citenamefont {Endres}}]{Tsai2025}%
  \BibitemOpen
  \bibfield  {author} {\bibinfo {author} {\bibfnamefont {R.~B.-S.}\
  \bibnamefont {Tsai}}, \bibinfo {author} {\bibfnamefont {X.}~\bibnamefont
  {Sun}}, \bibinfo {author} {\bibfnamefont {A.~L.}\ \bibnamefont {Shaw}},
  \bibinfo {author} {\bibfnamefont {R.}~\bibnamefont {Finkelstein}},\ and\
  \bibinfo {author} {\bibfnamefont {M.}~\bibnamefont {Endres}},\ }\bibfield
  {title} {\bibinfo {title} {{Benchmarking and Fidelity Response Theory of
  High-Fidelity Rydberg Entangling Gates}},\ }\href
  {https://doi.org/10.1103/PRXQuantum.6.010331} {\bibfield  {journal} {\bibinfo
   {journal} {PRX Quantum}\ }\textbf {\bibinfo {volume} {6}},\ \bibinfo {pages}
  {010331} (\bibinfo {year} {2025})}\BibitemShut {NoStop}%
\bibitem [{\citenamefont {Jia}\ \emph {et~al.}(2026)\citenamefont {Jia},
  \citenamefont {Yu}, \citenamefont {Hu}, \citenamefont {Li}, \citenamefont
  {Zheng}, \citenamefont {Monroe},\ and\ \citenamefont {Covey}}]{Jia2026}%
  \BibitemOpen
  \bibfield  {author} {\bibinfo {author} {\bibfnamefont {Z.}~\bibnamefont
  {Jia}}, \bibinfo {author} {\bibfnamefont {Y.}~\bibnamefont {Yu}}, \bibinfo
  {author} {\bibfnamefont {X.}~\bibnamefont {Hu}}, \bibinfo {author}
  {\bibfnamefont {L.}~\bibnamefont {Li}}, \bibinfo {author} {\bibfnamefont
  {J.}~\bibnamefont {Zheng}}, \bibinfo {author} {\bibfnamefont
  {C.}~\bibnamefont {Monroe}},\ and\ \bibinfo {author} {\bibfnamefont {J.~P.}\
  \bibnamefont {Covey}},\ }\bibfield  {title} {\bibinfo {title}
  {{Detuning-robust Rydberg entangling gates from echoed pulses}},\ }\href
  {http://arxiv.org/abs/2608.26446} {\bibfield  {journal} {\bibinfo  {journal}
  {arXiv Prepr.}\ }\textbf {\bibinfo {volume} {2608.26446}} (\bibinfo {year}
  {2026})}\BibitemShut {NoStop}%
\bibitem [{\citenamefont {Bataille}\ \emph {et~al.}(2026)\citenamefont
  {Bataille}, \citenamefont {Nomura},\ and\ \citenamefont
  {Endres}}]{Bataille2026}%
  \BibitemOpen
  \bibfield  {author} {\bibinfo {author} {\bibfnamefont {E.}~\bibnamefont
  {Bataille}}, \bibinfo {author} {\bibfnamefont {G.}~\bibnamefont {Nomura}},\
  and\ \bibinfo {author} {\bibfnamefont {M.}~\bibnamefont {Endres}},\
  }\bibfield  {title} {\bibinfo {title} {{Detuning- and Stark-robust Rydberg
  gates}},\ }\href {http://arxiv.org/abs/2608.27426} {\bibfield  {journal}
  {\bibinfo  {journal} {arXiv Prepr.}\ }\textbf {\bibinfo {volume}
  {2608.27426}} (\bibinfo {year} {2026})}\BibitemShut {NoStop}%
\bibitem [{\citenamefont {Madjarov}\ \emph {et~al.}(2020)\citenamefont
  {Madjarov}, \citenamefont {Covey}, \citenamefont {Shaw}, \citenamefont
  {Choi}, \citenamefont {Kale}, \citenamefont {Cooper}, \citenamefont
  {Pichler}, \citenamefont {Schkolnik}, \citenamefont {Williams},\ and\
  \citenamefont {Endres}}]{Madjarov2020}%
  \BibitemOpen
  \bibfield  {author} {\bibinfo {author} {\bibfnamefont {I.~S.}\ \bibnamefont
  {Madjarov}}, \bibinfo {author} {\bibfnamefont {J.~P.}\ \bibnamefont {Covey}},
  \bibinfo {author} {\bibfnamefont {A.~L.}\ \bibnamefont {Shaw}}, \bibinfo
  {author} {\bibfnamefont {J.}~\bibnamefont {Choi}}, \bibinfo {author}
  {\bibfnamefont {A.}~\bibnamefont {Kale}}, \bibinfo {author} {\bibfnamefont
  {A.}~\bibnamefont {Cooper}}, \bibinfo {author} {\bibfnamefont
  {H.}~\bibnamefont {Pichler}}, \bibinfo {author} {\bibfnamefont
  {V.}~\bibnamefont {Schkolnik}}, \bibinfo {author} {\bibfnamefont {J.~R.}\
  \bibnamefont {Williams}},\ and\ \bibinfo {author} {\bibfnamefont
  {M.}~\bibnamefont {Endres}},\ }\bibfield  {title} {\bibinfo {title}
  {{High-fidelity entanglement and detection of alkaline-earth Rydberg
  atoms}},\ }\href {https://doi.org/10.1038/s41567-020-0903-z} {\bibfield
  {journal} {\bibinfo  {journal} {Nat. Phys.}\ }\textbf {\bibinfo {volume}
  {16}},\ \bibinfo {pages} {857} (\bibinfo {year} {2020})}\BibitemShut
  {NoStop}%
\bibitem [{\citenamefont {Burgers}\ \emph {et~al.}(2022)\citenamefont
  {Burgers}, \citenamefont {Ma}, \citenamefont {Saskin}, \citenamefont
  {Wilson}, \citenamefont {Alarc{\'{o}}n}, \citenamefont {Greene},\ and\
  \citenamefont {Thompson}}]{Burgers2021}%
  \BibitemOpen
  \bibfield  {author} {\bibinfo {author} {\bibfnamefont {A.~P.}\ \bibnamefont
  {Burgers}}, \bibinfo {author} {\bibfnamefont {S.}~\bibnamefont {Ma}},
  \bibinfo {author} {\bibfnamefont {S.}~\bibnamefont {Saskin}}, \bibinfo
  {author} {\bibfnamefont {J.}~\bibnamefont {Wilson}}, \bibinfo {author}
  {\bibfnamefont {M.~A.}\ \bibnamefont {Alarc{\'{o}}n}}, \bibinfo {author}
  {\bibfnamefont {C.~H.}\ \bibnamefont {Greene}},\ and\ \bibinfo {author}
  {\bibfnamefont {J.~D.}\ \bibnamefont {Thompson}},\ }\bibfield  {title}
  {\bibinfo {title} {{Controlling Rydberg Excitations Using Ion-Core
  Transitions in Alkaline-Earth Atom-Tweezer Arrays}},\ }\href
  {https://doi.org/10.1103/PRXQuantum.3.020326} {\bibfield  {journal} {\bibinfo
   {journal} {PRX Quantum}\ }\textbf {\bibinfo {volume} {3}},\ \bibinfo {pages}
  {020326} (\bibinfo {year} {2022})}\BibitemShut {NoStop}%
\bibitem [{\citenamefont {Sackett}\ \emph {et~al.}(2000)\citenamefont
  {Sackett}, \citenamefont {Kielpinski}, \citenamefont {King}, \citenamefont
  {Langer}, \citenamefont {Meyer}, \citenamefont {Myatt}, \citenamefont {Rowe},
  \citenamefont {Turchette}, \citenamefont {Itano}, \citenamefont {Wineland},\
  and\ \citenamefont {Monroe}}]{Sackett2000}%
  \BibitemOpen
  \bibfield  {author} {\bibinfo {author} {\bibfnamefont {C.~A.}\ \bibnamefont
  {Sackett}}, \bibinfo {author} {\bibfnamefont {D.}~\bibnamefont {Kielpinski}},
  \bibinfo {author} {\bibfnamefont {B.~E.}\ \bibnamefont {King}}, \bibinfo
  {author} {\bibfnamefont {C.}~\bibnamefont {Langer}}, \bibinfo {author}
  {\bibfnamefont {V.}~\bibnamefont {Meyer}}, \bibinfo {author} {\bibfnamefont
  {C.~J.}\ \bibnamefont {Myatt}}, \bibinfo {author} {\bibfnamefont
  {M.}~\bibnamefont {Rowe}}, \bibinfo {author} {\bibfnamefont {Q.~A.}\
  \bibnamefont {Turchette}}, \bibinfo {author} {\bibfnamefont {W.~M.}\
  \bibnamefont {Itano}}, \bibinfo {author} {\bibfnamefont {D.~J.}\ \bibnamefont
  {Wineland}},\ and\ \bibinfo {author} {\bibfnamefont {C.}~\bibnamefont
  {Monroe}},\ }\bibfield  {title} {\bibinfo {title} {{Experimental entanglement
  of four particles}},\ }\href {https://doi.org/10.1038/35005011} {\bibfield
  {journal} {\bibinfo  {journal} {Nature}\ }\textbf {\bibinfo {volume} {404}},\
  \bibinfo {pages} {256} (\bibinfo {year} {2000})}\BibitemShut {NoStop}%
\bibitem [{\citenamefont {G{\"{u}}hne}\ and\ \citenamefont
  {T{\'{o}}th}(2009)}]{Guhne2009}%
  \BibitemOpen
  \bibfield  {author} {\bibinfo {author} {\bibfnamefont {O.}~\bibnamefont
  {G{\"{u}}hne}}\ and\ \bibinfo {author} {\bibfnamefont {G.}~\bibnamefont
  {T{\'{o}}th}},\ }\bibfield  {title} {\bibinfo {title} {{Entanglement
  detection}},\ }\href {https://doi.org/10.1016/j.physrep.2009.02.004}
  {\bibfield  {journal} {\bibinfo  {journal} {Phys. Rep.}\ }\textbf {\bibinfo
  {volume} {474}},\ \bibinfo {pages} {1} (\bibinfo {year} {2009})}\BibitemShut
  {NoStop}%
\bibitem [{\citenamefont {Senoo}\ \emph {et~al.}(2026)\citenamefont {Senoo},
  \citenamefont {Baumg{\"{a}}rtner}, \citenamefont {Lis}, \citenamefont
  {Vaidya}, \citenamefont {Zeng}, \citenamefont {Giudici}, \citenamefont
  {Pichler},\ and\ \citenamefont {Kaufman}}]{Senoo2025}%
  \BibitemOpen
  \bibfield  {author} {\bibinfo {author} {\bibfnamefont {A.}~\bibnamefont
  {Senoo}}, \bibinfo {author} {\bibfnamefont {A.}~\bibnamefont
  {Baumg{\"{a}}rtner}}, \bibinfo {author} {\bibfnamefont {J.~W.}\ \bibnamefont
  {Lis}}, \bibinfo {author} {\bibfnamefont {G.~M.}\ \bibnamefont {Vaidya}},
  \bibinfo {author} {\bibfnamefont {Z.}~\bibnamefont {Zeng}}, \bibinfo {author}
  {\bibfnamefont {G.}~\bibnamefont {Giudici}}, \bibinfo {author} {\bibfnamefont
  {H.}~\bibnamefont {Pichler}},\ and\ \bibinfo {author} {\bibfnamefont {A.~M.}\
  \bibnamefont {Kaufman}},\ }\bibfield  {title} {\bibinfo {title}
  {{High-fidelity entanglement and coherent multi-qubit mapping in an atom
  array}},\ }\href {https://doi.org/10.1038/s41567-026-03258-8} {\bibfield
  {journal} {\bibinfo  {journal} {Nat. Phys.}\ }\textbf {\bibinfo {volume}
  {22}},\ \bibinfo {pages} {903} (\bibinfo {year} {2026})}\BibitemShut
  {NoStop}%
\bibitem [{\citenamefont {{Muzi Falconi}}\ \emph {et~al.}(2025)\citenamefont
  {{Muzi Falconi}}, \citenamefont {Panza}, \citenamefont {Sbernardori},
  \citenamefont {Forti}, \citenamefont {Klemt}, \citenamefont {{Abdel Karim}},
  \citenamefont {Marinelli},\ and\ \citenamefont {Scazza}}]{MuziFalconi2025}%
  \BibitemOpen
  \bibfield  {author} {\bibinfo {author} {\bibfnamefont {A.}~\bibnamefont
  {{Muzi Falconi}}}, \bibinfo {author} {\bibfnamefont {R.}~\bibnamefont
  {Panza}}, \bibinfo {author} {\bibfnamefont {S.}~\bibnamefont {Sbernardori}},
  \bibinfo {author} {\bibfnamefont {R.}~\bibnamefont {Forti}}, \bibinfo
  {author} {\bibfnamefont {R.}~\bibnamefont {Klemt}}, \bibinfo {author}
  {\bibfnamefont {O.}~\bibnamefont {{Abdel Karim}}}, \bibinfo {author}
  {\bibfnamefont {M.}~\bibnamefont {Marinelli}},\ and\ \bibinfo {author}
  {\bibfnamefont {F.}~\bibnamefont {Scazza}},\ }\bibfield  {title} {\bibinfo
  {title} {{Microsecond-Scale High-Survival and Number-Resolved Detection of
  Ytterbium Atom Arrays}},\ }\href {https://doi.org/10.1103/n3bg-7yw7}
  {\bibfield  {journal} {\bibinfo  {journal} {Phys. Rev. Lett.}\ }\textbf
  {\bibinfo {volume} {135}},\ \bibinfo {pages} {203402} (\bibinfo {year}
  {2025})}\BibitemShut {NoStop}%
\bibitem [{\citenamefont {Fowler}\ \emph {et~al.}(2012)\citenamefont {Fowler},
  \citenamefont {Mariantoni}, \citenamefont {Martinis},\ and\ \citenamefont
  {Cleland}}]{Fowler2012}%
  \BibitemOpen
  \bibfield  {author} {\bibinfo {author} {\bibfnamefont {A.~G.}\ \bibnamefont
  {Fowler}}, \bibinfo {author} {\bibfnamefont {M.}~\bibnamefont {Mariantoni}},
  \bibinfo {author} {\bibfnamefont {J.~M.}\ \bibnamefont {Martinis}},\ and\
  \bibinfo {author} {\bibfnamefont {A.~N.}\ \bibnamefont {Cleland}},\
  }\bibfield  {title} {\bibinfo {title} {{Surface codes: Towards practical
  large-scale quantum computation}},\ }\href
  {https://doi.org/10.1103/PhysRevA.86.032324} {\bibfield  {journal} {\bibinfo
  {journal} {Phys. Rev. A}\ }\textbf {\bibinfo {volume} {86}},\ \bibinfo
  {pages} {032324} (\bibinfo {year} {2012})}\BibitemShut {NoStop}%
\bibitem [{\citenamefont {Tomita}\ and\ \citenamefont
  {Svore}(2014)}]{Tomita2014}%
  \BibitemOpen
  \bibfield  {author} {\bibinfo {author} {\bibfnamefont {Y.}~\bibnamefont
  {Tomita}}\ and\ \bibinfo {author} {\bibfnamefont {K.~M.}\ \bibnamefont
  {Svore}},\ }\bibfield  {title} {\bibinfo {title} {{Low-distance surface codes
  under realistic quantum noise}},\ }\href
  {https://doi.org/10.1103/PhysRevA.90.062320} {\bibfield  {journal} {\bibinfo
  {journal} {Phys. Rev. A}\ }\textbf {\bibinfo {volume} {90}},\ \bibinfo
  {pages} {062320} (\bibinfo {year} {2014})}\BibitemShut {NoStop}%
\bibitem [{\citenamefont {Litinski}\ and\ \citenamefont {von
  Oppen}(2018)}]{Litinski2018}%
  \BibitemOpen
  \bibfield  {author} {\bibinfo {author} {\bibfnamefont {D.}~\bibnamefont
  {Litinski}}\ and\ \bibinfo {author} {\bibfnamefont {F.}~\bibnamefont {von
  Oppen}},\ }\bibfield  {title} {\bibinfo {title} {{Lattice Surgery with a
  Twist: Simplifying Clifford Gates of Surface Codes}},\ }\href
  {https://doi.org/10.22331/q-2018-05-04-62} {\bibfield  {journal} {\bibinfo
  {journal} {Quantum}\ }\textbf {\bibinfo {volume} {2}},\ \bibinfo {pages} {62}
  (\bibinfo {year} {2018})}\BibitemShut {NoStop}%
\bibitem [{\citenamefont {Chao}\ and\ \citenamefont
  {Reichardt}(2018)}]{Chao2018}%
  \BibitemOpen
  \bibfield  {author} {\bibinfo {author} {\bibfnamefont {R.}~\bibnamefont
  {Chao}}\ and\ \bibinfo {author} {\bibfnamefont {B.~W.}\ \bibnamefont
  {Reichardt}},\ }\bibfield  {title} {\bibinfo {title} {{Quantum Error
  Correction with Only Two Extra Qubits}},\ }\href
  {https://doi.org/10.1103/PhysRevLett.121.050502} {\bibfield  {journal}
  {\bibinfo  {journal} {Phys. Rev. Lett.}\ }\textbf {\bibinfo {volume} {121}},\
  \bibinfo {pages} {050502} (\bibinfo {year} {2018})}\BibitemShut {NoStop}%
\bibitem [{\citenamefont {Chamberland}\ and\ \citenamefont
  {Beverland}(2018)}]{Chamberland2018}%
  \BibitemOpen
  \bibfield  {author} {\bibinfo {author} {\bibfnamefont {C.}~\bibnamefont
  {Chamberland}}\ and\ \bibinfo {author} {\bibfnamefont {M.~E.}\ \bibnamefont
  {Beverland}},\ }\bibfield  {title} {\bibinfo {title} {{Flag fault-tolerant
  error correction with arbitrary distance codes}},\ }\href
  {https://doi.org/10.22331/q-2018-02-08-53} {\bibfield  {journal} {\bibinfo
  {journal} {Quantum}\ }\textbf {\bibinfo {volume} {2}},\ \bibinfo {pages} {53}
  (\bibinfo {year} {2018})}\BibitemShut {NoStop}%
\bibitem [{\citenamefont {Norcia}\ \emph {et~al.}(2024)\citenamefont {Norcia},
  \citenamefont {Kim}, \citenamefont {Cairncross}, \citenamefont {Stone},
  \citenamefont {Ryou}, \citenamefont {Jaffe}, \citenamefont {Brown},
  \citenamefont {Barnes}, \citenamefont {Battaglino}, \citenamefont
  {Bohdanowicz}, \citenamefont {Brown}, \citenamefont {Cassella}, \citenamefont
  {Chen}, \citenamefont {Coxe}, \citenamefont {Crow}, \citenamefont {Epstein},
  \citenamefont {Griger}, \citenamefont {Halperin}, \citenamefont {Hummel},
  \citenamefont {Jones}, \citenamefont {Kindem}, \citenamefont {King},
  \citenamefont {Kotru}, \citenamefont {Lauigan}, \citenamefont {Li},
  \citenamefont {Lu}, \citenamefont {Megidish}, \citenamefont {Marjanovic},
  \citenamefont {McDonald}, \citenamefont {Mittiga}, \citenamefont {Muniz},
  \citenamefont {Narayanaswami}, \citenamefont {Nishiguchi}, \citenamefont
  {Paule}, \citenamefont {Pawlak}, \citenamefont {Peng}, \citenamefont
  {Pudenz}, \citenamefont {{Rodr{\'{i}}guez P{\'{e}}rez}}, \citenamefont
  {Smull}, \citenamefont {Stack}, \citenamefont {Urbanek}, \citenamefont {{van
  de Veerdonk}}, \citenamefont {Vendeiro}, \citenamefont {Wadleigh},
  \citenamefont {Wilkason}, \citenamefont {Wu}, \citenamefont {Xie},
  \citenamefont {Zalys-Geller}, \citenamefont {Zhang},\ and\ \citenamefont
  {Bloom}}]{Norcia2024}%
  \BibitemOpen
  \bibfield  {author} {\bibinfo {author} {\bibfnamefont {M.~A.}\ \bibnamefont
  {Norcia}}, \bibinfo {author} {\bibfnamefont {H.}~\bibnamefont {Kim}},
  \bibinfo {author} {\bibfnamefont {W.~B.}\ \bibnamefont {Cairncross}},
  \bibinfo {author} {\bibfnamefont {M.}~\bibnamefont {Stone}}, \bibinfo
  {author} {\bibfnamefont {A.}~\bibnamefont {Ryou}}, \bibinfo {author}
  {\bibfnamefont {M.}~\bibnamefont {Jaffe}}, \bibinfo {author} {\bibfnamefont
  {M.~O.}\ \bibnamefont {Brown}}, \bibinfo {author} {\bibfnamefont
  {K.}~\bibnamefont {Barnes}}, \bibinfo {author} {\bibfnamefont
  {P.}~\bibnamefont {Battaglino}}, \bibinfo {author} {\bibfnamefont {T.~C.}\
  \bibnamefont {Bohdanowicz}}, \bibinfo {author} {\bibfnamefont
  {A.}~\bibnamefont {Brown}}, \bibinfo {author} {\bibfnamefont
  {K.}~\bibnamefont {Cassella}}, \bibinfo {author} {\bibfnamefont {C.-A.}\
  \bibnamefont {Chen}}, \bibinfo {author} {\bibfnamefont {R.}~\bibnamefont
  {Coxe}}, \bibinfo {author} {\bibfnamefont {D.}~\bibnamefont {Crow}}, \bibinfo
  {author} {\bibfnamefont {J.}~\bibnamefont {Epstein}}, \bibinfo {author}
  {\bibfnamefont {C.}~\bibnamefont {Griger}}, \bibinfo {author} {\bibfnamefont
  {E.}~\bibnamefont {Halperin}}, \bibinfo {author} {\bibfnamefont
  {F.}~\bibnamefont {Hummel}}, \bibinfo {author} {\bibfnamefont {A.~M.~W.}\
  \bibnamefont {Jones}}, \bibinfo {author} {\bibfnamefont {J.~M.}\ \bibnamefont
  {Kindem}}, \bibinfo {author} {\bibfnamefont {J.}~\bibnamefont {King}},
  \bibinfo {author} {\bibfnamefont {K.}~\bibnamefont {Kotru}}, \bibinfo
  {author} {\bibfnamefont {J.}~\bibnamefont {Lauigan}}, \bibinfo {author}
  {\bibfnamefont {M.}~\bibnamefont {Li}}, \bibinfo {author} {\bibfnamefont
  {M.}~\bibnamefont {Lu}}, \bibinfo {author} {\bibfnamefont {E.}~\bibnamefont
  {Megidish}}, \bibinfo {author} {\bibfnamefont {J.}~\bibnamefont
  {Marjanovic}}, \bibinfo {author} {\bibfnamefont {M.}~\bibnamefont
  {McDonald}}, \bibinfo {author} {\bibfnamefont {T.}~\bibnamefont {Mittiga}},
  \bibinfo {author} {\bibfnamefont {J.~A.}\ \bibnamefont {Muniz}}, \bibinfo
  {author} {\bibfnamefont {S.}~\bibnamefont {Narayanaswami}}, \bibinfo {author}
  {\bibfnamefont {C.}~\bibnamefont {Nishiguchi}}, \bibinfo {author}
  {\bibfnamefont {T.}~\bibnamefont {Paule}}, \bibinfo {author} {\bibfnamefont
  {K.~A.}\ \bibnamefont {Pawlak}}, \bibinfo {author} {\bibfnamefont {L.~S.}\
  \bibnamefont {Peng}}, \bibinfo {author} {\bibfnamefont {K.~L.}\ \bibnamefont
  {Pudenz}}, \bibinfo {author} {\bibfnamefont {D.}~\bibnamefont
  {{Rodr{\'{i}}guez P{\'{e}}rez}}}, \bibinfo {author} {\bibfnamefont
  {A.}~\bibnamefont {Smull}}, \bibinfo {author} {\bibfnamefont
  {D.}~\bibnamefont {Stack}}, \bibinfo {author} {\bibfnamefont
  {M.}~\bibnamefont {Urbanek}}, \bibinfo {author} {\bibfnamefont {R.~J.~M.}\
  \bibnamefont {{van de Veerdonk}}}, \bibinfo {author} {\bibfnamefont
  {Z.}~\bibnamefont {Vendeiro}}, \bibinfo {author} {\bibfnamefont
  {L.}~\bibnamefont {Wadleigh}}, \bibinfo {author} {\bibfnamefont
  {T.}~\bibnamefont {Wilkason}}, \bibinfo {author} {\bibfnamefont {T.-Y.}\
  \bibnamefont {Wu}}, \bibinfo {author} {\bibfnamefont {X.}~\bibnamefont
  {Xie}}, \bibinfo {author} {\bibfnamefont {E.}~\bibnamefont {Zalys-Geller}},
  \bibinfo {author} {\bibfnamefont {X.}~\bibnamefont {Zhang}},\ and\ \bibinfo
  {author} {\bibfnamefont {B.~J.}\ \bibnamefont {Bloom}},\ }\bibfield  {title}
  {\bibinfo {title} {{Iterative Assembly of $^{171}$Yb Atom Arrays with
  Cavity-Enhanced Optical Lattices}},\ }\href
  {https://doi.org/10.1103/PRXQuantum.5.030316} {\bibfield  {journal} {\bibinfo
   {journal} {PRX Quantum}\ }\textbf {\bibinfo {volume} {5}},\ \bibinfo {pages}
  {030316} (\bibinfo {year} {2024})}\BibitemShut {NoStop}%
\bibitem [{\citenamefont {Li}\ \emph {et~al.}(2025{\natexlab{b}})\citenamefont
  {Li}, \citenamefont {Bao}, \citenamefont {Peper}, \citenamefont {Li},\ and\
  \citenamefont {Thompson}}]{LiThompson2025}%
  \BibitemOpen
  \bibfield  {author} {\bibinfo {author} {\bibfnamefont {Y.}~\bibnamefont
  {Li}}, \bibinfo {author} {\bibfnamefont {Y.}~\bibnamefont {Bao}}, \bibinfo
  {author} {\bibfnamefont {M.}~\bibnamefont {Peper}}, \bibinfo {author}
  {\bibfnamefont {C.}~\bibnamefont {Li}},\ and\ \bibinfo {author}
  {\bibfnamefont {J.~D.}\ \bibnamefont {Thompson}},\ }\bibfield  {title}
  {\bibinfo {title} {{Fast, continuous and coherent atom replacement in a
  neutral atom qubit array}},\ }\href {http://arxiv.org/abs/2506.15633}
  {\bibfield  {journal} {\bibinfo  {journal} {arXiv Prepr.}\ }\textbf {\bibinfo
  {volume} {2506.15633}} (\bibinfo {year} {2025}{\natexlab{b}})}\BibitemShut
  {NoStop}%
\bibitem [{\citenamefont {Wei}\ \emph {et~al.}(2026)\citenamefont {Wei},
  \citenamefont {Li}, \citenamefont {Karve}, \citenamefont {Shaw},
  \citenamefont {Schuster},\ and\ \citenamefont {Simon}}]{Wei2026}%
  \BibitemOpen
  \bibfield  {author} {\bibinfo {author} {\bibfnamefont {X.}~\bibnamefont
  {Wei}}, \bibinfo {author} {\bibfnamefont {Z.}~\bibnamefont {Li}}, \bibinfo
  {author} {\bibfnamefont {A.~V.}\ \bibnamefont {Karve}}, \bibinfo {author}
  {\bibfnamefont {A.~L.}\ \bibnamefont {Shaw}}, \bibinfo {author}
  {\bibfnamefont {D.~I.}\ \bibnamefont {Schuster}},\ and\ \bibinfo {author}
  {\bibfnamefont {J.}~\bibnamefont {Simon}},\ }\bibfield  {title} {\bibinfo
  {title} {{A 10 Megahertz Spatial Light Modulator}},\ }\href
  {http://arxiv.org/abs/2601.08906} {\bibfield  {journal} {\bibinfo  {journal}
  {arXiv Prepr.}\ }\textbf {\bibinfo {volume} {2601.08906}} (\bibinfo {year}
  {2026})}\BibitemShut {NoStop}%
\bibitem [{\citenamefont {Bytyqi}\ \emph {et~al.}(2026)\citenamefont {Bytyqi},
  \citenamefont {Sinclair}, \citenamefont {Ramette},\ and\ \citenamefont
  {Vuleti{\'{c}}}}]{Bytyqi2026}%
  \BibitemOpen
  \bibfield  {author} {\bibinfo {author} {\bibfnamefont {E.}~\bibnamefont
  {Bytyqi}}, \bibinfo {author} {\bibfnamefont {J.}~\bibnamefont {Sinclair}},
  \bibinfo {author} {\bibfnamefont {J.}~\bibnamefont {Ramette}},\ and\ \bibinfo
  {author} {\bibfnamefont {V.}~\bibnamefont {Vuleti{\'{c}}}},\ }\bibfield
  {title} {\bibinfo {title} {{Device for MHz-rate rastering of arbitrary 2D
  optical potentials}},\ }\href {https://doi.org/10.1364/OL.596039} {\bibfield
  {journal} {\bibinfo  {journal} {Opt. Lett.}\ }\textbf {\bibinfo {volume}
  {51}},\ \bibinfo {pages} {3729} (\bibinfo {year} {2026})}\BibitemShut
  {NoStop}%
\bibitem [{\citenamefont {Chiu}\ \emph {et~al.}(2025)\citenamefont {Chiu},
  \citenamefont {Trapp}, \citenamefont {Guo}, \citenamefont {Abobeih},
  \citenamefont {Stewart}, \citenamefont {Hollerith}, \citenamefont
  {Stroganov}, \citenamefont {Kalinowski}, \citenamefont {Geim}, \citenamefont
  {Evered}, \citenamefont {Li}, \citenamefont {Lyu}, \citenamefont {Peters},
  \citenamefont {Bluvstein}, \citenamefont {Wang}, \citenamefont {Greiner},
  \citenamefont {Vuleti{\'{c}}},\ and\ \citenamefont {Lukin}}]{Chiu2025}%
  \BibitemOpen
  \bibfield  {author} {\bibinfo {author} {\bibfnamefont {N.-C.}\ \bibnamefont
  {Chiu}}, \bibinfo {author} {\bibfnamefont {E.~C.}\ \bibnamefont {Trapp}},
  \bibinfo {author} {\bibfnamefont {J.}~\bibnamefont {Guo}}, \bibinfo {author}
  {\bibfnamefont {M.~H.}\ \bibnamefont {Abobeih}}, \bibinfo {author}
  {\bibfnamefont {L.~M.}\ \bibnamefont {Stewart}}, \bibinfo {author}
  {\bibfnamefont {S.}~\bibnamefont {Hollerith}}, \bibinfo {author}
  {\bibfnamefont {P.~L.}\ \bibnamefont {Stroganov}}, \bibinfo {author}
  {\bibfnamefont {M.}~\bibnamefont {Kalinowski}}, \bibinfo {author}
  {\bibfnamefont {A.~A.}\ \bibnamefont {Geim}}, \bibinfo {author}
  {\bibfnamefont {S.~J.}\ \bibnamefont {Evered}}, \bibinfo {author}
  {\bibfnamefont {S.~H.}\ \bibnamefont {Li}}, \bibinfo {author} {\bibfnamefont
  {X.}~\bibnamefont {Lyu}}, \bibinfo {author} {\bibfnamefont {L.~M.}\
  \bibnamefont {Peters}}, \bibinfo {author} {\bibfnamefont {D.}~\bibnamefont
  {Bluvstein}}, \bibinfo {author} {\bibfnamefont {T.~T.}\ \bibnamefont {Wang}},
  \bibinfo {author} {\bibfnamefont {M.}~\bibnamefont {Greiner}}, \bibinfo
  {author} {\bibfnamefont {V.}~\bibnamefont {Vuleti{\'{c}}}},\ and\ \bibinfo
  {author} {\bibfnamefont {M.~D.}\ \bibnamefont {Lukin}},\ }\bibfield  {title}
  {\bibinfo {title} {{Continuous operation of a coherent 3,000-qubit system}},\
  }\href {https://doi.org/10.1038/s41586-025-09596-6} {\bibfield  {journal}
  {\bibinfo  {journal} {Nature}\ }\textbf {\bibinfo {volume} {646}},\ \bibinfo
  {pages} {1075} (\bibinfo {year} {2025})}\BibitemShut {NoStop}%
\bibitem [{\citenamefont {Gyger}\ \emph {et~al.}(2024)\citenamefont {Gyger},
  \citenamefont {Ammenwerth}, \citenamefont {Tao}, \citenamefont {Timme},
  \citenamefont {Snigirev}, \citenamefont {Bloch},\ and\ \citenamefont
  {Zeiher}}]{Gyger2024}%
  \BibitemOpen
  \bibfield  {author} {\bibinfo {author} {\bibfnamefont {F.}~\bibnamefont
  {Gyger}}, \bibinfo {author} {\bibfnamefont {M.}~\bibnamefont {Ammenwerth}},
  \bibinfo {author} {\bibfnamefont {R.}~\bibnamefont {Tao}}, \bibinfo {author}
  {\bibfnamefont {H.}~\bibnamefont {Timme}}, \bibinfo {author} {\bibfnamefont
  {S.}~\bibnamefont {Snigirev}}, \bibinfo {author} {\bibfnamefont
  {I.}~\bibnamefont {Bloch}},\ and\ \bibinfo {author} {\bibfnamefont
  {J.}~\bibnamefont {Zeiher}},\ }\bibfield  {title} {\bibinfo {title}
  {{Continuous operation of large-scale atom arrays in optical lattices}},\
  }\href {https://doi.org/10.1103/PhysRevResearch.6.033104} {\bibfield
  {journal} {\bibinfo  {journal} {Phys. Rev. Res.}\ }\textbf {\bibinfo {volume}
  {6}},\ \bibinfo {pages} {033104} (\bibinfo {year} {2024})}\BibitemShut
  {NoStop}%
\bibitem [{\citenamefont {Shaw}\ \emph {et~al.}(2025)\citenamefont {Shaw},
  \citenamefont {Scholl}, \citenamefont {Finkelstein}, \citenamefont {Tsai},
  \citenamefont {Choi},\ and\ \citenamefont {Endres}}]{Scholl2023b}%
  \BibitemOpen
  \bibfield  {author} {\bibinfo {author} {\bibfnamefont {A.~L.}\ \bibnamefont
  {Shaw}}, \bibinfo {author} {\bibfnamefont {P.}~\bibnamefont {Scholl}},
  \bibinfo {author} {\bibfnamefont {R.}~\bibnamefont {Finkelstein}}, \bibinfo
  {author} {\bibfnamefont {R.~B.-S.}\ \bibnamefont {Tsai}}, \bibinfo {author}
  {\bibfnamefont {J.}~\bibnamefont {Choi}},\ and\ \bibinfo {author}
  {\bibfnamefont {M.}~\bibnamefont {Endres}},\ }\bibfield  {title} {\bibinfo
  {title} {{Erasure cooling, control, and hyperentanglement of motion in
  optical tweezers}},\ }\href {https://doi.org/10.1126/science.adn2618}
  {\bibfield  {journal} {\bibinfo  {journal} {Science}\ }\textbf {\bibinfo
  {volume} {388}},\ \bibinfo {pages} {845} (\bibinfo {year}
  {2025})}\BibitemShut {NoStop}%
\bibitem [{\citenamefont {Xu}\ \emph {et~al.}(2025)\citenamefont {Xu},
  \citenamefont {Zhou}, \citenamefont {Bluvstein}, \citenamefont {Cain},
  \citenamefont {Kalinowski}, \citenamefont {Preskill}, \citenamefont {Lukin},\
  and\ \citenamefont {Maskara}}]{Xu2025Batched}%
  \BibitemOpen
  \bibfield  {author} {\bibinfo {author} {\bibfnamefont {Q.}~\bibnamefont
  {Xu}}, \bibinfo {author} {\bibfnamefont {H.}~\bibnamefont {Zhou}}, \bibinfo
  {author} {\bibfnamefont {D.}~\bibnamefont {Bluvstein}}, \bibinfo {author}
  {\bibfnamefont {M.}~\bibnamefont {Cain}}, \bibinfo {author} {\bibfnamefont
  {M.}~\bibnamefont {Kalinowski}}, \bibinfo {author} {\bibfnamefont
  {J.}~\bibnamefont {Preskill}}, \bibinfo {author} {\bibfnamefont {M.~D.}\
  \bibnamefont {Lukin}},\ and\ \bibinfo {author} {\bibfnamefont
  {N.}~\bibnamefont {Maskara}},\ }\href {https://arxiv.org/abs/2510.06159}
  {\bibinfo {title} {Batched high-rate logical operations for quantum {LDPC}
  codes}} (\bibinfo {year} {2025}),\ \Eprint {https://arxiv.org/abs/2510.06159}
  {arXiv:2510.06159 [quant-ph]} \BibitemShut {NoStop}%
\bibitem [{\citenamefont {Endres}\ \emph {et~al.}(2016)\citenamefont {Endres},
  \citenamefont {Bernien}, \citenamefont {Keesling}, \citenamefont {Levine},
  \citenamefont {Anschuetz}, \citenamefont {Krajenbrink}, \citenamefont
  {Senko}, \citenamefont {Vuletic}, \citenamefont {Greiner},\ and\
  \citenamefont {Lukin}}]{Endres2016}%
  \BibitemOpen
  \bibfield  {author} {\bibinfo {author} {\bibfnamefont {M.}~\bibnamefont
  {Endres}}, \bibinfo {author} {\bibfnamefont {H.}~\bibnamefont {Bernien}},
  \bibinfo {author} {\bibfnamefont {A.}~\bibnamefont {Keesling}}, \bibinfo
  {author} {\bibfnamefont {H.}~\bibnamefont {Levine}}, \bibinfo {author}
  {\bibfnamefont {E.~R.}\ \bibnamefont {Anschuetz}}, \bibinfo {author}
  {\bibfnamefont {A.}~\bibnamefont {Krajenbrink}}, \bibinfo {author}
  {\bibfnamefont {C.}~\bibnamefont {Senko}}, \bibinfo {author} {\bibfnamefont
  {V.}~\bibnamefont {Vuletic}}, \bibinfo {author} {\bibfnamefont
  {M.}~\bibnamefont {Greiner}},\ and\ \bibinfo {author} {\bibfnamefont {M.~D.}\
  \bibnamefont {Lukin}},\ }\bibfield  {title} {\bibinfo {title} {{Atom-by-atom
  assembly of defect-free one-dimensional cold atom arrays}},\ }\href
  {https://doi.org/10.1126/science.aah3752} {\bibfield  {journal} {\bibinfo
  {journal} {Science}\ }\textbf {\bibinfo {volume} {354}},\ \bibinfo {pages}
  {1024} (\bibinfo {year} {2016})}\BibitemShut {NoStop}%
\bibitem [{\citenamefont {Liu}\ \emph {et~al.}(2026)\citenamefont {Liu},
  \citenamefont {Bornet}, \citenamefont {Kurdak}, \citenamefont {Xiao},
  \citenamefont {Li}, \citenamefont {Zhang},\ and\ \citenamefont
  {Thompson}}]{Liu2026}%
  \BibitemOpen
  \bibfield  {author} {\bibinfo {author} {\bibfnamefont {G.}~\bibnamefont
  {Liu}}, \bibinfo {author} {\bibfnamefont {G.}~\bibnamefont {Bornet}},
  \bibinfo {author} {\bibfnamefont {D.}~\bibnamefont {Kurdak}}, \bibinfo
  {author} {\bibfnamefont {M.}~\bibnamefont {Xiao}}, \bibinfo {author}
  {\bibfnamefont {C.}~\bibnamefont {Li}}, \bibinfo {author} {\bibfnamefont
  {B.}~\bibnamefont {Zhang}},\ and\ \bibinfo {author} {\bibfnamefont {J.~D.}\
  \bibnamefont {Thompson}},\ }\bibfield  {title} {\bibinfo {title}
  {{High-fidelity neutral atom gates leveraging low-rank Hessian
  optimization}},\ }\href {http://arxiv.org/abs/2606.05060} {\bibfield
  {journal} {\bibinfo  {journal} {arXiv Prepr.}\ }\textbf {\bibinfo {volume}
  {2606.05060}} (\bibinfo {year} {2026})}\BibitemShut {NoStop}%
\end{thebibliography}%

\end{document}